\documentclass[12pt]{article}

\usepackage[T1]{fontenc} 
\usepackage{graphicx}
\usepackage{mathrsfs}  
\usepackage[a4paper, total={6.5in, 9in}]{geometry}
\usepackage{amsfonts} 
\usepackage{amsthm} 
\usepackage{mathtools} 
\usepackage{parskip} 
\usepackage{bm} 

\usepackage[
    style=numeric,
    citestyle=numeric-comp,
    sorting=none,
    backend=biber,
    url=false,
    maxnames=50,
    giveninits=true
]{biblatex}

\renewbibmacro{in:}{}

\DeclareFieldFormat[article]{title}{#1}
\DeclareFieldFormat[book]{title}{\it #1}
\DeclareFieldFormat[inbook]{title}{#1}
\DeclareFieldFormat[incollection]{title}{#1}
\DeclareFieldFormat[inproceedings]{title}{#1}

\usepackage[shortlabels]{enumitem}
\usepackage[dvipsnames]{xcolor}
\usepackage{hyperref}
\hypersetup{
    colorlinks=true,
    linkcolor=blue,
    filecolor=magenta,      
    urlcolor=cyan,
    citecolor = OliveGreen,
    pdftitle={Multivector field symmetries, conserved charges and Noether's theorem},
    pdfpagemode=FullScreen,
    linktoc=page, 
}

\usepackage{quiver}
\usepackage{orcidlink}
\usepackage{authblk}
\usepackage{physics}

\usepackage{commands}

\newenvironment{keywords}
{
\begin{center}
\textbf{Keywords}\\
\vspace{0.17cm}
\begin{minipage}{14.5cm}}
{\footnotesize
\end{minipage}
\end{center}}

\newenvironment{Abstract}
{
\begin{center}
\textbf{Abstract}\\
\vspace{0.25cm}
\begin{minipage}{14.5cm}}
{\footnotesize
\end{minipage}
\end{center}}

\newcommand{\mail}[1]{\small\href{mailto:#1}{#1}}
\newcommand{\mM}{\mathcal{M}}
\newcommand{\mL}{\mathcal{L}}

\renewcommand{\[}{\begin{equation}}
\renewcommand{\]}{\end{equation}}

\newtheorem{theorem}{Theorem}
\newtheorem{theorem*}{Theorem}
\newtheorem{proposition}{Proposition}
\newtheorem{proposition*}{Proposition}

\theoremstyle{definition}

\newtheorem{Def}{Definition}

\title{\huge Multivector field symmetries, conserved charges and Noether's theorem}

\author{Manuel de León \orcidlink{0000-0002-8028-2348} \texttt{\mail{mdeleon@icmat.es}}}
\affil{Instituto de Ciencias Matemáticas, Campus Cantoblanco, Consejo Superior de Investigaciones Científicas, C/Nicolás Cabrera, 13–15, Madrid 28049, Spain}
\affil{Real Academia de Ciencias Exactas, Físicas y Naturales de España, C/Valverde, 22, 28004 Madrid, Spain}

\author{\\ Marco D. Maceda \orcidlink{0009-0001-8497-3963} \texttt{\mail{marco.diaz@estudiante.uam.es}}}
\affil{Universidad Autónoma de Madrid, Campus de Cantoblanco, C/Francisco Tomás y Valiente, 7, 28049 Madrid, Spain}

\author{\\ Jordi Gaset \orcidlink{0000-0001-8796-3149} \texttt{\mail{jordi.gaset@cunef.edu}}}
\affil{Department of Mathematics, CUNEF Universidad, C/ de Almansa, 101, 28040 Madrid, Spain}

\author{\\ \vspace{3pt} Rubén Izquierdo-López \orcidlink{0009-0007-8747-344X} \texttt{\mail{ruben.izquierdo@icmat.es}}}
\affil{Instituto de Ciencias Matemáticas, Campus Cantoblanco, Consejo Superior de Investigaciones Científicas, C/Nicolás Cabrera, 13–15, 28049 Madrid, Spain}

\date{\today}

\begin{document}

\maketitle

\begin{Abstract}
We study symmetries and conservation laws of classical (first-order) field theories whose conserved charges are obtained via integration on submanifolds of codimension higher than $1$ in spacetime. We identify the candidates for these ``lower-degree'' conservation laws as the special Dirac--Hamiltonian forms of a certain graded Dirac structure on the first jet bundle. The natural bracket of these forms induced by the Lagrangian is related to the Poisson bracket of the Covariant Phase Space, the associated multivector fields are interpreted as higher form symmetries, and we prove a Noether Theorem. We illustrate the results in electromagnetism, where we recover the conservation of electric charge{, and in Chern--Simons and BF theories}.
\end{Abstract}

\vspace{4pt}

\begin{keywords}
Multisymplectic geometry, graded Poisson brackets, Poisson brackets, Noether theorem, currents, conserved charges, higher-form symmetries, covariant formulation, multivector fields
\end{keywords}

\newpage

\tableofcontents

\section{Introduction}
{
Since the 1970s, classical mechanics has experienced a drastic change via the introduction of symplectic geometry \cite{am1978, Analytical_Mechanics_Manuel_de_Leon}, allowing for the application of the methods of differential geometry to the study of mechanics. This resulted in the formulation of known results in a coordinate-independent manner, such as Noether's Theorem {\cite{noether1918}} {(for its symplectic formulation, see \cite{am1978})}, and the Arnold--Liouville Theorem, among others. It also meant the introduction of new techniques, such as KAM theory, Floer homology, and geometric integrators, which certainly improved our understanding of the Euler--Lagrange equations (with one independent variable) and Hamilton's equations.
}

{
In field theories, we can consider the Covariant Phase Space, an infinite-dimensional, usually highly singular space, in which there is a canonically defined pre-symplectic $2$-form {\cite{cw1987, lw1990, cdims2022, mv2020, Khavkine_2014}}. However, the technical nature of the space of solutions, and the intricacies of infinite-dimensional geometry immediately lead to technical issues with regard to generalizing the tools developed in finite-dimensional symplectic geometry.}

{
It is natural, then, to consider whether there is such a finite-dimensional description of classical field theories. Over the years, researchers in differential geometry have introduced a plethora of formalisms (some inspired by analogy with symplectic geometry, others in a different vein) that codify the Euler--Lagrange and Hamilton--De Donder--Weyl equations of a particular field theory on a manifold of finite dimension {\cite{kan1998, Rom_n_Roy_2009, Gnther1987ThePH, Sardan_1995, kcosymp_1998}}, or on a manifold of infinite dimension, but of a more tractable nature \cite{Ibort_2025, gs2025j.geom.phys., anderson1989variational, anderson1992introduction}. Among these, we would like to highlight the multisymplectic formalism {\cite{cil1996rend.sem.mat., australian, ks1976commun.math.phys., gotay2004, Rom_n_Roy_2009, Ryvkin_2019, DE_LE_N_2004, fpr2003, Echeverr_a_Enr_quez_1996, Echeverria_Enr_quez_2000, deleon2002newgeometricsettingclassical}}, which introduces a closed $(n +1)$-form, where $n$ denotes the dimension of spacetime.
}

{
It is the case, however, that these finite-dimensional treatments (including the multisymplectic formalism) have not yet succeeded in the generalization and application of the techniques of differential geometry as in mechanics, and still have a long way to go. Of particular importance to this work is the state of the art of the bracket induced by a closed form (and, in particular, the one associated to a field theory).
}

{
To a closed form $\Omega \in \Omega^{n+1}(M)$, one may associate a space of ``Hamiltonian forms'', defined as the set of all $\alpha \in \Omega^{a-1}(M)$ such that there is $X_\alpha \in \mathfrak{X}^{n + 1 -a}(M)$ with $\iota_{X_\alpha} \Omega = \dd \alpha${, to which} one may associate a graded bracket $\{\alpha, \beta\} \coloneq (-1)^{n - b} \iota_{X_\alpha \wedge X_\beta} \Omega$ {\cite{cil1996rend.sem.mat., fpr2003, kan1998, kanatchikov1993canonicalstructuredonderweylcovariant, Rogers_2011, di2025j.math.phys.}}, which is naturally dual to the Schouten--Nijenhuis bracket of multivector fields {{\cite{w.1974bull.acad.pol.sci.ser.sci.math.astron.phys., ksm1993, mar1997j.geom.phys.}}}. The history of the development of these (or related) brackets is long and complicated, and we do not attempt to give a faithful description of it. Nevertheless, we would like to highlight the following contributions, relevant to the topic of this paper:
}

{
Already in the first introductions of the multisymplectic formalism, the first bracket of Hamiltonian $(n-1)$-forms was introduced {\cite{Kijowski, gotay2004}}. These are naturally interpreted as conserved currents {\cite{CARINENA1991345}}, and this bracket as the bracket of conservation laws (dual to the Lie bracket of vector field symmetries).
 However, even though $(n-1)$-forms were widely understood as currents, the interpretation of forms of lower degree as anything ``observable'' did not occur until the work of I. Kanatchikov{~\cite{kanatchikov1993canonicalstructuredonderweylcovariant, kan1998}}, who studied the evolution of forms of lower degree. It should be remarked, however, that this approach depends on the chart chosen {(a different one may be seen in \cite{Berbel_Castrillon_2023}, where the ambiguity is handled via a connection).} {Around the same period,} in {\cite{cil1996rend.sem.mat.}}, the graded bracket as above was introduced in general, for an arbitrary form. When quotienting by the subspace of exact forms, this induces a graded Lie algebra. A different approach is taken by H\'elein {and Kouneiher}~\cite{helein2004}, who, working in the Hamiltonian formalism, study a bracket on forms of lower degree and its relation to the Poisson bracket on the covariant phase space.
 {More recently,} it has also been proved that {the bracket of Hamiltonian $(n-1)$-forms} is related to the Peierls bracket via integration \cite{forger2015j.math.phys., forger2005commun.math.phys., Khavkine_2014}.
}

Some of the authors of this text have recently used higher Dirac structures (developed originally in \cite{vyl2012hamilton} and further developed in {\cite{zambon_l_-algebras_2012, bmr2019int.math.res., bursztyn2015multisymplectic}}) as the natural geometry in which to study the brackets induced by a closed form \cite{di2025j.math.phys.}. In particular, this formalism gives a way of treating the subject of ``evolution of forms'' in a coordinate-independent way, via the subalgebra of the so-called ``special Hamiltonian forms'' {\cite{corchetes_ManoloRuben}}. For this, the fact that Hamiltonian forms are dual to multivector fields is heavily exploited.

It is the objective of this paper to advance in the use of these structures by studying a natural higher Dirac structure (different from the multisymplectic structure) induced by any Lagrangian density on $J^1 \pi$, where $\pi \colon E \rightarrow \mM$ denotes the configuration bundle. Due to the graded nature of the algebra of forms it induces, we find it natural to apply it to study ``higher form symmetries'' {\cite{Gaiotto_2015, Gomes_2023, schafernameki2023ictplecturesnoninvertiblegeneralized}} and lower-degree conservation laws (forms of arbitrary degree that are closed on solutions). In particular, the main contribution of this text is the following: to understand special Hamiltonian forms as the candidate forms to define conservation laws and their associated multivector fields as infinitesimal symmetries parametrized by closed forms. To this end{,} we:
\begin{enumerate}[\rm (i)]
    \item Introduce special Dirac--Hamiltonian forms as those forms $\alpha \in \Omega^{a-1}(J^1 \pi)$ satisfying that the family of functionals induced by integration on submanifolds $\mathcal{A} \subset \mM$ (denoted by $\bmsf{F}_{\alpha, \mathcal{A}}$) is controlled under variations of $\mathcal{A}$. More particularly, we characterize the special Dirac--Hamiltonian forms as those forms $\alpha$ for which there is a semi-basic form $\beta$ such that, under suitable assumptions, for every $1$-parameter family of embeddings {$i_\lambda \colon \mathcal{A} \rightarrow \mM$, $\lambda \in [0,1]$}, we have
    \[\bmsf{F}_{\alpha, i_1}[\phi] - \bmsf{F}_{\alpha, i_0}[\phi] = \int_{\mathcal{A} \times [0,1]} (j^1 \phi\circ i)^\ast \beta\,,\]
     for every solution $\phi$ of the field equations (see Theorem \ref{thm:characterization_special_Hamiltonians}). In particular, when $\beta = 0$, these forms will define conservation laws.
    \item Associate to any special Dirac--Hamiltonian form a multivector field $X_\alpha \in \mathfrak{X}^{n + 1 - a}(J^1 \pi)$, satisfying that $\iota_\varepsilon X_\alpha$ is a Hamiltonian vector field, for every closed and basic $\varepsilon \in \Omega^{n - a}(\mM)$. This is then employed to prove relevant properties of the bracket (see Theorem \ref{thm:properties_special_ham}).
    \item Relate the bracket of arbitrary special Dirac--Hamiltonian forms to the bracket of admissible functionals in the Covariant Phase Space. This extends the aforementioned  work of H\'elein {and Kouneiher}~\cite{helein2004}, who studied
    this problem only in the Hamiltonian formalism and for differential forms of complementary degree (or {when one of them was} an $(n-1)$-form). Employing graded Dirac structures and
    special Dirac--Hamiltonian forms, we carry the bracket formula over to the Lagrangian
    formalism (through the criterion for admissible functionals of
    Proposition~\ref{prop:when_is_function_admissible}) and extend it to forms of arbitrary
    degree (see Theorem~\ref{thm:nice_formula}). As we will show{, this gives}
    \[
    \{\bmsf{F}_{\alpha, \mathcal{A}}, \bmsf{F}_{\beta , \mathcal{B}}\} = C_{\alpha, \beta }\bmsf{F}_{\{\alpha, \beta\}, \mathcal{A} \cap \mathcal{B}}\,,
    \]
    for some constant $C_{\alpha, \beta}$, only depending on the degrees of $\alpha$ and $\beta$, and the dimension of $\mM$. We would like to emphasize that the proof we provide is extremely simple, once we consider the properties of multivector fields and special Hamiltonian forms.
    \item We give the interpretation of the heavily employed multivector fields as symmetries in Section \ref{section:symmetries_multivectors}, where we propose a definition of an (infinitesimal) $(p-1)$-symmetry. The Schouten--Nijenhuis bracket is then reinterpreted as the commutator of these symmetries.
    \item The relation to the existing literature in Physics {is} given in Sections \ref{section:conserved_charges} and \ref{section:Noether_theorem}, where we prove a Noether theorem via multivector fields in Theorem \ref{thm:Noether_theorem}. In short, higher form symmetries may be thought of as $(p-1)$-symmetries of a Lagrangian. We should remark that, as a corollary of our considerations (namely that $(p-1)$-symmetries when identified as a multivector field on $E$, can be lifted to $J^1 \pi$), we will obtain that if a Lagrangian $L$ has a nontrivial $(p-1)$-symmetry, with $p \geq 2$, then it is necessarily singular (see Proposition \ref{prop:characterization_liftable_multivector}). This encapsulates one of the main difficulties: holonomicity in singular theories is not immediate, hence the Lagrangian formalism needs to be studied carefully, as not every functional $\bmsf{F} \in \Cinfty(\Sols)$ is admissible.
\end{enumerate}
We illustrate the theory {with electromagnetism, abelian Chern--Simons theory and two non-interacting BF theories}. We end the article with some conclusions and possible future directions.

\section{The multisymplectic formalism and graded Dirac structures}
\label{section:the_multisymplectic_formalism}

\subsection{General variational principles}
\label{subsection:general_variational_principles}

{The multisymplectic} formalism is a very natural framework to work on field theory due to its close relationship with general variational principles, in which we seek to find the stationary points of an integral functional when evaluated over a field configuration.

To formalize this, let $\pi\colon E\to\mathcal{M}$ be a locally trivial fiber bundle, where the fibers have dimension $m$ and the base has dimension $n$, representing the configuration space of fields $\{y^i\}$ living over the $n$-dimensional spacetime $\mathcal{M}$ with coordinates $\{x^\mu\}$. A given section $\psi\colon\mathcal{M}\to E$ is a particular configuration of the field over the spacetime $y^i(x^\mu)$. Let $\Theta\in\Omega^n(E)$ be a smooth $n$-form, in such a way that $\psi^*\Theta\in\Omega^n(\mathcal{M})$ is a top form, {so} that {it} can be integrated over the spacetime $\mathcal{M}$. We define the action as follows:
\begin{equation}
    S[\psi]=\int_{\mM}\psi^*\Theta\,.
\end{equation}
The general variational problem consists in finding the section{s} $\psi$ which {are} critical points of the functional $S[\psi]$ {(see \cite{GeometryClassicalFields, Quij_n_2025} for how to deal with constraints in this general framework)}.

In order to find the {stationary} {sections} of this functional, we need to compute the variation of the action. To do so, we take a compactly supported $1$-parameter family of sections $\psi_s$ and evaluate the derivative of the action evaluated at $\psi_s$ with respect to $s$, at $s=0$. {In this} way, the section $\psi_0$ {is} a {stationary} point if this derivative {equals} zero, {for every possible variation}. {Infinitesimally around} $s=0$, the variation only depends on $\psi_0$ and the vector field generated by the family $\psi_s$ at $s=0$, which is {defined by} $X=\left.\frac{\d}{\d s}\psi_s\right|_{s=0}$. A defining characteristic of $X$ is that it satisfies $\left.\frac{\d}{\d s}(\psi_s^*\alpha)\right|_{s=0}=\psi_0^*(\mathcal{L}_X\alpha)$, for every {covariant} tensor field $\alpha$ (in particular, for a differential form). Note that $X$ is always a vertical vector field, {since} $\pi\circ\psi_s=\text{id}_{\mathcal{M}}$. 

{Now,} the variation of the action at $\psi_0$ in the direction $X$ is:
\begin{align}
    \delta_X S[\psi_0]&:=\left.\frac{\d}{\d s}S[\psi_s]\right|_{s=0} =\left.\frac{\d}{\d s}\left(\int_{\mM}\psi_s^*\Theta\right)\right|_{s=0}\\&
    =\int_{\mM}\left.\frac{\d}{\d s}(\psi_s^*\Theta)\right|_{s=0}=\int_{\mM}\psi_0^*\mathcal{L}_X\Theta\\&=\int_{\mathcal{M}}\psi_0^*(\iota_X\d\Theta+\d\iota_X\Theta)
    \\&=\int_{\mM}\psi_0^*\iota_X\d\Theta\,,
\end{align}
where we have used that the variations are compactly supported, so that the integral is finite and the derivative commutes with the integral; and that the manifold has no boundary, so that the integral of the exact term $\d\iota_X\Theta$ vanishes {{(see \cite{mv2020} for how to deal with boundaries in this general framework)}}.


As we said, in order for $\psi_0$ to be a critical point of the action, this variation must be zero for any choice of vertical vector field $X$. Because {$X$ is arbitrary}, it must also hold for a vector of the form $hX$, where $h$ is any arbitrary function in ${\Cinfty}(E)$. Applying the fundamental lemma of the calculus of variations, if this integral is zero for every function $h$, {the integrand must vanish}. Thus, we are led to the equations of motion satisfied by a section $\psi$ which is a critical point of the action:
\begin{equation}
    \psi^*\iota_X\Omega=0\,,\qquad{\text{for every vertical vector field }X}\,,
\end{equation}
where $\Omega:=-\d\Theta$ is {referred to as} \emph{the multisymplectic form}. Of course, $\Omega$ in this case is an exact form, so it is also closed, {as} $\d^2=0$. In general, we define a \emph{pre-multisymplectic manifold} to be a manifold ${M}$ endowed with a closed $(n+1)$-form $\Omega$, that is, $\d\Omega=0$. If, besides, $\Omega$ is non-degenerate (only the vector $V=0$ makes $\iota_V\Omega=0$), we will call ${M}$ a \emph{multisymplectic manifold}. This reproduces, in the $n=1$ case, the notion of symplectic manifold, but extends this idea to field theory.

Given a multisymplectic form, it is natural to study its symmetries, which are those vector fields $X$ which leave the multisymplectic form invariant $\Lie_X\Omega=0$. Because $\d\Omega=0$ and $\Lie_X=\iota_X\d+\d\iota_X$, these vector fields $X$ are the ones whose contraction with $\Omega$ is closed $\d(\iota_X\Omega)=0$. If this contraction is not only closed, but exact $\iota_X\Omega=\d \alpha$, these are called Hamiltonian vector fields, whereas the {$(n-1)$-form} $\alpha$ whose derivative is the contraction is called the Hamiltonian form associated with the vector field $X$.

The Hamiltonian $(n-1)$-form associated with a Hamiltonian vector field is unique up to a closed form, and the {vector} field associated with a given Hamiltonian form is unique up to vectors in the kernel of $\Omega$.

The relationship between vector fields and {$(n-1)$-}differential forms induces an algebra of differential forms. For this, recall that {vector} fields are naturally endowed with {the Lie bracket}, and this operation promotes to the level of Hamiltonian forms. Indeed, let $X_\alpha$ and $X_\beta$ be two Hamiltonian {vector} fields associated with the Hamiltonian {$(n-1)$-}forms $\alpha$ and $\beta$. Then, the {Lie} bracket $[X_\alpha, X_\beta]$ is also Hamiltonian and the form associated with the {Lie bracket} is, up to a sign, the so-called {Poisson bracket} $\{\alpha, \beta\}$ (see \cite{cil1996rend.sem.mat.}):
\begin{equation}
    \iota_{[X_\alpha, X_\beta]}\Omega=-\d\{\alpha, \beta\}\,.
\end{equation}
The Poisson bracket between the two forms $\alpha$ and $\beta$ can be explicitly computed, up to a closed form, from their associated Hamiltonian vector fields via the following formula:
\begin{equation}
    \{\alpha, \beta\}=\iota_{X_\beta}\iota_{X_\alpha}\Omega\,.
\end{equation}
{A full list of the properties satisfied by this bracket can be found in \cite{di2025j.math.phys.}. We would like to highlight the following:}

\begin{enumerate}[\rm (i)]
    \item It is \textit{skew-symmetric}: $\{\alpha, \beta\}=-\{\beta, \alpha\}$.
    \item It satisfies the \textit{Jacobi identity} up to an exact form: $\{\alpha, \{\beta, \gamma\}\}+\{\beta, \{\gamma, \alpha\}\}+\{\gamma, \{\alpha, \beta\}\}=-\d(\iota_{X_\alpha}\iota_{X_\beta}\iota_{X_\gamma}\Omega)$.
\end{enumerate}

{In Subsection \ref{subsection:multivectors_and_Dirac-Hamiltonian}, we will extend these brackets to forms of lower degree than $(n-1)$ by employing \emph{multivectors}.}

\subsection{Lagrangian and Hamiltonian field theory}

In the previous subsection we provided a differential geometric approach to solve general variational problems on {arbitrary} manifolds. {It should be noted, } however, {that the variational problems in classical field theory are not included in the previous geometric scheme. This is due to two main reasons.} First, the integrand in the action (generally described by a Lagrangian or Hamiltonian function) can depend on the derivatives of the field with respect to every direction of spacetime. In order to account for this, we extend the fiber bundle $\pi\colon E\to\mM$ to the jet bundle $J^1 \pi$ \cite{sau1989, GeometryClassicalFields}, which is a {manifold} that codifies the derivatives of the field as independent coordinates and whose local coordinates are $(x^\mu, y^i, y^i_\mu)$. {Second, {not every section} $\psi\colon\mM\to J^1 \pi$ {represents a field, but only those} sections $\psi(x^\mu)=(x^\mu, y^i(x^\mu), y^i_\mu(x^\mu))$ for which the velocities coincide with the derivatives of the field, that is, those with $y^i_\mu=\partial_\mu y^i$}. {These sections are referred to as \emph{holonomic}}. {This also restricts the admissible variations, which are those that preserve holonomicity}.

Thus, the Lagrangian problem consists {of} the following. Let $L=\mathcal{L}(x^\mu, y^i, y^i_\mu)\d^nx$ be a smooth form $L\in\Omega^n(J^1 \pi)$. Let $\phi\colon\mM\to E$ be a section of the configuration bundle $\phi(x^\mu)=(x^\mu, y^i(x^\mu))$ and denote by $j^1\phi$ its prolongation $j^1\phi\colon\mM\to J^1 \pi$, defined by $j^1\phi(x^\mu)=(x^\mu, y^i(x^\mu), \partial_\mu y^i(x^\mu))$. {Define} the action:
\begin{equation}
    S[\phi]=\int_{\mM}(j^1\phi)^*(\mathcal{L}\d^nx)\,.
\end{equation}
The Lagrangian variational problem consists in {finding} sections $\phi$ {that make the action stationary}.

Here, the argument used before to deduce the equations of motion of the multisymplectic formalism is not valid anymore. This is because the critical point of the action must now be {sought using} 1-parameter families of holonomic sections $j^1\phi_s$, and the tangent vector field generated by this family at $s=0$ is now a holonomy preserving vector field. However, even {if} $X$ {is} a holonomy preserving vector field, $hX$ is not necessarily holonomy preserving, so {that} the argument via the fundamental lemma of the calculus of variations {is not valid}. Instead, one has to perform the usual procedure, first integrating by parts the term {in} the variation of the action that is proportional to the velocities, {to then} apply correctly the fundamental lemma of the calculus of variations, obtaining in this way the Euler--Lagrange equations of motion:
\begin{equation}
    \pdv{\mL}{y^i}-\dv{}{x^\mu}\left(\pdv{\mL}{y^i_\mu}\right)=0\,.
\end{equation}
However, even though this problem is not of the same kind as the general variational problem, {we can still} apply the multisymplectic machinery to understand the geometry of systems described by a Lagrangian variational principle. This is because, even though we have restricted the set of possible sections that can be a solution to the holonomic ones, we have enlarged the set of differential forms that define the same equations. Indeed, any two differential forms $\Theta_1$ and $\Theta_2$ whose {pull-backs} by every holonomic section are equal $(j^1\phi)^*\Theta_1=(j^1\phi)^*\Theta_2$ define the same variational problem. In particular, a differential $n$-form $\Theta$ is equivalent to any other of the form $\Theta+\alpha_i\wedge(\d y^i-y^i_\mu \d x^\mu)$, {where} $\alpha_i$ {are arbitrary $(n-1)$-forms}. {Indeed, we have} $(j^1\phi)^*(\d y^i-y^i_\mu \d x^\mu)=0$, for any holonomic section. The {\emph{Cartan ideal} is the ideal generated by the forms} $\mathcal{C}^i=\d y^i-y^i_\mu \d x^\mu$, and two forms defining the same variational problem are said to be \emph{Lepage equivalent} \cite{Krupka}.

Therefore, the objective is to search for a differential form, {the so-called} Poincaré--Cartan form $\Theta_{L}$, which is Lepage equivalent to the Lagrangian form $L=\mL \d^nx$, and whose equations of motion recover the Euler--Lagrange equations via $(j^1\phi)^*\iota_X\d\Theta_{L}=0$ for every vertical vector field $X$, so that we can define the multisymplectic form as $\Omega_{L}:=-\d\Theta_{L}$, describing thus a geometric formalism the Lagrangian problems. {The standard choice of} $\Theta_{L}$ satisfying these properties {(the only one of the form $L+\alpha_i\wedge\mathcal{C}^i$, with $\alpha_i$ semi-basic)} is (see \cite{GeometryClassicalFields})
\begin{equation}
    \Theta_{L}=\pdv{\mL}{y^i_\mu}\d y^i\wedge \d^{n-1}x_\mu-\left(\pdv{\mL}{y^i_\mu}y^i_\mu-\mL\right)\d^nx\,.
\end{equation}

Here $\d^{n-1}x_\mu$ represents the $(n-1)$-form given by 
\[
\d^{n-1}x_\mu = \iota_{\pdv{x^\mu}} \d^n x = (-1)^{\mu} \d {x^0} \wedge \cdots \wedge \widehat{\d {x^\mu}} \wedge \cdots \wedge \d x^{n-1}\,,
\]
where $\iota_{\pdv{x^\mu}}$ stands for contraction and $\widehat{\d x^\mu}$ represents the omission of that term.

{
From this expression we can identify the multimomenta $p^\mu_i$ as the coefficient multiplying the first term and the covariant (De Donder-Weyl) Hamiltonian $\mathcal{H}$ as the coefficient multiplying the second term, so that we can express the Poincaré--Cartan form in a canonical way:
\begin{equation}
    \Theta_{L}=p^\mu_i \d y^i\wedge \d^{n-1}x_\mu-\mathcal{H}\d^nx\,,
\end{equation}
and the multisymplectic form $\Omega_{L}:=-\d\Theta_{L}$:
\begin{equation}
    \Omega_{L}=\d y^i\wedge \d p^\mu_i\wedge \d^{n-1}x_\mu+\d\mathcal{H}\wedge\d^nx\,,
\end{equation}
where:
\begin{equation}
    p^\mu_i:=\pdv{\mL}{y^i_\mu},\qquad\mathcal{H}:=\pdv{\mL}{y^i_\mu}y^i_\mu-\mL\,.
\end{equation}

{When the Lagrangian is regular, namely when the transformation defined above is a (local) diffeomorphism}, the equations of motion in the Hamiltonian formalism can be computed as usual, leading to the Hamilton--De Donder--Weyl equations:
\begin{equation}
    \partial_\mu y^i=\frac{\partial\mathcal{H}}{\partial p^\mu_i},\qquad\partial_\mu p^\mu_i=-\frac{\partial\mathcal{H}}{\partial y^i}\,.
\end{equation}
}{
In intrinsic terms, the above transformation can be identified as a map 
\begin{equation}
    \operatorname{Leg}_L \colon J^1 \pi \rightarrow \bigwedge^n_2 E\,,
\end{equation}
called the \textit{Legendre transformation},
where $\bigwedge^n_2 E$ denotes the space of $n$-forms, with at most one vertical component $\dd y^i$ (see \cite{Echeverr_a_Enr_quez_1996, Echeverria_Enr_quez_2000} for more details), namely forms of the type $p \dd^n x + p^\mu_i \dd y^i\wedge \dd^{n-1} x_\mu$. In this case, $\bigwedge^n _2 E$ being a space of forms, it admits a natural differential form $\Theta = p \dd^n x + p^\mu_i \dd y^i \wedge \dd^{n-1}x_\mu$, and the Poincaré--Cartan form may be written as $\Theta_L = (\operatorname{Leg}_L)^\ast \Theta$. In particular, if we denote by $\Omega = - \d \Theta$ the canonical multisymplectic form on $\bigwedge^n _2 E$, we may write $\Omega_L = (\operatorname{Leg}_L)^\ast \Omega$.}

{The regularity of the Lagrangian is characterized in terms of a different map, the \textit{reduced Legendre transformation}, defined below.}

\subsection{Poisson brackets and graded Dirac structures}
\label{subsection:Poisson_Dirac}

In Subsection \ref{subsection:general_variational_principles}, we introduced the notion of Hamiltonian $(n-1)$-form induced by a closed form $\Omega$, and the Poisson bracket it defines. 
Let us first observe the following: If $L=\mathcal{L}d^nx \in \Omega^n(J^1 \pi)$ denotes a first order Lagrangian density, and $\Omega_{L}$ denotes the multisymplectic form it defines, {every Hamiltonian form is a conserved current}.

Indeed, suppose $\alpha \in \Omega^{n-1}(J^1 \pi)$ is such that there is a vector field $X_\alpha \in \mathfrak{X}(J^1 \pi)$ satisfying $\d \alpha = \iota_{X_\alpha} \Omega_{L}$. Then, for every field $\phi \colon \mM \rightarrow E$ solving the equations of motion we have 
\[
\d ((j^1 \phi)^\ast \alpha) = (j^1 \phi)^\ast (\d \alpha) = (j^1 \phi)^\ast (\iota_{X_\alpha} \Omega_{L}) = 0\,.
\]
We conclude that the form $(j^1 \phi)^\ast \alpha$ is closed on $\mM$, if $\phi$ is a field solving the Euler--Lagrange equations. In coordinates on $\mM$, say $\{x^\mu\}$, we have that 
\[
(j^1 \phi)^\ast \alpha = \alpha^\mu \d^{n-1}x_\mu\,,
\]
for some functions $\alpha^\mu \in \Cinfty(\mM)$. Then the condition $0 = \d ((j^1 \phi)^\ast \alpha)$ reads in coordinates as $\partial_\mu \alpha^\mu = 0$, so that the components of the $(n-1)$-form $(j^1 \phi)^\ast \alpha$ define a conservation law.

Because all the Hamiltonian forms define conservation laws, we cannot identify, as is usually done in mechanics, the space of observables with the space of Hamiltonian forms, which could even be trivial if the Lagrangian density $\mL$ does not have any nontrivial symmetry. The setting that we will employ now is that of \emph{graded Dirac structures}, developed by several authors \cite{bmr2019int.math.res., zambon_l_-algebras_2012} and recently employed by some of the authors of the present text to study classical field theory \cite{corchetes_ManoloRuben, di2025j.math.phys.} (the name `graded' will be justified in Subsection \ref{subsection:multivectors_and_Dirac-Hamiltonian}). We do not attempt to give an introduction to the general theory, but will rather present the essential ingredients of the structure induced in the particular case of classical field theories.

As we saw, the multisymplectic form may be described as the pullback of the canonical multisymplectic form on $\bigwedge^n_2 E$ via the Legendre transformation $\Omega_L = \operatorname{Leg}_L^\ast \Omega$. Although this is perhaps natural, we can perform a different operation, using the \textit{reduced Legendre transformation}, which is simply the composition of $\operatorname{Leg}_L$ with the projection
\[
\tau \colon \bigwedge^n_2 E \rightarrow \bigwedge^n_2 E \big / \bigwedge^n_1 E\,,
\]
{where $\bigwedge^n_1 E$ denotes the space generated by $\d^n x$.} We denote this map by $\operatorname{leg}_L \coloneq \tau \circ \operatorname{Leg}_L$. In coordinates, it simply reads as 
\[
p^\mu_i = \pdv{\mL}{y^i_\mu}\,, 
\]
ignoring the $p$ coordinate. It turns out that on the quotient $ \mathcal{P} \coloneq \bigwedge^n_2 E \big / \bigwedge^n_1 E$ there is also a canonical structure, a \textit{graded Dirac structure}. It is a subbundle of $\T \mathcal{P} \oplus \bigwedge^n \T^\ast \mathcal{P}$ (see \cite{corchetes_ManoloRuben}) and is defined as follows:
\[
D = \left\{ (\tau_\ast v , \alpha) \colon \iota_v \Omega = \tau^\ast \alpha\right\}\,,
\]
where $\Omega$ denotes the canonical form on $\bigwedge^n_2 E$, $v$ is a vector on $\bigwedge^n_2 E$ and $\alpha$ is a form on $\mathcal{P}$. Locally, it corresponds to the span of 
\[
\left(0, \dd^n x \right)\,, \qquad \left( \pdv{y^i}, \dd p^\mu_i \wedge \dd ^{n-1}x_\mu\right)\,, \qquad \left( - \pdv{p^\mu_i}, \dd y^i \wedge \dd^{n-1}x_\mu\right)\,.
\]

Now instead of taking the pullback by the Legendre transformation of the multisymplectic structure, we may take the pullback of the graded Dirac structure above by the reduced Legendre transformation:
\[
\operatorname{leg}_L^\ast D \coloneq \left\{ (v, \operatorname{leg}_L^\ast \alpha) \colon ((\operatorname{leg}_L)_\ast v, \alpha) \in D\right\} \subseteq \T (J^1 \pi) \oplus \bigwedge^n \T^\ast (J^1 \pi)\,.
\]
A simple local computation shows that it is generated by the following pairs:
\begin{align}
    &(0, \dd^n x) \label{eq:Dirac_structure_1}\,,\\
    &\left(\pdv{y^j}, \dd \left( \pdv{\L}{y^j_\nu}\right) \wedge \dd^{n-1}x_\nu - \pdv{\L}{y^i_\mu}{y^j} \dd y^i \wedge \dd ^{n-1}x_\mu\right)\,,\label{eq:Dirac_structure_2}\\
    &\left(\pdv{y^i_\mu}, {-} \pdv{\L}{y^i_\mu}{y^j_\nu} \dd y^j \wedge \dd^{n-1}x_{\nu}\right)\,, \label{eq:Dirac_structure_3}\\
    & (v, 0) \,, \quad v \in \ker \dd \operatorname{leg}_L\,.\label{eq:Dirac_structure_4}
\end{align}
Now we may generalize the notion of Hamiltonian form to a Hamiltonian form with respect to the graded Dirac structure just described. To avoid confusion, we will refer to these as \textit{Dirac--Hamiltonian} forms, which are defined as those forms $\alpha \in \Omega^{n-1}(J^1\pi)$ for which there is $X_\alpha \in \mathfrak{X}(J^1 \pi)$ such that $(X_\alpha, \dd \alpha) \in \operatorname{leg}_L^\ast D$. Note that, by the description above, $X_\alpha$ is necessarily vertical.

Now, an important property of the earlier set of Hamiltonian forms (the ones defined by $\Omega_{L}$) was the fact that there was a bracket defined. Recall that if $\d \alpha = \iota_{X_\alpha} \Omega_{L}$ and $\d \beta = \iota_{X_\beta} \Omega_{L}$, then $\{\alpha, \beta\} = \iota_{X_\beta}\iota_{X_\alpha} \Omega_{L} = \iota_{X_\beta} \d \alpha$. It turns out that exactly the same formula generalizes the bracket to Dirac--Hamiltonian forms, which we define as 
\[
\{\alpha, \beta\} := \iota_{X_\beta} \d \alpha = - \iota_{X_\alpha} \d \beta\,.
\]
A quick computation shows that this bracket is well defined. Also, it is not so hard to show that $\{\alpha, \beta\}$ is again Dirac--Hamiltonian, with associated vector field $-[X_\alpha, X_\beta]$ (we refer the reader to \cite{corchetes_ManoloRuben}). The bracket of Dirac--Hamiltonian forms satisfies the following:
\begin{enumerate}[\rm (i)]
    \item It is \emph{skew-symmetric}: $\{\alpha, \beta\} = - \{\beta, \alpha\}$.
    \item It satisfies the \emph{Jacobi identity}: $\{\alpha, \{\beta, \gamma\}\} + \{\beta, \{\gamma, \alpha\}\} + \{\gamma, \{\alpha, \beta\}\} = 0$. 
    \item Any basic form $f^\mu(x) \d ^{n-1} x_\mu$ is in the center of $\{\cdot, \cdot\}$, namely $\{f^\mu(x) \d^{n-1} x_\mu, \alpha\} = 0$, for every Dirac--Hamiltonian form $\alpha$.
\end{enumerate}
This endows the set of Dirac--Hamiltonian forms with a Lie algebra structure. {Note that the} Jacobiator of Hamiltonian forms, which was earlier given by the expression $-\d(\iota_{X_\alpha}\iota_{X_\beta}\iota_{X_\gamma}\Omega_{L})$, is now equal to zero for Dirac--Hamiltonian forms, since all vectors are vertical (see the formula in Proposition \ref{prop:characterization_Dirac_Hamiltonian}).

A useful characterization, which will be used in the sequel to introduce the graded bracket{,} is given as follows:

\begin{proposition}
\label{prop:characterization_Dirac_Hamiltonian}
Let $L \in \Omega^n(J^1 \pi)$ be a Lagrangian density. Then $\alpha \in \Omega^{n-1}(J^1 \pi)$ is a Dirac--Hamiltonian form if and only if there is a vertical vector field $X_\alpha \in \mathfrak{X}(J^1 \pi)$ and a semi-basic $n$-form $\varepsilon_\alpha$ such that 
\[
\dd \alpha + \varepsilon_\alpha = \iota_{X_\alpha} \Omega_L\,.
\]
\end{proposition}
\begin{proof} The proof is straightforward{; we} only need to notice that it holds for every pair in the definition of the graded Dirac structure in Eqs. \eqref{eq:Dirac_structure_1} -- \eqref{eq:Dirac_structure_4}.
\end{proof}

{In particular, the bracket of Dirac--Hamiltonian forms may also be written as $\{\alpha, \beta\} = \iota_{X_\beta} \iota_{X_\alpha} \Omega_L$, as the contraction against the semi-basic terms $\varepsilon_\alpha$ and $\varepsilon_\beta$ vanishes.}

\subsection{Multivectors and Dirac--Hamiltonian forms of lower degree}
\label{subsection:multivectors_and_Dirac-Hamiltonian}

As we will soon see, Dirac--Hamiltonian forms are the candidates to define conservation laws which are to be integrated over submanifolds of the spacetime $\mM$. Submanifolds of $\mM$, however, are not necessarily $(n-1)$-dimensional (which is the degree of the forms we have been considering in the previous discussion), and we could consider integrating differential forms of lower degree over lower-dimensional submanifolds. Hence, it is natural to ask whether the previous discussion can be extended to forms of strictly lower degree than $(n-1)$. This is the case, and it is the objective of this subsection to show the construction, which employs multivector fields.

Now we work on an arbitrary manifold $M$, which is better thought of as $J^ 1\pi$ rather than $\mM$. Let us first recall that a \emph{multivector} on a manifold $M$ is a section of the bundle $\bigwedge^p \T M \rightarrow M$. We denote by $\mathfrak{X}^p(M)$ the space of $p$-multivectors. If $\{u^a\}$ denotes a set of coordinates, locally, a $p$-multivector $X \in \mathfrak{X}^p(M)$ can be written as a linear combination of the multivectors 
\[
\pdv{u^{a_1}} \wedge \cdots \wedge \pdv{u^{a_p}}\,, \qquad \text{for} \qquad a_1 < \cdots < a_p\,.
\]
Multivectors and differential forms are dual to each other, and they are characterized by their pairing. We may use this to define \emph{contraction} of a multivector and a differential form. If $X \in \mathfrak{X}^p(M)$ and $\alpha \in \Omega^{a}(M)$, define the contraction as follows:
\begin{enumerate}[\rm (i)]
    \item If $p > a$, we set $\iota_{X} \alpha = 0$.
    \item If $p \leq a$, we define $\iota_X \alpha \in \Omega^{a-p}(M)$ to be the unique form satisfying 
    \[
    (\iota_X \alpha)(X_1, \dots, X_{a-p}) = \alpha(X \wedge X_1 \wedge \cdots \wedge X_{a-p})\,, \qquad \forall X_1, \dots, X_{a-p} \in \mathfrak{X}(M)\,.
    \]
\end{enumerate}
Dually, we may also compute the contraction of a form into a multivector, defining $\iota_\alpha X$ as 
\begin{enumerate}[\rm (i)]
    \item If $a > p$, we set $\iota_{\alpha} X = 0$.
    \item If $a \leq p$, we define $\iota_\alpha X \in \mathfrak{X}^{p-a}(M)$ to be the unique multivector satisfying 
    \[
    (\alpha_1 \wedge \cdots \wedge \alpha_{p-a}) (\iota_\alpha X) = (\alpha \wedge\alpha_1 \wedge \cdots \wedge \alpha_{p-a}) (X)\,, \qquad \forall \alpha_1, \dots, \alpha_{p-a} \in \Omega^1(M)\,.
    \]
\end{enumerate}
{As a different notation, we will employ $X \iprodleft \alpha$ instead of $\iota_{X} \alpha$, and $\alpha \iprodleft X$, instead of $\iota_{\alpha} X$. }

The contraction of multivectors on forms is what we will employ now to define lower degree Dirac--Hamiltonian forms, while contraction of forms on multivectors is the main ingredient that we will employ to later understand multivector fields as symmetries. {Before, however, we must notice that if we have a fiber bundle $\pi \colon E  \rightarrow \mM$, we can speak of a filtered notion of verticality of a multivector field on $E$: we say that a $p$-multivector $X$ is $j$-vertical if locally it is in the span of the multivectors of the type $X_1\wedge \cdots \wedge X_j \wedge U $, where the $X_i$ are vertical vectors, and $U$ is an arbitrary $(p-j)$-multivector. Locally, if $(x^\mu, y^i)$ denote fibered coordinates, a $j$-vertical multivector reads
\begin{align}
    X &= X^{i_1 \dots i_j \mu_{1} \dots \mu_{p-j}} \pdv{y^{i_1}} \wedge \cdots \wedge \pdv{y^{i_{j}}} \wedge \pdv{x^{\mu_1}} \wedge \cdots \wedge \pdv{x^{\mu_{p-j}}}\\
    &+X^{i_1 \dots i_{j+1} \mu_{1} \dots \mu_{p - (j+1)}} \pdv{y^{i_1}} \wedge \cdots \wedge \pdv{y^{i_{j+1}}} \wedge \pdv{x^{\mu_1}} \wedge \cdots \wedge \pdv{x^{\mu_{p-(j+1)}}} + \cdots\,,
\end{align}}
\hspace{-4pt}where $X^{i_1 \dots i_j \mu_1 \dots \mu_{p-j}}$, and so on, are functions of $(x, y)$.

Employing the previous contraction and Proposition \ref{prop:characterization_Dirac_Hamiltonian} the generalization of the notion of Dirac--Hamiltonian form is clear. We say that a differential form $\alpha \in \Omega^{a-1}(J^1 \pi)$ is a \emph{Dirac--Hamiltonian} form if there are a semi-basic $a$-form $\varepsilon_\alpha$ and a $1$-vertical $(n + 1 - a)$-multivector field $X_\alpha \in \mathfrak{X}^{n + 1-a}(J^1 \pi)$ satisfying 
\[
\d \alpha + \varepsilon_\alpha = \iota_{X_\alpha} \Omega_{L}\,.
\]
{Now, in a similar vein as above, the pairs $(X_\alpha, \d \alpha)$ of $(n + 1 - a)$-multivector field and Dirac--Hamiltonian $(a - 1)$-form are spanned by 
{\begin{align}
    &\left(0, \dd^{a} x_{\mu_1 \dots \mu_{n-a}}\right)\,,\\
    &\left(\pdv{^{n-a}}{^{n-a} x^{\mu_1 \dots \mu_{n-a}}} \wedge \pdv{y^j}, \dd \left( \pdv{\L}{y^j_\nu}\right) \wedge \dd^{a - 1}x_{\nu{\mu_1 \dots \mu_{n-a}}} - \pdv{\L}{y^i_\mu}{y^j} \dd y^i \wedge \dd ^{a - 1}x_{\mu{\mu_1 \dots \mu_{n-a}}}\right)\,,\\
    &\left(\pdv{^{n-a}}{^{n-a} x^{{\mu_1 \dots \mu_{n-a}}}} \wedge \pdv{y^i_\mu}, - \pdv{\L}{y^i_\mu}{y^j_\nu} \dd y^j \wedge \dd^{a - 1}x_{\nu {\mu_1 \dots \mu_{n-a}}}\right)\,, \\
    & \left(\pdv{^{n-a}}{^{n-a} x^{\mu_1 \dots \mu_{n-a}}} \wedge v, 0\right) \,, \quad v \in \ker \dd \operatorname{leg}_L\,,\label{Dirac-structure}
\end{align}
together with the pairs $(U, 0)$, where $U$ is any $2$-vertical $(n+1-a)$-multivector field. Here we are employing the notation
\begin{equation}
    \pdv{^k}{^k x^{\mu_1 \dots \mu_k}} = \pdv{x^{\mu_1}} \wedge \cdots\wedge \pdv{x^{\mu_k}} \qquad \text{and} \qquad \dd^{n - k} x_{\mu_1 \dots \mu_k} = \iota_{\partial_{\mu_{k}}} \cdots\iota_{\partial_{\mu_1}} \dd^n x\,.
\end{equation}}}We would like to remark that the elements above define a graded family of subbundles $D_{n + 1 - a} \subseteq \bigwedge^{n +1  - a} \T J^1 \pi \oplus \bigwedge^a \T^\ast J^1 \pi$ and that a form $\alpha \in \Omega^{a-1}(J^1 \pi)$ is Dirac--Hamiltonian if and only if there is a multivector field $X_\alpha \in \mathfrak{X}^{n + 1 - a}(J^1 \pi)$ satisfying $(X_\alpha, \dd \alpha) \in \Gamma \left( D_{n + 1 - a}\right)$.

The bracket can still be defined as earlier, although we introduce a sign in order to have a graded Lie algebra:
\[
\{\alpha, \beta\} := (-1)^{n-1-\deg \beta}  \iota_{X_\beta} \iota_{X_\alpha} \Omega_{L} = (-1)^{n - 1 - \deg \beta} \iota_{X_\beta} \dd \alpha\,.
\]

It might not be obvious at this step that $\{\alpha, \beta\}$ is Dirac--Hamiltonian when both $\alpha$ and $\beta$ are. {Recall} that in the case of $(n-1)$-forms the vector field associated to $\{\alpha, \beta\}$ is simply $-[X_\alpha, X_\beta]$. The same statement holds for forms of lower degree, but the bracket is no longer the Lie bracket of vector fields, but the Schouten--Nijenhuis bracket of multivector fields (see \cite{w.1974bull.acad.pol.sci.ser.sci.math.astron.phys., mar1997j.geom.phys.} and also Section \ref{section:symmetries_multivectors}) and we have that $-[X_\alpha, X_\beta]$ is a multivector field for $\{\alpha, \beta\}$.

By defining the Hamiltonian degree as the degree shift $\deg_H \beta := n - 1 - \deg \beta$ we obtain that this bracket satisfies the following properties:
\begin{enumerate}[\rm (i)]
    \item It is \emph{graded-skew-symmetric}: $\{\alpha, \beta\} = - (-1)^{\deg_H \alpha \deg_H \beta} \{\beta, \alpha\}$.
    \item It satisfies the \emph{graded Jacobi identity}:
    \begin{align}
        (-1)^{\deg_H \alpha \deg_H \gamma}\{\alpha, \{\beta, \gamma\}\}+ (-1)^{\deg_H \beta \deg_H \alpha}\{\beta, \{\gamma, \alpha\}\}\\
        + (-1)^{\deg_H \gamma\deg_H \beta}\{\gamma, \{\alpha, \beta\}\} = 0\,.
    \end{align}
    \item Basic forms are in the center, namely if $\varepsilon \in \Omega^{a-1}(J^1 \pi)$ is basic (namely the pullback of a form on $\mM$), we have that $\{\varepsilon, \alpha\} = 0$, for every $\alpha$ Dirac--Hamiltonian form.
\end{enumerate}
In particular, Dirac--Hamiltonian forms close a graded Lie algebra, where the degree is $\deg_H \alpha := n-1 - \deg \alpha$, the spatial codimension of (the submanifold to integrate) $\alpha$.

\section{The covariant phase space and special Dirac--Hamiltonian forms}

{
{Let $\pi \colon E \rightarrow \mM$ be a fiber bundle and $L \in \Omega^n (J^1 \pi)$ be a Lagrangian density.} From the multisymplectic structure on $J^1 \pi$, we can construct a presymplectic infinite-dimensional manifold on the set of solutions, by integrating the $(n+1)$-form $\Omega_L$ over an $(n-1)$-dimensional hypersurface of the spacetime (typically a Cauchy surface) to obtain a functional 2-form that takes as inputs vectors tangent to the infinite-dimensional space of solutions. This approach to studying the dynamics of field theories is called the Covariant Phase Space (CPS) formalism \cite{Helein_2011, cw1987, ks1976commun.math.phys., Gieres:2021ekc}.}

There are some technical issues which we should address. When considering $\Sols$, the space of solutions
\[
\label{eq:definition_Sols}
\Sols \coloneq \left \{\phi \in \Gamma(E) \colon (j^1 \phi)^\ast \iota_V \Omega_L = 0 \,, \forall\, V \in \T J^1 \pi \text{ vertical} \right \}\,,\]
as an {infinite-dimensional} manifold, we should be careful and state the topological {vector} space on which it is locally modelled. Depending on the nature of the problem, we may take (ordered from least general to most general) a Hilbert space, a Banach space, a Fréchet space or a LCTVS (locally convex topological vector space). However, in this text, we prefer to work formally, and not worry about smoothness in this infinite-dimensional setting (this can be justified, for instance, via the smooth sets approach \cite{Ibort_2025, gs2025j.geom.phys.}). Hence, when particularizing to each case, one should be careful in considering whether the tools used here exist in the appropriate context. 

The structure of $\Sols$ as a manifold heavily depends on the Lagrangian, and we will need to impose technical conditions to make certain computations hold.

Now consider a vector field on $\Sols$, that is, a section of the tangent bundle $\T\,\Sols$. This consists of an infinitesimal variation $\bmsf{X}\in\mathfrak{X}(\Sols)$ that preserves the equations of motion. These infinitesimal variations $\bmsf{X}$ generate a transformation on the fields that can be identified, in the finite-dimensional multisymplectic framework, with a vertical vector field $\xi$ along a solution. These satisfy the infinitesimal version of the Euler--Lagrange equations called the Jacobi equations, which take the form $(j^1\phi)^*\Lie_{\xi^{(1)}}\iota_Y\Omega_{L}=0$ for all vertical vector fields $Y$, where $\xi^{(1)}$ denotes the prolongation of the vector field to $J^1 \pi$ (see \cite{sau1989}).

{One can define a {presymplectic} structure on \bmsf{Sols} by `integrating' the $(n+1)$-form $\Omega_L$ along an appropriate $(n-1)$-submanifold (a space slice). The construction is as follows:} Let $\Sigma \hookrightarrow \mM$ be an $(n-1)$-dimensional space slice. We define the 2-form $\bomega_{L}\in\Omega^2(\Sols)$, which takes two vectors at a point $\phi \in \Sols$, say $\bmsf{X}_1,\bmsf{X}_2\in \T_\phi \Sols$, and returns:
\begin{equation}
    \bomega_L(\bmsf{X}_1, \bmsf{X}_2):=\int_{\Sigma}(j^1 \phi)^\ast \left(\iota_{\xi_2^{(1)}}\iota_{\xi_1^{(1)}}\Omega_L \right)\,,
\end{equation}
when identifying these vectors $\bmsf{X}_i$ {with} vertical vectors along $\phi$, denoted by $\xi_i$. 

{In general, $\bomega_L$ depends on the choice of the submanifold $\Sigma$. However, when $\mM$ is a globally hyperbolic manifold (so that it is diffeomorphic to $\mathbb{R} \times \Sigma$}, with $\Sigma$ a Cauchy slice), it can be proven that, under suitable decay conditions, $\bomega_L$ does not depend on the choice of Cauchy slice \cite{mv2020, cdims2022}. {Hence, we denote by $\bomega_L$ the induced form when this hypothesis is satisfied.} This construction is closely related to the analysis of local symmetries and constraints of \cite{lw1990}, and to the Peierls bracket formalism \cite{pei1952}, which builds a Poisson structure on the space of solutions directly from the retarded and advanced Green functions of the linearized equations of motion. In fact, the Poisson bracket induced by $\bomega_L$ is precisely the Peierls bracket \cite{forger2015j.math.phys., forger2005commun.math.phys.,Khavkine_2014}.


\subsection{Special Dirac--Hamiltonian forms}

In short, we have built on the space of solutions $\Sols$ a pre-symplectic structure $\bomega_{L}$. It is important to note that 
even if the vector bundle map 
\[
\label{eq:contraction}
\T\, \Sols \rightarrow \T^\ast\, \Sols\,, \qquad \bmsf{X} \mapsto \iota_{\bmsf{X}} \bomega_{L}
\]
is injective, the structure is still not referred to as symplectic, as the previous mapping {might} still fail to be surjective (the most employed terminology is weakly symplectic). In particular, unlike in finite-dimensional symplectic geometry, not every functional $\bmsf{F} \in  \Cinfty(\Sols)$ satisfies that there is a vector field $\bmsf{X}_{\bmsf{F}} \in \mathfrak{X}(\Sols)$ with
\begin{equation}
    \label{eq:admissible_functional}
    (\d \bmsf{F})|_{\phi} = \iota_{{\bmsf{X}_{\bmsf{F}}}|_{\phi}} \bomega_L\,, \qquad \forall \phi \in \Sols\,,
\end{equation}
as the range of the contraction map in Eq. \eqref{eq:contraction} may be a proper subspace.
The functionals $\bmsf{F} \in \Cinfty(\Sols)$ for which Eq. \eqref{eq:admissible_functional} holds are referred to as \emph{admissible functionals}. The space of admissible functionals is denoted by $\Cinfty_{\operatorname{ad}}(\Sols)$.

For the considerations that we will make later, it will be important to consider `vector fields' $\bmsf{X} \in \mathfrak{X}(\Sols)$ for which $\bmsf{X}|_{\phi}$, when identified with a vector field along $\phi \in \Gamma(E)$, is a distributional section. The main reason for this is that the functionals $\bmsf{F} \in \Cinfty(\Sols)$ are inherently taken to be supported on a submanifold of a space slice $\mathcal{A} \subset \Sigma \subset \mM$ (essentially by integrating a certain differential form).

If the vector fields associated to two different functionals $\bmsf{X_F}$ and $\bmsf{X_G}$ are well-behaved enough (for instance, with supports on transversal submanifolds), the \emph{Poisson bracket} 
\[
\{\bmsf{F}, \bmsf{G}\} := \bomega_{L} \left(\bmsf{X_F}, \bmsf{X_G}\right) \in \Cinfty_{\operatorname{ad}}( \Sols)
\]
is well defined and is again an admissible functional. This bracket is clearly skew-symmetric and, using the usual properties of Cartan calculus, we can prove that the Jacobi identity also holds:
\[
\{\bmsf{F}, \{\bmsf{G}, \bmsf{H}\}\} + \{\bmsf{G},\{ \bmsf{H}, \bmsf{F}\}\} +  \{\bmsf{H}, \{\bmsf{F}, \bmsf{G}\}\} = 0\,.
\]

Again, one should be careful with the brackets of admissible functionals as in Eq. \eqref{eq:admissible_functional} for which the associated `vector field' $\bmsf{X}_{\bmsf{F}}$ is distributional. In the examples considered in this text, the distributions appearing have transversal support, so that multiplying them makes sense (see \cite{hormander2003analysis1}).

An easy way of building functionals $\bmsf{F} \in \Cinfty(\Sols)$ (in general, in any manifold of sections) is to integrate differential forms. Namely, having fixed an oriented $(a-1)$-dimensional manifold $\mathcal{A}$, we may define a map 
\[
\Omega^{a- 1}(J^1 {\pi}) \times \Cinfty(\mathcal{A}, \mM) \longrightarrow \Cinfty(\Sols)\,,
\]
by assigning to each pair $(\alpha, i)$, with $\alpha \in \Omega^{a-1}(J^1 {\pi})$ and smooth $i \colon \mathcal{A} \rightarrow \mM$ the functional 
\[
\bmsf{F}_{\alpha, i}\in \Cinfty(\Sols)\,, \qquad \bmsf{F}_{\alpha, i}[\phi] := \int_\mathcal{A} (j^1 \phi \circ i) ^\ast \alpha\,.
\]
Again, for this to define an actual functional, one should keep in mind convergence issues: either $\mathcal{A}$ is taken to be compact, $\alpha$ to have compact support over $\mM$ and $i$ to be proper, or the fields to have some decaying property.


Since we aim to find general conservation laws (we refer the reader to Section \ref{section:conserved_charges}),
we would like to characterize those forms for which the ``evolution'' of $\bmsf{F}_{\alpha, i}$ under variations of the submanifold $\mathcal{A}$ is zero. More generally, we characterize those $\alpha$ for which we can control the variation of $\bmsf{F}_{\alpha, i}$ under the change of $i$. That is, there exists a semi-basic $a$-form $\beta$ such that for every $1$-parameter family of maps $i_\lambda \colon \mathcal{A} \rightarrow \mM$ with $\lambda \in [0,1]$, we have
\[
\label{eq:controlled_variation_submanifolds}
\bmsf{F}_{\alpha, i_1}[\phi] - \bmsf{F}_{\alpha, i_0}[\phi] = \int_{\mathcal{A} \times [0,1]} (j^1 \phi \circ i)^\ast \beta\,,
\]
where $i(x, \lambda) = i_\lambda(x)$ {(here $\mathcal{A} \times [0,1]$ is oriented so that $\partial(\mathcal{A} \times [0,1]) = \mathcal{A} \times \{1\} - \mathcal{A} \times \{0\}$)}. In principle, $\beta$ depends on $\mathcal{A}$, but we will see that it is a local property (Eq. \eqref{eq:evolution_equation}) hence it does not. If $\beta = 0$, this recovers the notion of conserved form (see Section \ref{section:conserved_charges}). 

Notice that, by Stokes' Theorem, this is equivalent to
\begin{equation}
\begin{split}
   \int_{\mathcal{A} \times [0, 1]}(j^1 \phi \circ i)^\ast \beta &= \bmsf{F}_{\alpha, i_1}[\phi] - \bmsf{F}_{\alpha, i_{{0}}}[\phi] \\&= \int_{\partial (\mathcal{A} \times [0,1])} (j^1 \phi \circ {i})^\ast \alpha\\
    &= \int_{\mathcal{A} \times [0,1]} (j^1 \phi \circ {i})^\ast (\dd \alpha)\,.
\end{split}
\end{equation}
In particular, since the family of variations $i_\lambda$ is arbitrary, we obtain that this is the case if, and only if, 
\[
\label{eq:evolution_equation}
(j^1 \phi)^\ast (\dd \alpha) = \beta \circ (j^1 \phi)\,, 
\]
for every solution $\phi \in \Sols$ and some fixed semi-basic $\beta$. In particular, $\beta$ does not depend on $\mathcal{A}$. {These forms can be characterized assuming certain properties on the PDE defined by $L$. The main requirement is that infinitesimal solutions, namely decompositions at a point
\[
\T_{{j^1_x \phi}} J^1 {\pi} = \ker \dd (\pi \circ \pi^1_0) \oplus \mathcal{H}\,,
\]
where $\mathcal{H}$ solves infinitesimally the equations of motion, may be extended to a local solution $\phi$. The precise statement is the following:} 

\begin{theorem} 
    \label{thm:characterization_special_Hamiltonians}
    Suppose that at every jet $j^1_x \phi \in J^1 \pi$, and for every holonomic decomposition 
    \[
        \T_{j^1_x \phi} J^1 \pi = \ker \dd (\pi \circ \pi^1_0) \oplus \mathcal{H}
    \] 
    into a vertical and {a} horizontal subspace such that $\iota_X \Omega_L |_{\mathcal{H}} = 0$, for all vertical $X \in \mathfrak{X}(J^1 \pi)${,} there is a local solution satisfying $\mathcal{H} = (j^1 \phi)_\ast \T_x \mathcal{M}$. Let $\alpha \in \Omega^{a-1}(J^1 \pi)$ be a differential form such that $(j^1 \phi)^\ast (\dd \alpha)$ depends affinely on the second derivatives of $\phi$ (this is the case, for instance, if no $\dd y^i_\mu$ appears in $\alpha$). Then $\alpha$ satisfies Eq. \eqref{eq:evolution_equation} for some $\beta$ if, and only if, for every closed and basic $\varepsilon \in \Omega^{n -a}(\mM)$ we have that $\varepsilon \wedge \alpha$ is a Dirac--Hamiltonian form up to a contact element.
\end{theorem}
\begin{proof} {Notice first that Eq. \eqref{eq:evolution_equation} is stable under exterior product with closed and basic $(n-a)$-forms. Indeed, if $(j^1 \phi)^\ast( \dd \alpha) =  \beta \circ (j^1 \phi)$, for every local solution $\phi$, then 
\[
(j^1 \phi)^\ast \dd (\varepsilon \wedge \alpha) = (-1)^{n-a}\varepsilon  \wedge (j^1 \phi)^\ast (\dd \alpha) = (-1)^{n-a} (\varepsilon \wedge \beta) \circ j^1 \phi\,,  
\]
which also satisfies Eq. \eqref{eq:evolution_equation}, as the right hand side is semi-basic. In fact, if the above equation holds for every closed and basic $(n-a)$-form $\varepsilon$, then Eq. \eqref{eq:evolution_equation} holds as well. Therefore, we may restrict to the case where $\alpha$ is an $(n-1)$-form.} Suppose that $\alpha \in \Omega^{n-1}(J^1 \pi)$ is such that there is a semi-basic $n$-form $\beta \in \Omega^{n} (J^1 \pi)$ with $(j^1 \phi)^\ast (\dd \alpha) = \beta \circ j^1 \phi$, for all solutions. We will show that there is a contact element $\eta \in \Omega^{n}(J^1 \pi)$ and a vertical vector field $X_\alpha \in \mathfrak{X}(J^1 \pi)$ such that 
\[
\dd \alpha - \beta = \iota_{X_\alpha} \Omega_L + \eta \,,
\]
which will finish the proof. Indeed{,} the forms of the type $\gamma = \iota_{X} \Omega_L + \eta$, with $X$ vertical and $\eta$ a contact element are characterized, as a quick computation in linear algebra shows, as those forms whose restriction to $\mathcal{H}$ depends affinely on the second derivatives and which are annihilated by every infinitesimal solution. Since we have $(j^1 \phi)^\ast (\dd \alpha - \beta) = 0$, for all solutions, and we are assuming that every infinitesimal solution can be extended to a solution, we prove the result. {The converse is immediate, since contact forms, and $\iota_X \Omega_L$ with $X$ vertical, vanish when pulled back by solutions.}
\end{proof}

\begin{Def}[Special {Dirac--}Hamiltonian forms \cite{corchetes_ManoloRuben}]
    The forms satisfying Theorem \ref{thm:characterization_special_Hamiltonians}, namely those $\alpha$ for which $\varepsilon \wedge \alpha$ is Dirac--Hamiltonian up to a contact form are called \textit{special Dirac--Hamiltonian forms up to a contact element}. If the contact element $\eta$ can be taken to be zero, we simply refer to them as \textit{special Dirac--Hamiltonian forms}. 
\end{Def}

\subsection{Some considerations in multilinear algebra}

{
Let us justify the name by proving that special Dirac--Hamiltonian forms are actually Dirac--Hamiltonian. We would like to highlight that the computation that proves this result can be done in a context a little bit more general, and only depends on multilinear algebra. Because we will need these computations afterwards, we include them now. Also, because basic forms are in the center of the bracket, we can safely ignore semi-basic terms in this section. Hence, in order not to overcomplicate the notation, we work `up to basic terms' throughout these multilinear-algebraic considerations.}
{
\begin{proposition}
\label{prop:first_proposition_special_Hamiltonian}
Let $\pi \colon Y \rightarrow X$ be a surjective map between vector spaces. Set $n = \dim X$ and denote by $(e_1, \dots{,} e_n, u_1, \dots, u_m)$ an adapted basis to $\pi$. Suppose that there is a subspace of forms in $Y$, which we denote by $S \subseteq \bigwedge^n Y^ \ast$ generated by 
\[
\omega \coloneq e^1 \wedge \cdots \wedge e^n \,, \qquad \gamma_A  = \gamma_{Ai}^{\mu}\omega_\mu \wedge u^i
\]
where the form $\omega_\mu$ denotes $\iota_{e_\mu} \omega$. Then, a form $\alpha \in \bigwedge^{a} Y^\ast$ satisfies that $\varepsilon \wedge \alpha \in S$, for every basic $(n - a)$-form $\varepsilon$  if, and only if, there is a family of multivectors $U^A \in \bigwedge^{n - a} Y$ such that
\begin{enumerate}[\rm (i)]
    \item We have $\alpha = \iota_{U^A} \gamma_A$ up to basic terms.
    \item For every basic $(n - a)$-form $\varepsilon$, we have that 
    \[
    \varepsilon \wedge \alpha = (n +1- a) \cdot \left(\iota_\varepsilon U^A\right) \cdot  \gamma_A\,,
    \]
    up to basic terms.
\end{enumerate}
\end{proposition}
\begin{proof} The implication from right to left follows trivially. For the other one, let $\alpha \in \bigwedge^a Y^\ast$ be a form satisfying the hypotheses of the proposition. Then, a quick computation shows that for it to satisfy $\varepsilon \wedge \alpha \in S$, for every basic $(n-a)$-form $\varepsilon$, it necessarily reads, in this basis, as
\[
\alpha = \alpha^{\mu_1 \dots \mu_{n + 1 - a}}_i \omega_{\mu_1 \dots \mu_{n + 1 - a}} \wedge u^i\,,
\]
up to basic terms. Here, summation is assumed for $\mu_1 < \cdots < \mu_{n +1-a}$, and set $\varepsilon = e^{\nu_1} \wedge \cdots \wedge e^{\nu_{n - a}}$, for $\nu_1 < \cdots < \nu_{n -a}$. Then, as a quick computation shows, the condition $\varepsilon \wedge \alpha \in S$ reads as (here we are employing the formula $e^{\nu_1} \wedge \cdots \wedge e^{\nu_{n -a}} \wedge \omega_{\mu_1 \dots \mu_{n + 1 - a}} = \delta^{\mu \nu_1 \dots \nu_{n - a}}_{\mu_1 \dots \mu_{n + 1- a}} \omega_\mu$)
\[
\varepsilon \wedge \alpha = \alpha^{\mu \nu_1 \dots \nu_{n - a} }_i \omega_\mu \wedge u^i  + \text{basic terms}= U^{A\nu_1 \dots \nu_{n - a}} \gamma^{\mu}_{A i} \omega_\mu \wedge u^i+ \text{basic terms}\,,
\]
for certain constants $U^{\nu_1 \dots \nu_{n-a} A}$, namely $\alpha^{\mu\nu_1 \dots \nu_{n - a}}_i=  U^{A\nu_1 \dots \nu_{n-a}} \gamma^{\mu}_{A i}$. Define the multivectors 
\[
\qquad U^A \coloneq \frac{1}{n + 1 - a} U^{A \nu_1 \dots \nu_{n - a}} e_{\nu_1} \wedge \cdots \wedge e_{\nu_{n - a}} \,.
\]
Now let us compute the contraction $\iota_{U^A} \gamma_A$. We have that:
\begin{align}
    \iota_{U^A} \gamma_A &= \frac{1}{n + 1 - a}U^{A \nu_1 \dots \nu_{n - a}} \gamma^{\mu}_{A i} \omega_{\mu \nu_1 \dots \nu_{n - a}} \wedge u^i\\
    & = \frac{1}{n + 1 - a}\alpha^{\mu \nu_1 \dots \nu_{n -a}}_i \omega_{\mu \nu_1 \dots \nu_{n - a}} \wedge u^i\\
    & = \alpha^{\mu_1 \dots \mu_{n + 1-a}}_i \omega_{ \mu_1 \dots \mu_{n + 1 - a}} \wedge u^i \,,
\end{align}
the last equality coming from the assumption that summation is over ordered indices. 
\end{proof}}

{
\begin{proposition}
\label{prop:contraction_by_1_form}
In the notation of Proposition \ref{prop:first_proposition_special_Hamiltonian}, if $\alpha \in \bigwedge^a Y^\ast$, for $a <n$, satisfies the hypotheses, so does $\varepsilon \wedge \alpha$, for any basic $1$-form $\varepsilon \in X^\ast$ and we have that the associated families of multivector fields are related by 
\[
U^A_{\varepsilon \wedge \alpha} = (-1)^{n + 1 - a} \frac{n + 1 - a}{n - a} \iota_\varepsilon U^A_\alpha\,,
\]
where $U^A_{\varepsilon \wedge \alpha}$ and $U^A_{\alpha}$ denote the family of multivectors associated to $\varepsilon \wedge \alpha$ and $\alpha$, respectively.
\end{proposition}}

\begin{proof} Under the notation of Proposition \ref{prop:first_proposition_special_Hamiltonian}, let $\varepsilon_0 =e^\sigma  \in X^\ast$, and $\varepsilon = e^{\nu_2} \wedge \cdots \wedge e^{\nu_{n  - a}}$. The proof follows by the observation that 
\begin{align}
e^{\nu_2} \wedge \cdots \wedge e^{\nu_{n - a}} \wedge e^{\sigma} \wedge \alpha = U^{A\nu_2 \dots \nu_{n - a} \sigma} \gamma_A + \text{terms involving only $\omega$}\,,
\end{align}
where $U^{A\nu_2 \dots \nu_{n - a} \sigma}$ are the constants obtained by repeating the computation above for $\alpha$.
In particular, by the definition in the proof we have that we may take 
\[
U^A_{\varepsilon_0 \wedge \alpha} = \frac{1}{n -a} U^{A\nu_2 \dots \nu_{n - a} \sigma} e_{\nu_2} \wedge \cdots \wedge e_{\nu_{n - a}} = (-1)^{n + 1 - a} \frac{n + 1 - a}{n - a} \iota_{\varepsilon_0} U^A_\alpha\,,
\]
finishing the proof.
\end{proof}

\subsection{Properties of special Dirac--Hamiltonian forms}

Regarding the subspace of special Dirac--Hamiltonian forms, the above computations imply the following:

\begin{theorem}
\label{thm:properties_special_ham}
We have that special Dirac--Hamiltonian forms satisfy:
\begin{enumerate}[\rm (i)]
    \item If $\alpha$ is a special Dirac--Hamiltonian form, it is Dirac--Hamiltonian and it has an associated Hamiltonian multivector field $X_\alpha \in \mathfrak{X}^{n + 1 - a}(J^1 \pi)$ such that for every closed and basic $\varepsilon \in \Omega^{n - a}(\mM)$ we have that $
      (n + 1 - a) \cdot \iota_{\varepsilon} X_\alpha$ is a Hamiltonian vector field of $\varepsilon \wedge \alpha$.
     \item If $\alpha \in \Omega^{a - 1}(J^1 \pi)$ is a special Dirac--Hamiltonian form, and $\varepsilon_0 \in \Omega^1(\mM)$ is a closed and basic $1$-form, then the multivector $(-1)^{n + 1 - a} \frac{n + 1 - a}{n - a} \iota_{\varepsilon_0} X_\alpha$ is a multivector satisfying the properties of \textrm{(i)} {for $\varepsilon_0 \wedge \alpha$}, if $X_\alpha$ satisfies them too. We will simply write this as
     \[
     X_{\varepsilon_0 \wedge \alpha} = (-1)^{n + 1 - a} \frac{n +1  - a}{n - a} \iota_{\varepsilon_0} X_\alpha\,.
     \]
    \item If $\alpha$ and $\beta$ are semi-basic special {Dirac--}Hamiltonian forms, $\alpha \wedge \beta$ is special {Dirac--}Hamiltonian and we have
    \[
    \{\alpha \wedge \beta, \gamma\} = \{\alpha, \gamma\} \wedge \beta + \alpha \wedge \{\beta, \gamma\}\,,
    \]
    for every Dirac--Hamiltonian $(n-1)$-form $\gamma$.
    \item If $\alpha \in \Omega^{a-1}(J^1 \pi)$ and $\beta \in \Omega^{b - 1}(J^1 \pi)$ are special Dirac--Hamiltonian forms, with $a , b < n$ and $\varepsilon_0 \in \Omega^1(\mM)$ is a closed and basic $1$-form, we have 
    \[
    \{\alpha, \varepsilon_0 \wedge \beta\} = \frac{n +1  - b}{n - b} \Big( (-1)^{n +1  - b} \{\varepsilon_0 \wedge\alpha, \beta\} + \varepsilon_0 \wedge \{\alpha, \beta\}\Big)\,.
    \]
    \item If $\alpha \in \Omega^{a - 1}(J^1 \pi)$ and $\beta \in \Omega^{b - 1}(J^1 \pi)$ are special Dirac--Hamiltonian forms, so is $\{\alpha, \beta\}$.
    \item For every special Dirac--Hamiltonian $\alpha \in \Omega^{a-1}(J^1 \pi)$ and $\beta \in \Omega^{b-1}(J^1 \pi)$, with $b < n$, and every closed and basic $1$-form $\varepsilon_0$, we have 
    \[
    \{\alpha, \varepsilon_0 \wedge \beta\} = \frac{n + 1 - b}{2n + 1 - (a + b)} \varepsilon_0 \wedge \{\alpha, \beta\}.
    \]
    \item For every special Dirac--Hamiltonian forms $\alpha \in \Omega^{a-1}(J^1 \pi)$ and $\beta \in \Omega^{b-1}(J^1 \pi)$, and every pair of closed and basic $(n - a)$-form and $(n - b)$-form, which we denote by $\varepsilon_1$ and $\varepsilon_2$, we have 
    \[
    \{\varepsilon_1 \wedge \alpha, \varepsilon_2 \wedge \beta\} = \frac{(n + 1 -a )! (n + 1 - b)!}{(2n +1 - (a+b))!} \varepsilon_1 \wedge \varepsilon_2 \wedge \{\alpha, \beta\}\,.
    \]
\end{enumerate}
\end{theorem}

\begin{proof}
\begin{enumerate}[\rm (i)]
    \item Notice first that if a form $\alpha \in \Omega^{a - 1}(J^1 \pi)$ is special Dirac--Hamiltonian, then by the characterization of Proposition \ref{prop:characterization_Dirac_Hamiltonian}, we have that $\dd \alpha$ satisfies the conditions imposed on Proposition \ref{prop:first_proposition_special_Hamiltonian} for the (point-wise) subspace generated by
    \[
    \omega = \dd^n x  \qquad \text{and} \qquad  \iota_{X} \Omega_L \,, \text{ with } X\in \mathfrak{X}(J^1 \pi) \text{ vertical}\,.
    \]
    Denote by $X_A$ a set of generators of the vertical space with respect to the projection $J^1 \pi \rightarrow \mM$. Then, Proposition \ref{prop:first_proposition_special_Hamiltonian} implies that there is a family of multivectors $U^A \in \mathfrak{X}^{n - a}(J^ 1 \pi)$ such that 
    \[
    \dd \alpha = \iota_{U^A} \iota_{X_A} \Omega_L + \text{semi-basic terms}
    \]
    and such that 
    \[
    \varepsilon \wedge \dd \alpha = (n + 1 - a) \cdot (\iota_\varepsilon U^A) \iota_{X_A} \Omega_L + \text{semi-basic terms}\,.
    \]
    In particular, we may take 
    \[
    X_\alpha \coloneq X_A \wedge U^A\,,
    \]
    which clearly satisfies that $\dd \alpha = \iota_{X_\alpha} \Omega_L + \text{semi-basic term}$, so that $\alpha$ is Dirac--Hamiltonian, and that $(n + 1 - a)\iota_{\varepsilon} X_\alpha$ is a Hamiltonian vector field of $\varepsilon \wedge \alpha$, for every closed and basic $\varepsilon \in \Omega^{n - a}(\mM)$, as
    \begin{align}
        \dd (\varepsilon \wedge \alpha) &= (-1)^{n - a} \varepsilon \wedge \dd \alpha  \\
        & = (-1)^{n - a} (n + 1 - a) (\iota_\varepsilon U^A) \iota_{X_A} \Omega_L + \text{semi-basic terms} \\
        & = ( n + 1 - a) (\iota_\varepsilon X_\alpha) \iprodleft \Omega_L + \text{semi-basic terms}\,.
    \end{align}
    \item It follows by a {straightforward} application of \textrm{(i)} and Proposition \ref{prop:contraction_by_1_form}.
    \item It follows from the observation that a form $\alpha$ (also $\alpha \wedge \beta$) is special Dirac--Hamiltonian if and only if $\dd \alpha$ satisfies that $\varepsilon \wedge \dd \alpha$, in light of Proposition \ref{prop:characterization_Dirac_Hamiltonian}, is in the bundle generated by
        \[
    \omega = \dd^n x  \qquad \text{and} \qquad  \iota_{X} \Omega_L \,, \text{ with } X\in \mathfrak{X}(J^1 \pi) \text{ vertical}\,,
    \]
    for every $\varepsilon$ semi-basic (not necessarily closed) $(n-a)$-form. Hence, since both $\alpha$ and $\beta$ are semibasic, $\alpha \wedge \beta$ satisfies this property and is special Dirac--Hamiltonian. The formula can be obtained as follows:
    \begin{align}
    \{\alpha \wedge \beta, \gamma\}& = \iota_{X_\gamma}(\dd \alpha \wedge \beta + (-1)^{\deg \alpha} \alpha \wedge \dd \beta)  \\
    &= \{\alpha, \gamma\}\wedge \beta  + \alpha \wedge \{\beta, \gamma\}\,,
    \end{align}
    as $X_\gamma$ is vertical and both $\alpha$ and $\beta$ are semi-basic.
    \item Let $X_\beta$ and $X_{\varepsilon \wedge \beta}$ denote multivector fields satisfying the properties of \textrm{(i)} and \textrm{(ii)}. Then, we have 
    \[
    \{\alpha, \varepsilon_0 \wedge \beta\} = (-1)^{n -1 - b} \iota_{X_{\varepsilon_0 \wedge \beta}} \dd \alpha = \frac{n + 1 - b}{n -b} (\iota_{\varepsilon_0} X_\beta) \iprodleft \dd \alpha\,.
    \]
    Now we apply the general formula of linear algebra $\iota_{X}(\varepsilon_0 \wedge \alpha) = (\iota_{\varepsilon_0} X) \iprodleft \alpha + (-1)^{\deg X} \varepsilon_0 \wedge \iota_X \alpha$ , with $\varepsilon_0$ a $1$-form to obtain 
\begin{align}
    \{\alpha, \varepsilon_0 \wedge \beta\} &= \frac{n + 1 - b}{n - b}\iota_{X_\beta } \left( \varepsilon_0 \wedge \dd \alpha\right) - (-1)^{n + 1 - b} \frac{n + 1 - b}{n - b} \varepsilon_0 \wedge \iota_{X_\beta} \dd \alpha\\
    &= \frac{n +1  - b}{n - b} \left( (-1)^{n + 1- b} \{\varepsilon_0 \wedge \alpha, \beta\} + \varepsilon_0 \wedge \{\alpha, \beta\}\right)\,.
\end{align}

\item If one of the forms is of degree $(n - 1)$, say $\beta$, it follows from the identity $\varepsilon \wedge \{\alpha, \beta\} = \{\varepsilon \wedge {\alpha,} \beta\}$, valid for closed and basic $\varepsilon$ and proved as in \textrm{(iii)}. We then employ an iterative argument using the formula in \textrm{(iv)}. Indeed, suppose that we have proved the result if ${\deg \alpha+  \deg \beta} \geq j$, for some index $j$. Let us prove it for $\deg \alpha+ \deg \beta = j - 1$, with $\deg \alpha, \deg \beta < n -1$. It is enough to show that for every closed and basic $1$-form $\varepsilon_0$, we have that $\varepsilon_0 \wedge \{\alpha, \beta\}$ is a special Dirac--Hamiltonian form. This, in turn, follows by applying the induction hypothesis to the expression 
\[
\label{eq:system_of_equations}
\varepsilon_0 \wedge \{\alpha, \beta\} = \frac{n - b}{n + 1 - b} \{\alpha, \varepsilon_0 \wedge \beta\} + (-1)^{n - b} \{\varepsilon_0 \wedge \alpha, \beta\}\,.
\]
\item Notice that if $\alpha$ has degree $(n -1)$ it follows from the identity used in \textrm{(v)}, together with graded skew-symmetry. Hence, we assume $\deg \alpha, \deg \beta < n -1$. By interchanging the roles of $\alpha$ and $\beta$ in Eq. \eqref{eq:system_of_equations} (and applying graded skew-symmetry) we obtain
\[
\label{eq:system_of_equations_2}
\varepsilon_0 \wedge \{\alpha, \beta\} = \{\alpha, \varepsilon_0 \wedge \beta\} + (-1)^{n - b} \frac{n - a}{n + 1 - a}\{\varepsilon_0 \wedge \alpha, \beta\}\,.
\]
Notice that Eq. \eqref{eq:system_of_equations} and Eq. \eqref{eq:system_of_equations_2} define a system of equations, which may be written as 
\[
\renewcommand{\arraystretch}{1.6}
\begin{pmatrix}
  \dfrac{n-b}{n+1-b} & (-1)^{n-b} \\
  1 & (-1)^{n-b}\,\dfrac{n-a}{n+1-a}
\end{pmatrix}
\begin{pmatrix}
  \{\alpha, \varepsilon_0 \wedge \beta\} \\
  \{\varepsilon_0 \wedge \alpha, \beta\}
\end{pmatrix}
=
\begin{pmatrix}
  \varepsilon_0 \wedge \{\alpha, \beta\} \\
  \varepsilon_0 \wedge \{\alpha, \beta\}
\end{pmatrix}\,.
\]
Solving this system of equations we obtain
\[
\{\alpha, \varepsilon_0 \wedge \beta\} = \frac{n + 1 - b}{2n + 1 - (a + b)} \varepsilon_0 \wedge \{\alpha, \beta\}\,.
\]
\item It follows by applying iteratively the formula from \textrm{(vi)} to decomposable components. First, we obtain
\[
\{\varepsilon_1 \wedge \alpha, \varepsilon_2 \wedge \beta\} = \varepsilon_2 \wedge \{\varepsilon_1 \wedge \alpha, \beta\}\,. 
\]
Now writing
\[
\{\varepsilon_1 \wedge \alpha, \varepsilon_2 \wedge \beta\} = - \varepsilon_2 \wedge \{\beta, \varepsilon_1 \wedge \alpha\}
\]
and applying the formula again we obtain
\begin{align}
    \{\varepsilon_1 \wedge \alpha, \varepsilon_2 \wedge \beta\} &= - \frac{(n +1 - (n - 1)) \cdots (n +1 - a)}{(2n + 1 - (n -1 + b)) \cdots (2n + 1- (a+ b))}\varepsilon_2 \wedge \varepsilon_1 \wedge \{\beta, \alpha\}\\
    &= -\frac{(n +1 - a)! (n +1 - b)!}{(2n + 1 - (a+b))!} \varepsilon_2 \wedge \varepsilon_1 \wedge \{\beta, \alpha\}\\
    &= \frac{(n +1 - a)! (n +1 - b)!}{(2n + 1 - (a+b))!} \varepsilon_1 \wedge \varepsilon_2 \wedge \{\alpha, \beta\}\,,
\end{align}
finishing the proof.
\end{enumerate}
\end{proof}

\subsection{Admissible functionals and the relationship between the brackets in the CPS and the multisymplectic formalism}

From the discussion in the previous subsections, we have that those Dirac--Hamiltonian forms {whose integration over submanifolds is controlled as in Eq. \eqref{eq:controlled_variation_submanifolds} are precisely the special Dirac--Hamiltonian forms}. We also proved that this family of forms has very good properties: in particular, they define a subalgebra. It is the objective of this subsection to relate the bracket of special Dirac--Hamiltonian forms to the bracket of admissible functionals.

{As earlier, we fix a space slice $\Sigma$. In order to compare both brackets we will need a couple of submanifolds $\mathcal{A}$ and $\mathcal{B}$ of $\Sigma$, which we will assume to be compact and without boundary. Since $\Sigma$ is, in principle{,} arbitrary, the following discussion works for any $\mathcal{A}$ and $\mathcal{B}$ lying {in} the same space slice. In order to avoid confusion, we will refer to the codimension of $\mathcal{A}$ as a submanifold of $\Sigma$ as the {spatial} codimension of $\mathcal{A}$, namely 
\[
\codim \mathcal{A} = n - 1 - \dim \mathcal{A}\,.
\]}
\hspace{-6pt}As some first observations, notice that if we have special Dirac--Hamiltonian forms $\alpha \in \Omega^{a-1}(J^1 \pi)$ and $\beta \in \Omega^{b-1}(J^1 \pi)$, then $\{\alpha, \beta\} \in \Omega^{(a-1) + (b-1) - (n-1)}(J^1 \pi)$. In particular, if $\alpha$ and $\beta$ are to be integrated over $(a-1)$-dimensional (namely spatial codimension $(n-a)$) and $(b-1)$-dimensional submanifolds (namely spatial codimension $(n-b)$) of $\mM$, respectively, we have that $\{\alpha, \beta\}$ is to be integrated over submanifolds of spatial codimension 
\[
n- 1 - ((a-1) + (b-1) - (n-1)) =(n- a) + (n - b) = \codim \mathcal{A} + \codim \mathcal{B}\,.
\]
If $\mathcal{A}$ and $\mathcal{B}$ are transversal to each other in $\Sigma$, a submanifold with the above codimension is precisely $\mathcal{A} \cap \mathcal{B}$. Therefore, it is natural to try and compare
\[
\{\bmsf{F}_{\alpha, i_A}, \bmsf{F}_{\beta, i_B}\} \qquad \text{and} \qquad \bmsf{F}_{\{\alpha, \beta\} , j}\,,
\]
where $i_A \colon \mathcal{A} \rightarrow \Sigma$ and $i_B \colon \mathcal{B} \rightarrow \Sigma$ are embeddings, and $j \colon i_A(\mathcal{A}) \cap i_B (\mathcal{B})  \rightarrow \Sigma$ denotes the natural inclusion of the intersection. In fact, we will show that these coincide up to an explicit combinatorial constant. Before proving the result, let us notice that for some special Dirac--Hamiltonian form, the Hamiltonian vector field of the admissible functional $\bmsf{F}_{\alpha, i_{\mathcal{A}}}$ can be computed from the associated multivector field $X_\alpha$ of Theorem \ref{thm:properties_special_ham} \textrm{(i)} and the distributional closed $(n - a)$-form $\delta_\mathcal{A}$ (see \cite{derham1984diffmanifolds, hormander2003analysis1} for further details on distributional sections), defined uniquely by the property 
\[
\int_\mathcal{A} (i_\mathcal{A})^\ast \alpha = \int_\Sigma \left(\delta_\mathcal{A} \wedge \alpha\right)\,.
\]
Indeed, for any vertical vector field $\xi$ along $\phi \in \Sols$, since $\mathcal{A}$ does not have boundary, we have
\begin{align}
(\dd_\phi \mathbf{F}_{\alpha, i_{\mathcal{A}}})(\xi) &= \int_{\mathcal{A}} (j^1 \phi \circ i_\mathcal{A})^\ast \Lie_\xi \alpha\\
& = \int_{\mathcal{A}} (j^1 \phi \circ i_\mathcal{A})^\ast \iota_\xi (\dd \alpha)\\
&= \int_{\Sigma} (j^1 \phi )^\ast (\delta_\mathcal{A} \wedge \iota_\xi (\dd \alpha))\\
&= (-1)^{n - a}\int_{\Sigma} (j^1 \phi )^\ast\iota_\xi  (\delta_\mathcal{A} \wedge (\dd \alpha))\\
&= \int_{\Sigma} (j^1 \phi )^\ast\iota_\xi  {\dd (\delta_\mathcal{A} \wedge  \alpha)}\\
&= (n +1 - a)\int_\Sigma (j^1 \phi)^\ast\iota_\xi \left( \left(\iota_{\delta_{\mathcal{A}}} X_\alpha\right) \iprodleft \Omega_L\right)\,.
\end{align}
Note that, in the last equation, we are making a slight abuse of language, as $\delta_\mathcal{A}$ is a distributional $(n - a)$-form on $\Sigma$, rather than on $\mM$, so that contraction on $X_\alpha$ is not immediately defined. Nevertheless, because of the properties of special Hamiltonian forms the pullback of $(j^1 \phi)^\ast\iota_\xi \left( \left(\iota_{\delta_{\mathcal{A}}} X_\alpha\right) \iprodleft \Omega_L\right)$ to $\Sigma$ is independent on the extension of $\delta_\mathcal{A}$.

In order to conclude that we may write
\[
\label{eq:Hamiltonian_vector_field}
\dd_\phi \mathbf{F}_{\alpha, i_{\mathcal{A}}} = (n + 1 - a)\left( \iota_{\delta_\mathcal{A}} X_\alpha \right) \iprodleft \bomega_L\,,
\]
we need to guarantee that $\iota_{\delta_\mathcal{A}} X_\alpha$ can be taken as a vector tangent to $\Sols$. Namely, that it can be taken to solve the linearized {equations}. Not every form defines an admissible functional, but under some conditions on the form $\alpha$, and on the PDE defined by the Lagrangian, we may obtain a general {criterion}. This will {be} very useful when applying the theory to particular examples.

In particular, in order to guarantee that $\bmsf{F}_{\alpha, i_\mathcal{A}}$ is an admissible functional{,} it suffices that at every solution $\phi \in \Sols$ and for every closed and basic $\varepsilon \in \Omega^{n-a}(\mM)$ there exists a vertical vector field along $\phi$, say $\xi \in \Gamma \left( \phi^\ast \T E\right)$, solving the linearized equations of motion
\[
\label{eq:lineralized_equations}
(j^1 \phi)^\ast \Lie_{\xi^{(1)}} \iota_V \Omega_L  = 0\,, \qquad \text{for all vertical $V$}\,,
\]
and such that
\[
\label{eq:lineralized_eq_condition}
\begin{split}
{(j^1\phi)^\ast}\big(({\xi^{(1)}} \wedge V) \iprodleft \Omega_L\big)\big|_\Sigma = {(n+1-a)\,(j^1\phi)^\ast}\big((\iota_{\varepsilon}X_\alpha \wedge V) \iprodleft \Omega_L\big)\big|_{\Sigma}\,, \\ \text{for all vertical $V$}\,.
\end{split}
\]
{In that} case, {taking} the limit {$\varepsilon \to \delta_\mathcal{A}$}, we obtain that the functional $\bmsf{F}_{\alpha, i_\mathcal{A}}$ is admissible {for} every $\mathcal{A}$. Furthermore, from the above condition, the bracket {with} any other admissible functional $\bmsf{G}$ may be computed as
\[
\{{\bmsf{F}_{\alpha, i_\mathcal{A}}, \bmsf{G}}\}[\phi] = (n + 1 - a) \int_\Sigma (j^1 \phi)^\ast ((\iota_{\delta_\mathcal{A}}X_\alpha \wedge (\xi_{\bmsf{G}})^{(1)}) \iprodleft
\Omega_L)\,,
\]
where $\xi_{\bmsf{G}}$ denotes a Hamiltonian vector field of $\bmsf{G}$, identified as a vertical vector field along $\phi$. Hence, we need to understand under which conditions Eqs. \eqref{eq:lineralized_equations} and \eqref{eq:lineralized_eq_condition} admit a solution. Notice that this defines another PDE {for} $\xi$, with initial {values} on $\Sigma$ determined by $X_\alpha$. In general, there may be multivector fields $X_\alpha$ for which there are no solutions, as both equations impose compatibility conditions on $X_\alpha$ {that may fail. We now give a sufficient condition for the existence of a solution.}

\begin{proposition}
\label{prop:when_is_function_admissible}
Suppose that $\alpha \in \Omega^{a-1}(J^1 \pi)$ is a special Dirac--Hamiltonian form such that, for every closed and basic $\varepsilon \in \Omega^{n-a}(\mM)$, the form
\[
{\big( (n+1-a)\, \iota_\varepsilon X_\alpha \big) \iprodleft \Omega_L - \dd (\varepsilon \wedge \alpha)}
\]
is basic (in contrast to semi-basic). Then, for every such $\varepsilon$ and every solution $\phi \in \Sols$ there exists a vertical vector field $\xi$ along $\phi$ solving Eqs. \eqref{eq:lineralized_equations} and \eqref{eq:lineralized_eq_condition}. In fact{, for every such $\alpha$}, $\xi$ can be chosen to be:
\begin{equation}
    \xi_\alpha\coloneqq (n+1-a)\left(\pi^1_0\right)_\ast(\iota_{\varepsilon}X_\alpha)\,,
\end{equation}
where $\pi_0^1$ denotes the jet bundle projection $\pi^1_0\colon J^1\pi\to E$.
\end{proposition}
\begin{proof}
    Notice that 
    the general case follows if we can prove it for $(n-1)$-forms, as we could take as the $(n-1)$ form $\varepsilon \wedge \alpha$ and as vector field $(n+1-a) \iota_\varepsilon X_\alpha$.
    
    Now, for $(n-1)$-forms, it suffices to take as the closed $0$-form $\varepsilon=1$. In order to prove that $\xi_\alpha = \left(\pi^1_0\right)_*X_\alpha$ satisfies Eq. \eqref{eq:lineralized_equations} and \eqref{eq:lineralized_eq_condition}, we first show the following:
    \begin{enumerate}
        \item For every vertical vector field $V$ and every solution of the equations of motion $j^1\phi$, we have:
        \begin{equation}
            (j^1\phi)^*\Lie_{X_\alpha}\iota_V\Omega_L=0\,.\label{eq:prop4objective1}
        \end{equation}
        Indeed, notice that 
    \begin{equation}
    \begin{split}
(j^1\phi)^*\Lie_{X_\alpha}\iota_V\Omega_L&=(j^1\phi)^*\left(\iota_{[X_\alpha,V]}\Omega_L+\iota_V\Lie_{X_\alpha}\Omega_L\right)\
    \end{split}
    \end{equation}
    Since $\phi$ is a solution and $[X_\alpha,V]$ is a vertical vector field, the first summand is zero (recall Eq. \ref{eq:definition_Sols}).  For the second term, we have $\Lie_{X_\alpha}\Omega_L=\d\iota_{X_\alpha}\Omega_L$ because $\Omega_L$ is closed. By hypothesis, the $n$-form given by 
    \[
    \varepsilon_\alpha \coloneq \iota_{X_\alpha} \Omega_L - \dd \alpha
    \]
    is basic (in particular, closed, it being a basic volume element). Hence, we have $\Lie_{X_\alpha}\Omega_L=\d\left(\d\alpha+\varepsilon_\alpha\right) = \dd \varepsilon_\alpha = 0$, which proves Eq. \eqref{eq:prop4objective1}.
        \item For every holonomic section $j^1\phi$, we have:
        \begin{equation}
            (j^1\phi)^*\Lie_{\xi^{(1)}_\alpha}\iota_{\partial_{y^i_\mu}}\Omega_L=0\,.\label{eq:prop4objective2}
        \end{equation}
    To show this, let us consider the contraction of $\Omega_L$ by the vector field $\partial_{y^i_\mu}$. This contraction is explicitly given by:
    \begin{equation}
        \iota_{\partial_{y^i_\mu}}\Omega_L=-\pdv{\mathcal{L}}{y^i_\mu }{y^j_\nu}\mathcal{C}^j\wedge\d^{n-1}x_\nu
    \end{equation}
    where $\mathcal{C}^j=\d y^j-y^j_\mu\d x^\mu$ are the forms generating the Cartan ideal. Now, since the lift of a vector fields preserves the Cartan ideal, we have that $\Lie_{\xi_\alpha^{(1)}}\iota_{\partial_{y^i_\mu}}\Omega_L$ lies in the Cartan ideal, and therefore:
    \begin{equation}
        (j^1\phi)^*\Lie_{\xi_\alpha^{(1)}}\iota_{\partial_{y^i_\mu}}\Omega_L=0\,.
    \end{equation}
    \end{enumerate}

    Now, we can subtract the equations \eqref{eq:prop4objective1} (particularizing for $V=\partial_{y^i_\mu}$) and \eqref{eq:prop4objective2} to obtain:
    \begin{equation}
    \begin{split}
        0&=(j^1\phi)^*\Lie_{X_\alpha-\xi^{(1)}_\alpha}\left(\iota_{\partial_{y^i_\mu}}\Omega_L\right)\\&=(j^1\phi)^*\Lie_{X_\alpha-\xi_\alpha^{(1)}}\left(\pdv{\mathcal{L}}{y^i_\mu}{y^j_\nu}\mathcal{C}^j\wedge\d^{n-1}x_\nu\right)\\&=(j^1\phi)^*\left[\Lie_{X_\alpha-\xi^{(1)}_\alpha}\left(\pdv{\mathcal{L}}{y^i_\mu}{y^j_\nu}\right)\mathcal{C}^j\wedge\d^{n-1}x_\nu\right]\\&+(j^1\phi)^*\left[\pdv{\mathcal{L}}{y^i_\mu}{y^j_\nu}\left(\Lie_{X_\alpha-\xi^{(1)}_\alpha}\mathcal{C}^j\right)\wedge\d^{n-1}x_\nu\right]\\&+(j^1\phi)^*\left[\pdv{\mathcal{L}}{y^i_\mu}{y^j_\nu}\mathcal{C}^j\wedge\left(\Lie_{X_\alpha-\xi_\alpha^{(1)}}\d^{n-1}x_\nu\right)\right]
    \end{split}
    \end{equation}
    From the above equation, the only term that can survive is the second term, since the first and the third are proportional to $(j^1\phi)^*\mathcal{C}^j$ which equals to zero, so the resulting equation is:
    \begin{equation}
        (j^1\phi)^*\left[\pdv{\mathcal{L}}{y^i_\mu}{y^j_\nu}\left(\Lie_{X_\alpha-\xi_\alpha^{(1)}}\mathcal{C}^j\right)\wedge\d^{n-1}x_\nu\right]=0
    \end{equation}
    Since $\xi_\alpha^{(1)}$ is the lift of the projection of $X_\alpha$, the difference can only contain terms proportional to $\partial_{y^i_\mu}$. Taking the Lie derivative of $\mathcal{C}^j=\d y^j-y^j_\mu\d x^\mu$ with respect to a vector field containing only terms proportional to $\partial_{y^i_\mu}$ simply returns its components. Hence, if $X_\alpha-\xi_\alpha^{(1)} = K^j_\nu \partial_{y^j_\nu}$, we find
    \begin{equation}
        \pdv{\mathcal{L}}{y^i_\mu}{y^j_\nu}K^j_\nu\d^nx=0\,.
    \end{equation}
    But note that this equation is, in coordinates, the same as the following:
    \begin{equation}
        \iota_{X_\alpha-\xi^{(1)}_\alpha}\Omega_L=0
    \end{equation}
    meaning that $X_\alpha-\xi^{(1)}_\alpha$ lies in the kernel of $\Omega_L$.

    Now we are in position to check that equations  \eqref{eq:lineralized_equations} and \eqref{eq:lineralized_eq_condition} are indeed satisfied by $\xi_\alpha^{(1)}$. For Eq. \eqref{eq:lineralized_equations}, since $\Lie_{X_\alpha}\Omega_L=0$ and $\Lie_{X_\alpha-\xi_\alpha^{(1)}}\Omega_L=0$ we have $\Lie_{\xi_\alpha^{(1)}}\Omega_L=0$, and therefore:
    \begin{equation}
    \begin{split}
        (j^1\phi)^*\Lie_{\xi_\alpha^{(1)}}\iota_V\Omega_L&=(j^1\phi)^*\left(\iota_{\left[\xi_\alpha^{(1)}, V\right]}\Omega_L+\iota_V\Lie_{\xi_\alpha^{(1)}}\Omega_L\right)=0
    \end{split}
    \end{equation}
    where the second equality holds, again, because $\left[\xi_\alpha^{(1)},V\right]$ is vertical and $\Lie_{\xi_\alpha^{(1)}}\Omega_L=0$ as we just proved.

    For Eq. \eqref{eq:lineralized_eq_condition}, it simply follows by observing that we have $\iota_{X_\alpha} \Omega_L = \iota_{\xi_\alpha^{(1)}} \Omega_L$ along $j^1 \phi$ (as $X_\alpha - \xi_{\alpha}^{(1)}$ is in $\ker_1 \Omega_L$). In particular, after contracting with any other vertical vector field $V$ and taking the pullback we obtain Eq. \eqref{eq:lineralized_eq_condition}.
\end{proof}

\begin{theorem}
\label{thm:nice_formula}
Let $\alpha \in \Omega^{a-1}(J^1 \pi)$ and $\beta \in \Omega^{b-1}(J^1 \pi)$ be special Dirac--Hamiltonian forms. Let $i_\mathcal{A} \colon \mathcal{A} \hookrightarrow \mM$ and $i_{\mathcal{B}} \colon \mathcal{B} \hookrightarrow \mM$ be embeddings of compact oriented manifolds without boundary, with images lying in the same space-like slice. Suppose that they are transversal inside that slice, so that $\mathcal{A} \cap \mathcal{B}$ is a submanifold, with tangent space at $x \in\mathcal{A} \cap \mathcal{B}$ equal to $\T_x (\mathcal{A} \cap \mathcal{B}) = \T_x \mathcal{A} \cap \T_x\mathcal{B}$. Let $j \colon \mathcal{A} \cap \mathcal{B} \hookrightarrow \mM$ denote the embedding of the intersection, oriented so that $\delta_{\mathcal{A} \cap \mathcal{B}} = \delta_\mathcal{A} \wedge \delta_\mathcal{B}$. {Suppose moreover that, for one of the two forms, say $\alpha$, Eqs. \eqref{eq:lineralized_equations} and \eqref{eq:lineralized_eq_condition} admit a solution for every $\phi \in \Sols$ and every closed and basic $\varepsilon \in \Omega^{n-a}(\mM)$ (as is the case under the hypothesis of Proposition \ref{prop:when_is_function_admissible}), so that $\bmsf{F}_{\alpha, i_\mathcal{A}}$ is admissible, and that $\bmsf{F}_{\beta, i_\mathcal{B}}$ is also admissible.} Then, we have that for every $\phi \in \bmsf{Sols}$,
\begin{align}
  \{\bmsf{F}_{\alpha, i_\mathcal{A}}, \bmsf{F}_{\beta, i_\mathcal{B}}\}[\phi] &= \frac{(n + 1 -a )! (n + 1 - b)!}{(2n +1 - (a+b))!}\bmsf{F}_{\{\alpha, \beta\}, j}[\phi] \\
  &= \frac{(n + 1 -a )! (n + 1 - b)!}{(2n +1 - (a+b))!} \int_{\mathcal{A} \cap \mathcal{B}} (j^1 \phi)^\ast \{\alpha, \beta\}\,.
\end{align}
\end{theorem}
\begin{proof} {Suppose that the equations can be solved for $\alpha$ (the other case is analogous), and let $\xi_\mathcal{A}$ be the limit, as $\varepsilon \to \delta_\mathcal{A}$, of the corresponding solutions, which is a Hamiltonian vector field of $\bmsf{F}_{\alpha, i_\mathcal{A}}$. Since $\bmsf{F}_{\beta, i_\mathcal{B}}$ is admissible, we have $\{\bmsf{F}_{\alpha, i_\mathcal{A}}, \bmsf{F}_{\beta, i_\mathcal{B}}\} = - \dd \bmsf{F}_{\beta, i_\mathcal{B}} (\xi_\mathcal{A})$. Hence,} employing Eq. \eqref{eq:Hamiltonian_vector_field} {for $\beta$, and then Eq. \eqref{eq:lineralized_eq_condition} with $V = \iota_{\delta_\mathcal{B}} X_\beta$,} we can write
\begin{align}
    \{\bmsf{F}_{\alpha, i_\mathcal{A}}, \bmsf{F}_{\beta, i_\mathcal{B}}\}[\phi] &= (n +1 - a)(n +1 - b) \int_{\Sigma}(j^1\phi)^\ast \left( (\iota_{\delta_\mathcal{A}} X_\alpha) \wedge (\iota_{\delta_\mathcal{B}} X_\beta) \right) \iprodleft \Omega_L\\
    &=   \int_{\Sigma}(j^1\phi)^\ast 
    \{\delta_\mathcal{A} \wedge \alpha, \delta_{\mathcal{B}} \wedge \beta\}
    \\
    &=  \frac{(n + 1 -a )! (n + 1 - b)!}{(2n +1 - (a+b))!}\int_\Sigma (j^1 \phi)^\ast\left(\delta_\mathcal{A} \wedge \delta_\mathcal{B} \wedge \{\alpha, \beta \} \right)\\
    &= \frac{(n + 1 -a )! (n + 1 - b)!}{(2n +1 - (a+b))!}\int_{\mathcal{A} \cap \mathcal{B}} (j^1 \phi)^\ast\{\alpha, \beta \}\,,
\end{align}
where we have used the distributional version of Theorem \ref{thm:properties_special_ham} \textrm{(vii)}.
\end{proof}
We would like to emphasize that satisfying the conditions of Proposition \ref{prop:when_is_function_admissible} is not needed, as long as there exists a solution to Eqs. \eqref{eq:lineralized_equations} {and \eqref{eq:lineralized_eq_condition}}. Nevertheless, in all of the examples to be treated, this condition is satisfied at least in one of the forms (which is the only hypothesis necessary). We would also like to remark that the {hypothesis of} Proposition \ref{prop:when_is_function_admissible} {(that the form in its statement be basic) cannot simply be dropped}. Let us highlight this as one of the main differences between the Lagrangian formalism treated in this text and the Hamiltonian formalism treated in \cite{helein2004}, not every integral defines an admissible functional and, even if it does, its associated vector field $\xi_{\bmsf{F}_{\alpha, i}}$ may not be related to $\iota_{\delta_\mathcal{A}} X_\alpha$ as above. We now make a brief comparison of this result to the aforementioned text.

Several of the results above have counterparts in the work of Hélein
and Kouneiher \cite{helein2004}. Their algebraic observable
$(n-1)$-forms, defined by $\mathrm{d} \alpha + \xi_\alpha \iprodleft\, \Omega_L = 0$,
are our Hamiltonian forms with $\xi_\alpha = -X_\alpha$, and their bracket
$\{\alpha, \beta\} = (\xi_\alpha \wedge \xi_\beta) \iprodleft \Omega_L$ coincides with
$\iota_{X_\alpha}\iota_{X_\beta}\Omega_L$. For forms of lower degree they observe, as
we do, that the definition through an arbitrary multivector field
\cite{kan1998} is too permissive, and they restrict to
$(a-1)$-forms $\alpha$ such that $\varepsilon \wedge \mathrm{d}\alpha + \xi_\alpha(\varepsilon)
\iprodleft\, \Omega_L = 0$ for a vector $\xi_\alpha(\varepsilon)$ depending linearly
on a form $\varepsilon$ of complementary degree. This is the analogue of our
special Dirac--Hamiltonian forms, with $\xi_\alpha(\varepsilon)$ playing the role
of $\iota_\varepsilon X_\alpha$. Finally, they require the bracket of
two such forms to satisfy
\[
\left\{ \int_{\mathcal{A}} \alpha ,
\int_{\mathcal{B}} \beta \right\}
= \int_{\mathcal{A} \cap\mathcal{B} }
\{\alpha,\beta\},
\]
which determines $\{\alpha,\beta\}$ only when one of the forms has degree $n-1$
or when the bracket is a function. Theorem~\ref{thm:nice_formula} gives the
relation between both sides in general: the formula holds, up to the combinatorial constant of Theorem~\ref{thm:nice_formula}, for arbitrary degrees,
provided that the submanifolds are transversal. The
generalization of Noether’s Theorem to forms of lower degree, which is
explicitly left aside in~\cite{helein2004}, is the content of Section \ref{section:Noether_theorem}.

\section{Multivector fields as symmetries}
\label{section:symmetries_multivectors}


In the previous section, we used the existence of a particular $(n + 1-a)$-multivector field $X_\alpha$, associated to any special Dirac--Hamiltonian form $\alpha \in \Omega^{a-1}(J^1 \pi)$. This multivector field satisfies the very helpful property that, for any closed and basic $(n-a)$-form $\varepsilon \in \Omega^{n-a}(\mM)$, the vector field $(n +1 - a)\iota_\varepsilon X_\alpha$ is the Hamiltonian vector field of $\varepsilon \wedge \alpha$.

In this section we study the multivector $X_\alpha$ in its own right, describing its main properties and interpreting it as a \textit{higher form symmetry}. The defining properties that we would like to highlight are that the multivector field $X_\alpha$ satisfies
\begin{enumerate}[\rm (i)]
    \item It is $1$-vertical with respect to the projection $J^1 \pi \rightarrow \mM$.
    \item It satisfies that $\iota_\varepsilon X_\alpha$ is a Dirac--Hamiltonian vector field (namely it is associated to a Dirac--Hamiltonian $(n-1)$-form), for every basic and closed $(n-a)$-form $\varepsilon$. 
\end{enumerate}
That is, to every closed form on the spacetime $\mM$, there is associated a vertical vector field on $J^1 \pi$ that is a \textit{symmetry} of the graded Dirac structure. In particular, we may interpret $X_\alpha$ as being an infinitesimal symmetry parametrized by closed forms.

In this section we abstract these ideas and work with vertical multivector fields $X$ on an arbitrary fiber bundle $E \rightarrow \mM$ and think of them as symmetries in the above sense. We focus on defining their commutator (in essence, reinterpreting the Schouten--Nijenhuis bracket).

\subsection{Multivector field symmetries}

Let $\pi \colon E \rightarrow \mM$ be a fiber bundle and let $X \in \mathfrak{X}^p(E)$ be a vertical multivector field. As motivated above, we want to understand $X$ as a symmetry parametrized by $(p-1)$-forms on the base manifold $\mM$. For that purpose, we will fix a Lie subalgebra $\widetilde{\mathfrak{X}} \subseteq \mathfrak{X}(E)$, which represents the vector field symmetries of some sort of structure.

For instance, $\widetilde{\mathfrak{X}}$ could be:
\begin{enumerate}[\rm (i)]
    \item The Lie algebra of all vector fields.
    \item The Lie algebra of projectable vector fields on the fiber bundle $\pi \colon E  \rightarrow \mM$, namely vector fields preserving the fiber bundle structure.
    \item The Lie algebra of vector fields $X \in { \mathfrak{X}(E)}$ satisfying $\Lie_X T = 0$, for some tensor $T$. 
    \item The Lie algebra of Hamiltonian vector fields associated to a graded Dirac structure.
\end{enumerate}
The most interesting case for us will be the last one, together with the Lie algebra of vector fields preserving a Lagrangian density and their intersection.

\begin{Def}[$(p-1)$-symmetry]
    A vertical multivector $X \in \mathfrak{X}^{p}(E)$ is called a \textbf{$(p-1)$-symmetry with respect to $\widetilde{\mathfrak{X}}$} if we have $\iota_\varepsilon X \in \widetilde{\mathfrak{X}}$, for every closed and basic $(p-1)$-form $\varepsilon$. If the Lie subalgebra $\widetilde{\mathfrak{X}}$ is the Lie subalgebra of vector fields preserving certain structure (such as in the above examples), we will say that $X$ is a \textbf{$(p-1)$-symmetry of said structure}. 
\end{Def} 

{We would like to make the following connection to the physics literature. \textit{Higher form symmetries} have acquired a lot of interest in the past years, see \cite{Gomes_2023} for a review on the subject. These are understood as ``symmetries whose charged objects are extended operators supported on lines, surfaces, and etc.'' \cite{Gomes_2023}. In practice, such symmetries are identified by a higher conservation law (namely a form that is closed on solutions), and one interprets that these induce a symmetry parametrized by closed forms. The above definition encapsulates this idea infinitesimally, when applied to the particular Lie algebra of vector fields preserving the Lagrangian density. In fact, we will check that an infinitesimal $(p-1)$-symmetry of $L$ yields a higher form symmetry as it is understood in the physics literature, via the generalization of the Noether Theorem to {be} proved in the sequel.}

\begin{figure}[ht!]
    \centering
    \caption{$1$-form symmetry in $2$-dimensional spacetime}
    \label{fig:higher_symmetry}
    \includegraphics[scale = 0.35]{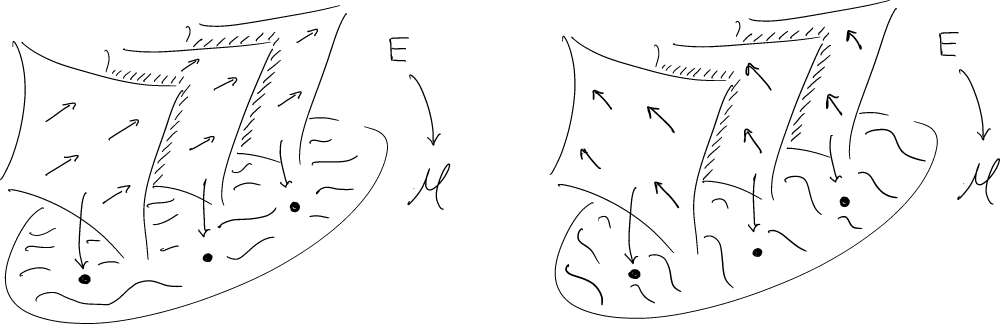}
\end{figure}

In order to visualize such transformations, let us restrict to the case where $\varepsilon$ is locally decomposable, namely it can be written locally as $\varepsilon = f(x) \d^{p-1} x$, for certain coordinates $(x^\mu, \widetilde x^\mu)$ on $\mM$. Such forms define a foliation, given by the $(n+1-p)$-dimensional integral leaves of the integrable distribution $\ker_1 \varepsilon = \{v \in \T \mM \colon \iota_v \varepsilon = 0\}$. 
Notice that we can recover $\varepsilon$ from this foliation up to a non-zero factor $g(x)$, since $\varepsilon' = g(x) f(x) \d^{p-1} x = g(x) \varepsilon$ and
$\varepsilon$ define the same foliation. However, 
since we are only concerned with {\it vertical} symmetries{,} this non-zero factor will be a constant fiber-wise, so that the symmetry essentially remains the same.
Hence, we may interpret infinitesimal transformations defined by multivectors as maps that assign a vertical vector field
to each possible foliation of $\mM$, as in Fig. \ref{fig:higher_symmetry}.

In particular, given a special Dirac--Hamiltonian $(a-1)$-form $\alpha$ on $J^1 \pi$, its associated multivector field $X_\alpha$ is an $(n-a)$-symmetry of the graded-Dirac structure. We will see in later sections that if $X_\alpha$ is also an $(n-a)$-symmetry of the Lagrangian, then $\alpha$ defines a conservation law, namely, the Noether theorem holds.

\subsection{The graded commutator of multivector fields}

In the context of usual infinitesimal symmetries, namely vector fields, given two vertical vector fields $X, Y \in \mathfrak{X}(E)$, we can generate a different vector field $[X, Y]$ via the Lie bracket, their commutator. If $X, Y$ lie in a subalgebra $\widetilde{\mathfrak{X}}$ (e.g. symmetries of some structure), then clearly $[X, Y]$ also lies in $\widetilde{\mathfrak{X}}$. In this section we re-interpret the Schouten--Nijenhuis bracket of two multivector fields as the graded commutator of two higher-form symmetries.

Let us first recall what the Schouten--Nijenhuis bracket is \cite{w.1974bull.acad.pol.sci.ser.sci.math.astron.phys.}. The \textit{Schouten--Nijenhuis bracket} is the unique operation 
\[
\mathfrak{X}^p (E) \otimes \mathfrak{X}^q(E) \xrightarrow{[\cdot, \cdot]} \mathfrak{X}^{p+q-1}(E)
\]
satisfying the following properties, for every $X \in \mathfrak{X}^p(E)$, $Y \in \mathfrak{X}^q(E)$ and $Z \in \mathfrak{X}^{r}(E)$:
\begin{enumerate}[\rm (i)]
    \item It coincides with the Lie bracket of vector fields for $p = q = 1$.
    \item It is \textit{graded-skew-symmetric}: $[X, Y] = - (-1)^{(p-1)(q-1)} [Y, X]$.
    \item It satisfies the \textit{graded Jacobi identity}: 
    \[
    (-1)^{(p-1)(r-1)}[X,[Y, Z]] + (-1)^{(q-1)(p-1)}[Y,[ Z, X]] + (-1)^{(r-1)(q-1)}[Z, [X, Y]] = 0\,.
    \]
    \item It satisfies the \textit{graded Leibniz identity}:
    \[
    [X, Y \wedge Z] = [X, Y] \wedge Z + (-1)^{(p-1)q} Y \wedge [X, Z]\,.
    \]
\end{enumerate}
All of these properties may be compactly stated as $(\mathfrak{X}^\bullet(E), \wedge, [\cdot, \cdot])$ defining a Gerstenhaber algebra \cite{ger1963}. It can be shown that for decomposable multivector fields this bracket may be computed as follows:
\begin{align}
    [X_1 \wedge \cdots \wedge X_p, Y_1 \wedge \cdots \wedge Y_q] = \\
    \sum_{i , j} (-1)^{i+j}[X_i, Y_j] \wedge X_1 \wedge \cdots \wedge \widehat{X}_i \wedge \cdots \wedge X_p \wedge Y_1 \wedge \cdots \wedge \widehat{Y}_j \wedge \cdots \wedge Y_q\,.
\end{align}
The reader can imagine that the local computations involving the Schouten--Nijenhuis bracket can get quite involved, quite rapidly. However, for our particular situation, namely a fiber bundle $\pi \colon E \rightarrow \mM$ in which $2$-vertical terms of multivector fields may be ignored, the computation is actually quite simple. Indeed, if we have that $X \in \mathfrak{X}^p(E)$ and $Y \in \mathfrak{X}^q(E)$ are vertical multivector fields with local expressions (ignoring $2$-vertical terms)
\[
X = X^{i \mu_1 \dots \mu_{p-1}} \pdv{y^i} \wedge \pdv{x^{\mu_1}} \wedge \cdots \wedge \pdv{x^{\mu_{p-1}}} \qquad \text{and}  \qquad Y = Y^{j \nu_1 \dots \nu_{q-1}}\pdv{y^j} \wedge \pdv{x^{\nu_1}} \wedge \cdots \wedge \pdv{x^{\nu_{q-1}}}\,,
\]
then (ignoring $2$-vertical terms), $[X, Y]$ is the $(p+q-1)$-multivector with expression
\begin{align}
   [X, Y] =\\ \left(X^{j \mu_1 \dots \mu_{p-1}}\pdv{Y^{i \nu_1 \dots \nu_{q-1}}}{y^j} - Y^{j \nu_1 \dots \nu_{q-1}}\pdv{X^{i \mu_1 \dots \mu_{p-1}}}{y^j}\right) \pdv{y^i} \wedge \pdv{x^{\mu_1}} \wedge \cdots\\ 
   \cdots\wedge \pdv{x^{\mu_{p-1}}}  \wedge \pdv{x^{\nu_1}} \wedge \cdots \wedge \pdv{x^{\nu_{q-1}}}\\
   + \text{$2$-vertical terms}\,. 
\end{align}

Now we may reinterpret this commutator as the commutator of higher form symmetries. First, let us recall the following basic property of the Schouten--Nijenhuis bracket: For every closed $\varepsilon \in \Omega^1(E)$, and for every $X \in \mathfrak{X}^p (E)$ and $Y \in \mathfrak{X}^q(E)$, we have \cite{mar1997j.geom.phys.}
\[
\iota_\varepsilon[X, Y] = [\iota_{\varepsilon} X,  Y] + (-1)^{p-1}[X, \iota_\varepsilon Y]\,.
\]
This immediately implies that higher form symmetries are closed under the Schouten--Nijenhuis bracket. {First}, however, we need to define the notion of \textit{unshuffle}. A \textit{$(p, q)$-unshuffle} is a permutation $\sigma$ of $p + q$ elements, identified as a bijection of $\{1, \dots, p + q\}$ such that it satisfies $\sigma(1) < \cdots < \sigma(p)$ and $\sigma(p +1) < \cdots < \sigma (p + q)$. In essence, an unshuffle is determined by how it intertwines the first $p$ elements and the last $q$ elements.

\begin{proposition}Let $\widetilde{\mathfrak{X}} \subset \mathfrak{X}(E)$ be a subalgebra of vector fields on the fiber bundle $\pi \colon E \rightarrow \mM$ and let $X \in \mathfrak{X}^p(E)$ and $Y \in \mathfrak{X}^q(E)$ be vertical $(p-1)$ and $(q-1)$ higher-form-symmetries with respect to $\widetilde{\mathfrak{X}}$, respectively. Then, the Schouten--Nijenhuis bracket $[X, Y] \in \mathfrak{X}^{p+q-1}(E)$ is a vertical $(p +q - 2)$-higher form symmetry with respect to $\widetilde{\mathfrak{X}}$.
\end{proposition}
\begin{proof} 
{By virtue of the Poincaré lemma, a closed form $\varepsilon$ locally looks like $\varepsilon = \d f_{\mu_1 \dots \mu_{p+q-3}} \wedge \dd x^{\mu_1} \wedge \cdots \wedge \dd x^{\mu_{p+q-3}}$, so that, by linearity, it is locally a sum of products of $p+q-2$ closed $1$-forms}. Hence, it suffices to prove it for $\varepsilon = \varepsilon_1 \wedge \cdots \wedge \varepsilon_{p+q-2}$, where each $\varepsilon_i$ is closed. In order to compute 
$\varepsilon \iprodleft [X, Y]$ we have to iterate the above property a total of $p+q-2$ times. For simplicity, let us begin 
with the first two $1$-forms, which yield
\begin{align}
    (\varepsilon_1 \wedge \varepsilon_2) \iprodleft [X, Y] =&\varepsilon_2 \iprodleft \left(\varepsilon_1 \iprodleft [X, Y] \right)\\
    =&\, [(\varepsilon_1 \wedge \varepsilon_2) \iprodleft X,  Y] + (-1)^{p-2}[\varepsilon_1 \iprodleft X, \varepsilon_2 \iprodleft Y]\\
    &+ (-1)^{p-1} [\varepsilon_2 \iprodleft X, \varepsilon_1 \iprodleft Y] + (-1)^{p-1 + p-1} [ X, (\varepsilon_1 \wedge \varepsilon_2) \iprodleft Y]\,.
\end{align}
Continuing by contracting with the remaining $\varepsilon_i$, we realize that the sum may be split into three terms.
One where we have contracted $(p-1)$ forms against $X$ and $(q-1)$ against $Y$; a second one where we have contracted $p$ forms
against $X$ and $(q-2)$ against $Y$; and a third one where we have contracted $(p-2)$ forms against $X$ and a total of $q$ forms against $Y$.
However, the latter two terms vanish since $X$ and $Y$ are assumed to be $1$-vertical and each $\varepsilon_i$ is basic.
Hence, with a careful consideration of the signs, we may write $\varepsilon \iprodleft [X, Y]$ as follows
\begin{equation}
    \label{eq:unshuffles_Schouten_Nijenhuis}
    \sum_{\sigma \in S_{p-1,q-1}} (-1)^{\sigma} \left[(\varepsilon_{\sigma(1)} \wedge \cdots \wedge \varepsilon_{\sigma(p-1)}) \iprodleft X,
    (\varepsilon_{\sigma(p)} \wedge \cdots \wedge \varepsilon_{\sigma(p+q-2)})\iprodleft Y\right]\,,
\end{equation}
where $S_{p-1, q-1}$ denotes the set of $(p-1,q-1)$-unshuffles and {$(-1)^\sigma$ denotes the sign of the permutation $\sigma$}. Since each element in the summand lies in $\widetilde{\X}$ because both $X$ and $Y$ define $(p-1)$-symmetries and $(q-1)$-symmetries, respectively, and $\widetilde{\X}$ is a subalgebra, we finish the proof.
\end{proof}

\begin{figure}[ht!]
    \centering
    \caption{Commutator of two flows}
    \label{fig:Lie_commutator}
    \includegraphics[scale = 0.15]{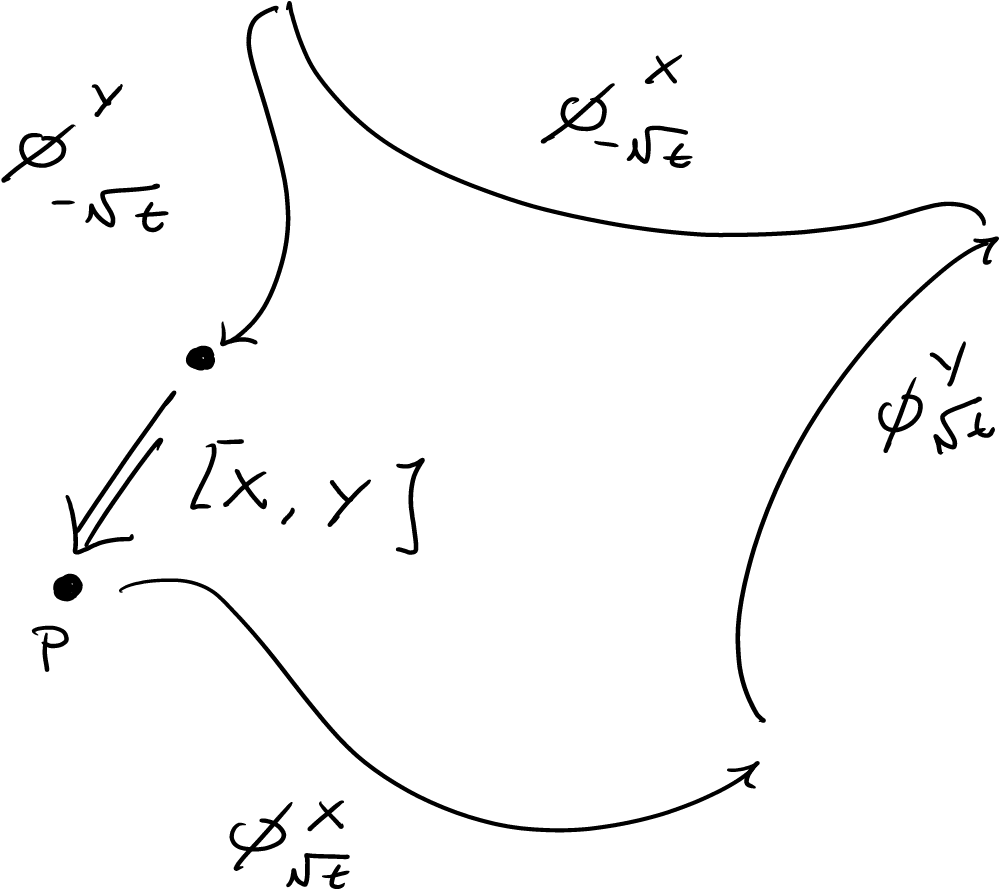}
\end{figure}

In fact, from the proof above, we may interpret the Schouten--Nijenhuis bracket as an actual limit of a commutator. Recall that for vector fields $X, Y \in \X(E)$ we have the following
description of their Lie bracket $[X, Y]$
\begin{equation}
    \label{eq:infinitesimal_commutator}
    [X, Y]|_p = \lim_{t \to 0}\pdv{t}\left( \phi^Y_{-\sqrt{t}} \circ \phi^X_{- \sqrt{t}} \circ \phi^Y_{\sqrt{t}} \circ\phi^X_{\sqrt{t}}(p)\right)\,,
\end{equation}
where $\phi^X_t$ and $\phi^Y_t$ denote the local flows of $X$ and $Y$ at time $t$, respectively. Hence, the Lie bracket at a point is obtained
by following an integral curve with respect to $X$, then $Y$, then an integral curve of $-X$, and then $-Y$. The extent to which this ``square''
fails to close is measured by their Lie bracket, see Fig. \ref{fig:Lie_commutator}.

\begin{figure}[ht!]
    \centering
    \caption{Higher commutator of two multivector fields}
    \label{fig:Schouten_commutator}
    \includegraphics[scale = 0.2]{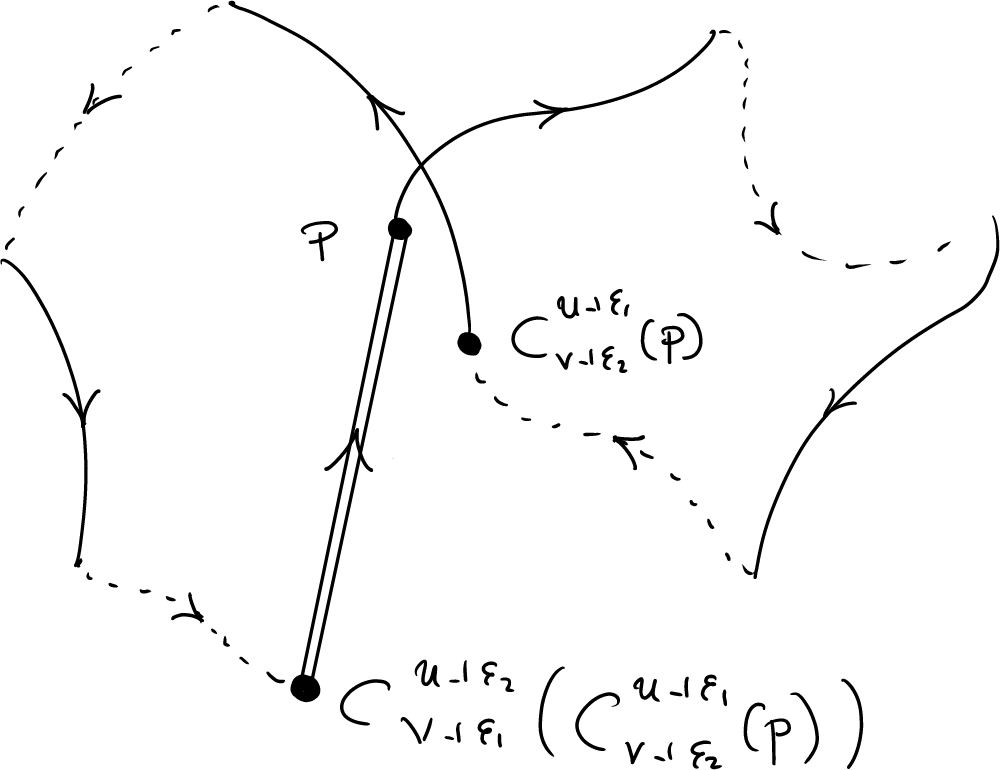}
\end{figure}

Coming back to the proof above, each individual term may be obtained by the formula in Eq.~\eqref{eq:infinitesimal_commutator},
and hence, we may write $\varepsilon \iprodleft[X, Y]$ as a limit with the following description. First,
let us enumerate all the possible unshuffles $S_{p-1, q-1} = \{\sigma_1, \dots, \sigma_k\}$ and write 
$X_j := (-1)^{\sigma_j} (\varepsilon_{\sigma_j(1)} \wedge \cdots \wedge \varepsilon_{\sigma_j(p-1)}) \iprodleft X$
and $Y_j := (\varepsilon_{\sigma_j(p)} \wedge \cdots \wedge \varepsilon_{\sigma_j(p+q-2)})\iprodleft Y$ to simplify notation. Define
\begin{equation}
    C^j_t := \phi^{Y_j}_{-t} \circ \phi^{X_j}_{-t}\circ
    \phi^{Y_j}_t \circ \phi^{X_j}_t\,{,}
\end{equation}
so that $[X_j, Y_j] = \lim_{t \to 0} \pdv{t} C^j_{\sqrt{t}}$ (as in Eq.~\eqref{eq:infinitesimal_commutator}). Now, it is clear that we may write
\begin{equation}
    \label{eq:Schouten_commutator}
    \varepsilon \iprodleft [X, Y] = \lim_{t \to 0} \pdv{t} \left( C^1_{\sqrt{t}} \circ \cdots \circ C^k_{ \sqrt{t}}\right)\,,
\end{equation}
where the order of composition is irrelevant, as the limit is the same for all possible orderings. Now, a dynamical interpretation such as that of Fig. \ref{fig:Lie_commutator} may be obtained. Indeed,
the map on the right hand side of Eq.~\eqref{eq:Schouten_commutator} is given by computing the commutator associated to a certain unshuffle, then composing
with the next, and so on, until all unshuffles have been used. The failure of the ``polygon'' to close is given by the Schouten--Nijenhuis bracket
of the two multivectors. For instance, in Fig. \ref{fig:Schouten_commutator}, the reader can find this description represented for the case of $p = q = 2$.

\section{Conserved charges}
\label{section:conserved_charges}

{As we discussed in Section \ref{section:the_multisymplectic_formalism}, the natural analogues of observables for field theories are forms, which can be integrated over submanifolds of $\mathcal{M}$. These are usually taken to be constant-time hypersurfaces, to obtain a total value of the observable. However, other submanifolds of $\mathcal{M}$ with dimension lower than $(n-1)$ will be relevant to the study of some particular field theories. This motivated the generalization of the notion of observable to special Dirac--Hamiltonian {forms} of lower degree.} In this section we interpret what {it means} for these forms to be conserved.

{Let $\alpha \in\Omega^{a-1}(J^1\pi)$ be an $(a-1)$-form and consider $\phi$ to be a solution of the equations of motion. The pullback $(j^1\phi)^\ast\alpha$ defines an $(a-1)$-form on the base space $\mathcal{M}$. We will denote its local components by $(j^1\phi)^\ast \alpha =\alpha_{\mu_1\cdots\mu_{a-1}}\d x^{\mu_1}\wedge\cdots\wedge\d x^{\mu_{a-1}}$. We will say that $\alpha$ is a \textbf{conserved quantity} if $\d((j^1\phi)^\ast \alpha)=0$. This means that the differential form $\alpha$, when ``evaluated'' on a solution of the equations of motion, satisfies a conservation law. This conservation law is given by the vanishing of the exterior derivative.}

{As explained above, when $\alpha$ is an $(n-1)$-form, we have $(j^1\phi)^\ast \alpha =\alpha^\mu \d^{n-1}x_\mu$, so the conservation condition $\d((j^1\phi)^*\alpha)=0$ reads $\partial_\mu \alpha^\mu=0$, which is precisely the continuity equation expressing the local conservation of the associated current. This ensures that the conserved charge, computed as the integral of $(j^1\phi)^*\alpha$ on a given $(n-1)$-hypersurface{,} is going to be constant in time. Given a region of the spacetime, the enclosed charge can only vary if there is some flux through the boundary, but no charge can spontaneously appear inside the region.}

{This exercise can be repeated for an arbitrary $(a-1)$-form $(j^1\phi)^\ast\alpha=\alpha_{\mu_1\cdots\mu_{a-1}}\d x^{\mu_1}\wedge\cdots\wedge\d x^{\mu_{a-1}}$. The condition for $\alpha$ to be a conserved quantity, $\d((j^1\phi)^\ast \alpha)=0$ now reads in coordinates as 
\begin{align}
\partial_\nu \alpha_{\mu_1\cdots\mu_{a-1}}\d x^\nu\wedge\d x^{\mu_1}\wedge\cdots\wedge\d x^{\mu_{a-1}}=0\,,    
\end{align}
which implies 
\begin{align}
 \partial_{[\nu}\alpha_{\mu_1\cdots\mu_{a-1}]}=0\,,   
\end{align}
where the brackets denote antisymmetrization of the indices.}

{This is a set of $\binom{n}{a}=\frac{n!}{a!(n-a)!}$ independent differential equations representing the continuity equations expressing the local conservation of the associated ``higher current''.} {Similarly, we can obtain the equivalent conditions if we write its components as \begin{align}
    (j^1\phi)^\ast \alpha =\alpha^{\mu_1\cdots\mu_{n-(a-1)}}\d^{a-1}x_{\mu_1\cdots\mu_{n-(a-1)}}\,,
\end{align} where $\alpha^{\mu_1\cdots\mu_{n-(a-1)}}$ relates to $\alpha_{\mu_1\cdots\mu_{a-1}}$ via the Levi-Civita symbol associated with the coordinates of the base manifold. The condition $\d((j^1\phi)^\ast \alpha)=0$ now reads  \begin{align}
  \partial_\nu \alpha^{\nu\mu_1\cdots\mu_{n-a}}=0  
\end{align} which is a set of $\binom{n}{n-a}$ equations, coinciding with the above computation since $\binom{n}{k}=\binom{n}{n-k}$.}


As we said, $(a-1)$-forms are objects that can be naturally integrated over oriented $(a-1)$-dimensional submanifolds of the base space. If we integrate this $(a-1)$-form over an $(a-1)$-dimensional submanifold $\mathcal{A}$, immersed in the spacetime via $\jmath:\mathcal{A}\to\mathcal{M}$, we obtain the total charge:
\begin{equation}
    Q[\mathcal{A}]=\int_{{\mathcal{A}}}\jmath^\ast(j^1 \phi)^\ast  \alpha
\end{equation}
If $(j^1 \phi)^\ast \alpha$ is closed, the total charge on the $(a-1)$-dimensional {submanifold} is a \textbf{constant of motion}, meaning that, if we choose two different $(a-1)$-dimensional submanifolds $\mathcal{A}_1$ and $\mathcal{A}_2$ bounding a region $V$, the two charges are going to coincide. Indeed, if we have that $\partial V=\mathcal{A}_1\cup(-\mathcal{A}_2)$ (where the sign {encodes} the orientation), for some $a$-dimensional compact submanifold $V$, then $Q[\mathcal{A}_1]=Q[\mathcal{A}_2]$, since an application of Stokes' Theorem yields
\begin{align}
    Q[\mathcal{A}_1]-Q[\mathcal{A}_2]&=\int_{\mathcal{A}_1}\jmath^\ast(j^1 \phi)^\ast \alpha-\int_{\mathcal{A}_2}\jmath^\ast(j^1 \phi)^\ast \alpha \\
    &=\int_{\partial V}\jmath^*(j^1 \phi)^* \alpha =\int_V\jmath^*(j^1 \phi)^\ast (\dd \alpha) =0\,.
\end{align}

For example, in Fig. \ref{fig:lines} below, if we have a $1$-dimensional charge that is a conserved quantity in an $n$-dimensional manifold, the total charge over two $1$-dimensional curves $\mathcal{A}_1$ and $\mathcal{A}_2$ with the same endpoints, which together bound a surface, is going to be the same.

\begin{center}
\begin{figure}[ht!]
    \centering
    \caption{Two $1$-dimensional submanifolds enclosing a surface}
    \label{fig:lines}
    \vspace{1em} 
    \includegraphics[scale = 0.15]{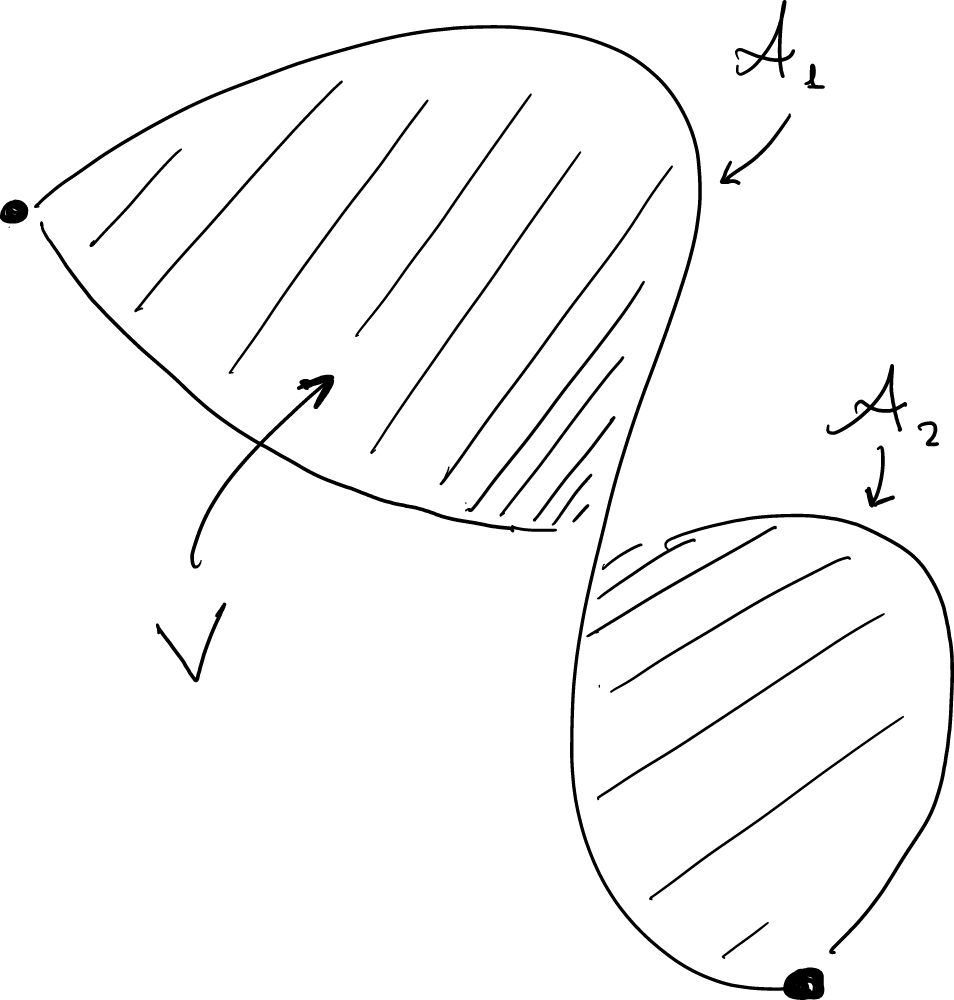}
\end{figure}
\end{center}

\section{Noether's theorem}
\label{section:Noether_theorem}

Now that we have introduced the notion of higher symmetry (as the invariance of some dynamical and geometric objects under the multivector field) and the notion of higher conserved charges (those differential forms whose exterior derivative is zero when evaluated on a solution), we can try to find a relationship between them.

This search is motivated by the original Noether's theorem, which relates ordinary symmetries (invariance under the flow of a vector field) with ordinary conserved charges, understood as $(n-1)$-forms.

The expression of Noether's theorem for $(n-1)$-forms can be easily formulated in the multisymplectic formalism, simply considering that a Hamiltonian vector field $X_\alpha$ has an associated Hamiltonian $(n-1)$-form via $\iota_{X_\alpha}\Omega_L=\d \alpha$, which is always a conserved charge since $\d((j^1\phi)^*\alpha)=(j^1\phi)^*\d \alpha=(j^1\phi)^*\iota_{X_\alpha}\Omega_L=0$ if we assume that $j^1\phi$ is a solution of the equations of motion (recall that the equations of motion were $(j^1\phi)^*\iota_X\Omega_L=0$ for all vector fields $X$, and not only for vertical vector fields by an argument found in the proof of Theorem 1 (5) of \cite{Echeverr_a_Enr_quez_1996}).

However, the generalization of Noether's theorem in the multisymplectic formalism is not obvious at all, since the equations of motion $(j^1\phi)^*\iota_X\Omega_L=0$ hold only for vector fields, but not for multivector fields in general. Therefore, we have to look for alternative ways to find a relationship between conserved quantities and higher symmetries. This alternative approach, which will lead us to a formulation of a generalized Noether theorem, is based on the introduction of graded Poisson brackets and the description of the equations of motion using them \cite{corchetes_ManoloRuben}.

Recall that the time evolution of a function $f$ in classical mechanics can be written in terms of the brackets as
\[
\dv{f}{t}=\{f,H\}+\pdv{f}{t}\,.
\]
Similarly, in the multisymplectic formalism, a quick computation shows that for Dirac--Hamiltonian $(n-1)$-forms, the evolution (now interpreted as the exterior derivative) of a special Dirac--Hamiltonian form $\alpha$ can be written as \cite{corchetes_ManoloRuben}
\[
\psi^*(\dd\alpha) = (- \iota_{X_\alpha}\Omega_L + \dd \alpha) \circ \psi\,.
\]
It turns out to be the case that the above formula holds for special Dirac--Hamiltonian forms {of arbitrary degree}. Namely, if $\alpha \in \Omega^{a-1}(J^1 \pi)$ denotes a special Dirac--Hamiltonian form and $X_\alpha \in \mathfrak{X}^{n +1-a}(J^1 \pi)$ denotes its associated multivector field of Theorem \ref{thm:properties_special_ham}, we can show (see \cite{corchetes_ManoloRuben}) that for every solution of the equations of motion $\psi$ we have 
\[
\psi^\ast (\dd \alpha)= (- \iota_{X_\alpha} \Omega_L + \dd \alpha) \circ \psi\,,
\]
where the right hand side is semi-basic and $X_\alpha$ is suitably chosen (namely, its $2$-vertical part is such that $\psi^\ast (\iota_{X_\alpha} \Omega_L) = 0$).
In particular, if we look for conserved (general) charges of a particular theory, we have to look for special Dirac--Hamiltonian forms $\alpha$ satisfying $\iota_{X_\alpha} \Omega_L = \dd \alpha$. 

The classical way of obtaining these conserved charges is through Noether{'s} Theorem, which can be formulated as follows: Suppose $\xi \in \mathfrak{X}(E)$ is a projectable vector field such that there {exists} a semi-basic $(n-1)$-form $\gamma \in \Omega^{n-1}(E)$ satisfying, modulo contact forms, 
\[
\Lie_{\xi^{(1)}} L = \d \gamma\,,
\]
where $\xi^{(1)}$ denotes the lift of $\xi$ to $J^1 \pi$, 
and $L=\mathcal{L}\d^nx$ denotes a Lagrangian. If $\xi$ is a vertical vector field with components $\xi = \xi^i \pdv{y^i}$, then the components of the lift are
\[
\xi^{(1)} = \xi^i \pdv{y^i} + \dv{\xi^i}{x^\mu} \pdv{y^i_\mu}\,,
\]
where $\dv{x^\mu} = \pdv{x^\mu} + y^j_\mu \pdv{y^j}$ stands for the total derivative. Then, we have that the form $\alpha \coloneq \iota_{\xi^{(1)}} \Theta_L -\gamma $ is a Hamiltonian form of $\Omega_L$ and, in particular, a conserved density. We aim to generalize this result to multivectors and general charges. Hence, the first thing that we need to understand is how to lift a multivector field. 

\subsection{Lifts of multivector fields}
\label{subsection:lifts}
Let $X \in \mathfrak{X}^p(E)$ be a $1$-vertical multivector field on $E$. Let $L \in \Omega^n (J^1 \pi)$ be a Lagrangian density. In Section \ref{section:symmetries_multivectors}, we discussed how to understand multivectors as symmetries. In particular, we work with the following notion:
\begin{Def}[Lagrangian symmetry]
We say that a $1$-vertical multivector $X \in \mathfrak{X}^p(E)$ is a $(p-1)$-symmetry of $L$ if  there is a semi-basic $(n-p)$-form $\gamma \in \Omega^{n-p}(J^1 \pi)$ such that
\[
\Lie_{(\iota_\varepsilon X)^{(1)}} L = \dd (\varepsilon \wedge \gamma) + \text{contact term}\,,
\]
for every closed and basic $\varepsilon \in \Omega^{p-1}(\mM)$.
\end{Def}
In order to interpret $X$ itself as a symmetry, it would be useful to have a multivector field $X^{(1)} \in \mathfrak{X}^{p}(J^1 \pi)$ satisfying $(\iota_\varepsilon X)^{(1)} = \iota_{\varepsilon} X^{(1)}$, so that the symmetry on $J^1 \pi$ can be recovered from the multivector $X^{(1)}$. A quick computation shows that, in full generality, this object does not exist, as $(\iota_\varepsilon X)^{(1)}$ depends on the derivatives of $\varepsilon$, which would not appear in $\iota_{\varepsilon} X^{(1)}$.

However, since all of these objects are going to be contracted with $\Omega_L$, what we can look for instead is a multivector $X^{(1)}$ satisfying 
\[
{(\iota_{\varepsilon} X)^{(1)}} \iprodleft \Omega_L =({\iota_\varepsilon X^{(1)}}) \iprodleft \Omega_L\,,
\]
for every $\varepsilon \in \Omega^{p-1}(\mM)$ which is closed. Such a multivector will be called a \textbf{lift} of $X$. {We would like to remark that this relation exclusively depends on the (in general, singular) distribution $\ker\Omega_L = \{v \in \T J^1 \pi \colon \iota_v \Omega_L = 0\}$, as the above equation is equivalent to
\[
(\iota_\varepsilon X)^{(1)} = \iota_\varepsilon X^{(1)} \quad \operatorname{mod} \ker \Omega_L\,.
\]
In particular, even though we cannot find a lift $X^{(1)}$ satisfying the strict equality, we relax it and ask only for it to be satisfied up to $\ker \Omega_L$. If we refer to $\ker \Omega_L$ as the geometric gauge, we are simply finding a lift which is well defined up to this gauge.}

For convenience, from now on we will employ the right contraction $\jmath_X$ (also for the contraction of forms into multivector fields), instead of the left contraction $\iota_X$. These are both related by 
\[\jmath_X \alpha = (-1)^{(\deg \alpha - \deg X) \deg X} \iota_X \alpha\,.\]
\begin{proposition}
\label{prop:characterization_liftable_multivector}
Let $X \in \mathfrak{X}^p(E)$ be a $1$-vertical multivector field with local expression 
\[
X = X^{i \mu_1  \dots \mu_{p-1}} \pdv{y^i} \wedge \pdv{x^{\mu_1}} \wedge \cdots \wedge \pdv{x^{\mu_{p-1}}} + \text{$2$-vertical terms}\,.
\]
Let $L \in \Omega^n (J^1 \pi)$ be a Lagrangian density. Then, there exists a multivector field $X^{(1)} \in \mathfrak{X}^p(J^1 \pi)$ satisfying 
\[
{(\jmath_{\varepsilon} X)^{(1)}} \iprodleft \Omega_L =({\jmath_\varepsilon X^{(1)}}) \iprodleft \Omega_L\,,
\]
for every closed $\varepsilon \in \Omega^{p-1}(\mM)$ if and only if
\[
X^{i \beta \mu_2 \dots \mu_{p-1}} \pdv{\L}{y^i_\alpha}{y^j_\mu} = - X^{i \alpha \mu_2 \dots \mu_{p-1}} \pdv{\L}{y^i_\beta}{y^j_\mu}\,,
\]
for every $\mu_2, \dots, \mu_{p-1}, \mu, j, \alpha$ and $\beta$. In particular, if $X \neq 0$, with $p \geq 2$, and there exists a lift $X^{(1)}$, the Lagrangian is singular (meaning that its Hessian $\left(\pdv{\mL}{y^i_\mu}{y^j_\nu}\right)$ does not have maximal rank).
\end{proposition}
\begin{proof} Taking $\varepsilon = \dd x^{\mu_1} \wedge \cdots \wedge \dd {x}^{\mu_{p-1}}$ we obtain that $X^{(1)}$ is necessarily, up to terms in the kernel of $\Omega_L$: 
\[
X^{(1)} = X^{i \mu_1 \dots \mu_{p-1}} \pdv{y^i} \wedge \pdv{^{p-1}}{^{p-1} x^{\mu_1 \dots \mu_{p-1}}} + \dv{X^{i \mu_1 \dots \mu_{p-1}}}{x^\mu} \pdv{y^i_\mu} \wedge \pdv{^{p-1}}{^{p-1} x^{\mu_1 \dots \mu_{p-1}}}\,.
\]
In particular we only need to check whether $X^{(1)}$ satisfies the required property. By taking $\varepsilon = \dd (f \dd x^{\mu_2} \wedge \cdots \wedge \dd x^{\mu_{p-1}})$, for some arbitrary function $f$, we find the following:
\begin{align}
    (\jmath_{\varepsilon} X)^{(1)} &=  \pdv{f}{x^{\mu_1}} X^{i \mu_1 \dots \mu_{p-1}} \pdv{y^i} + \dv{x^\mu}\left(  \pdv{f}{x^{\mu_1}} X^{i \mu_1 \dots \mu_{p-1}}\right) \pdv{y^i_\mu}\\
    & = \jmath_{\varepsilon} X^{(1)} + \pdv{f}{x^{\mu}}{x^{\mu_1}} X^{i \mu_1 \dots \mu_{p-1}} \pdv{y^i_\mu}\,.
\end{align}
Hence, we have ${(\jmath_{\varepsilon} X)^{(1)}} \iprodleft \Omega_L =({\jmath_\varepsilon X^{(1)}}) \iprodleft \Omega_L$, for every closed $\varepsilon$ if and only if $$\left(\pdv{f}{x^{\mu}}{x^{\mu_1}} X^{i \mu_1 \dots \mu_{p-1}} \pdv{y^i_\mu}\right) \iprodleft \Omega_L = 0\,,$$ for every choice of $f$ and indices $\mu_1 \dots \mu_{p-1}$. This last condition is precisely \[
X^{i \beta \mu_2 \dots \mu_{p-1}} \pdv{\L}{y^i_\alpha}{y^j_\mu} = - X^{i \alpha \mu_2 \dots \mu_{p-1}} \pdv{\L}{y^i_\beta}{y^j_\mu}\,,
\] finishing the proof.
\end{proof}

A multivector field $X\in \mathfrak{X}^p(E)$ satisfying the property of Proposition \ref{prop:characterization_liftable_multivector} will be called a \textbf{liftable multivector field} and a multivector $X^{(1)} \in \mathfrak{X}^p(J^1 \pi)$ satisfying the defining property will be called a \textbf{lift}. In fact, if this condition holds, by the computation in the proof we can choose locally the {lift of the} multivector {to be}
\begin{align}
    X^{(1)} \coloneq {}& X^{i \mu_1 \dots \mu_{p-1}}
    \pdv{y^i} \wedge
    \pdv{x^{\mu_1}} \wedge \cdots \wedge
    \pdv{x^{\mu_{p-1}}} \\
    &+
    \left(
        \pdv{X^{i \mu_1 \dots \mu_{p-1}}}{x^\mu}
        +
        \pdv{X^{i \mu_1 \dots \mu_{p-1}}}{y^j}
        y^j_\mu
    \right)
    \pdv{y^i_\mu} \wedge
    \pdv{x^{\mu_1}} \wedge \cdots \wedge
    \pdv{x^{\mu_{p-1}}}\\ 
    = {}& X^{i \mu_1 \dots \mu_{p-1}} \pdv{y^i} \wedge \pdv{^{p-1}}{^{p-1} x^{\mu_1 \dots \mu_{p-1}}} + \dv{X^{i \mu_1 \dots \mu_{p-1}}}{x^\mu} \pdv{y^i_\mu} \wedge \pdv{^{p-1}}{^{p-1} x^{\mu_1 \dots \mu_{p-1}}}\,.
\end{align}

\subsection{The associated conserved charge of a multivector field symmetry}

Now we will start with a multivector field $X \in \mathfrak{X}^p(E)$ satisfying that, for every closed $\varepsilon \in \Omega^{p-1}(\mM)$, there is a semi-basic form $\gamma \in \Omega^{n-p}(E)$ (independent of $\varepsilon$) such that
\[\Lie_{(\jmath_\varepsilon X)^{(1)}} L = \d (\varepsilon \wedge \gamma)\,,\]
up to a contact element, for some fixed Lagrangian density $L \in \Omega^n(J^1 \pi)$. Suppose that locally
\[
X = X^{i \mu_1 \dots \mu_{p-1}} \pdv{y^i} \wedge \pdv{x^{\mu_1}}\wedge \cdots \wedge \pdv{x^{\mu_{p-1}}}\,, \qquad \gamma = \gamma^{\mu_0 \dots \mu_{p-1}} \dd^{n-p}x_{\mu_0 \dots \mu_{p-1}}\,. 
\]
Then, the condition $\Lie_{(\jmath_\varepsilon X)^{(1)}} L = \dd (\varepsilon \wedge \gamma)$, for $\varepsilon = \varepsilon_{\mu_1 \dots \mu_{p-1}} \dd x^{\mu_1} \wedge \cdots \wedge \dd x^{\mu_{p-1}}$ reads locally as 
\begin{align}
    &\left(X^{i \mu_1 \dots \mu_{p-1}} \pdv{\L}{y^i} +\dv{X^{i \mu_1 \dots \mu_{p-1}}}{x^\mu} \pdv{\L}{y^i_\mu} \right) \varepsilon_{\mu_1 \dots \mu_{p-1}} + X^{i\mu_1 \dots \mu_{p-1}} \pdv{\varepsilon_{\mu_1 \dots \mu_{p-1}}}{x^\mu} \pdv{\L}{y^i_\mu} \\
    &\qquad =  \dv{\gamma^{\mu_0 \dots \mu_{p-1}}}{x^{\mu_0}}\varepsilon_{\mu_1 \dots \mu_{p-1}} + \gamma^{\mu_0 \dots \mu_{p-1}} \pdv{\varepsilon_{\mu_1 \dots \mu_{p-1}}}{x^{\mu_0}}\,.
\end{align}
By choosing {$\varepsilon$ of the form} $\varepsilon = \dd (f(x) \dd x^{\mu_1} \wedge \cdots \wedge \dd x^{\mu_{p-2}})$ we obtain the following conditions. A multivector $X$ satisfies the symmetry condition above if and only if 
\begin{enumerate}[\rm (i)]
    \item For every $\mu_1, \dots, \mu_{p-1}$, we have \[X^{i \mu_1 \dots \mu_{p-1}} \pdv{\L}{y^i} +\dv{X^{i \mu_1 \dots \mu_{p-1}}}{x^\mu} \pdv{\L}{y^i_\mu} = \dv{\gamma^{\mu_0 \dots \mu_{p-1 }}}{x^{\mu_{0}}}\,.\]
    \item For every $\alpha, \beta, \mu_2, \dots, \mu_{p-1}$, we have
    \[
    \label{eq:skew_symmetry}
    X^{i \beta \mu_2 \dots \mu_{p-1}} \pdv{\L}{y^i_\alpha} = - X^{i \alpha \mu_2 \dots \mu_{p-1}} \pdv{\L}{y^i_\beta}\,.\]
\end{enumerate}
In particular, if $X$ satisfies $\Lie_{(\jmath_{\varepsilon} X)^{(1)}} L = \d (\varepsilon \wedge \gamma)$ for every closed and basic $\varepsilon$, then $X$ is liftable, as the condition in Proposition \ref{prop:characterization_liftable_multivector} is obtained taking the partial derivative with respect to $y^j_\mu$ of \textrm{(ii)}. We can then show the following{:}

\begin{theorem}[Noether's Theorem for multivector field symmetries] 
\label{thm:Noether_theorem}
Let $X \in \mathfrak{X}^p(E)$ be a multivector field symmetry of $L \in \Omega^n(J^1 \pi)$ satisfying 
\[
\Lie_{(\jmath_{\varepsilon} X)^{(1)}} L = \dd(\varepsilon \wedge  \gamma) + \text{contact term}\,, 
\]
for every closed and basic $\varepsilon\in\Omega^{p-1}(\mM)$, and certain fixed semi-basic $\gamma \in \Omega^{n-p}(E)$. Let $X^{(1)} \in \mathfrak{X}^p(J^1 \pi)$ be a lift of $X$. Then, the form $\alpha \coloneq \frac{1}{p}\iota_{X^{(1)}} \Theta_L - \gamma$ is a special Dirac--Hamiltonian form that is closed on solutions (namely a conserved quantity).
\end{theorem}

\begin{proof}
First notice that Eq. \eqref{eq:skew_symmetry} implies that 
\[
p \cdot (\jmath_\varepsilon X) \iprodleft \Theta_L = \varepsilon \wedge \iota_X \Theta_L\,,
\]
as we have 
\begin{align}
    \dd^{p-1} x^{\mu_1 \dots \mu_{p-1}} \wedge \left( \iota_X \Theta_L\right) &= X^{i \nu_1 \dots \nu_{p-1}} \pdv{\L}{y^i_\mu}\dd^{p-1} x^{\mu_1 \dots \mu_{p-1}} \wedge \dd^{n - p}
    x_{\mu \nu_1 \dots \nu_{p-1}}\\
    &= X^{i \nu_1 \dots \nu_{p-1}} \pdv{\L}{y^i_\mu} \delta^{k \mu_1 \dots \mu_{p-1}}_{\mu \nu_1 \dots \nu_{p-1}} \dd^{n-1} x_k\\
    &= p X^{i \mu_1 \dots \mu_{p-1}} \pdv{\L}{y^i_\mu} \dd^{n-1} x_\mu \\
    &= p \cdot (\jmath_\varepsilon X) \iprodleft \Theta_L\,.
\end{align}
Let $X^{(1)}$ denote a lift of $X$. Then, we have 
\begin{align}
    (\jmath_\varepsilon X^{(1)}) \iprodleft \Omega_L &= - \Lie_{(\jmath_\varepsilon X)^{(1)}} \Theta_L + \dd \left( (\jmath_\varepsilon X) \iprodleft \Theta_L \right)\\
&= -\Theta_{\Lie_{(\jmath_\varepsilon X)^{(1)}} L} +  \dd \left( (\jmath_\varepsilon X) \iprodleft \Theta_L \right)\\
&= -\dd (\varepsilon \wedge \gamma) + \frac{1}{p} \dd \left(\varepsilon \wedge \iota_{X^{(1)}} \Theta_L \right)\\
&= \dd (\varepsilon \wedge \alpha)\,,
\end{align}
which implies, by definition, that $\alpha$ is special Dirac--Hamiltonian. Finally, to obtain that it is closed on solutions it is enough to observe that for any solution $\phi$ we find
\[
0 = (j^1 \phi)^\ast(\jmath_\varepsilon X^{(1)}) \iprodleft \Omega_L =  (j^1 \phi)^\ast \dd (\varepsilon \wedge \alpha) = (-1)^{p - 1} \varepsilon \wedge (j^1 \phi)^\ast (\dd \alpha)\,,
\]
for arbitrary closed and basic $\varepsilon$, so that we necessarily have $(j^1 \phi)^\ast (\dd \alpha) = 0$, if $\phi$ solves the equations of motion.
\end{proof}

{
A version of the converse of the Noether Theorem as above can be given as a corollary of Theorem \ref{thm:characterization_special_Hamiltonians}:
\begin{proposition} Suppose that the hypothesis of Theorem \ref{thm:characterization_special_Hamiltonians} holds, and that $\alpha \in \Omega^{a-1}(J^1 \pi)$ is a conserved $(a-1)$-form such that $(j^1 \phi)^\ast (\dd \alpha)$ depends affinely on the second derivatives of $\phi$. Then, $\alpha$ is special Dirac--Hamiltonian up to a contact element and, when this element vanishes, its associated multivector field $X_\alpha$ is an $(n-a)$-symmetry of $\Omega_L$.
\end{proposition}
We would like to highlight that this does not ensure that $X_\alpha$ is the lift of a multivector field on $E$. In fact, such multivector fields are of interest in the context of non-natural symmetries. In \cite{anderson1989variational} it is argued that the lift of fiber preserving transformations (also called natural) are the ones that preserve the relevant structures of the variational bicomplex \cite{Echeverr_a_Enr_quez_1996}. Similarly, they preserve the Lagrangian multisymplectic structure \cite{anderson1989variational}. There are some instances of non-natural symmetries appearing in physics. The prominent example is the  Laplace-Runge-Lenz vector in
the Kepler problem. Another recent example can be found in \cite{Errasti_Diez_2025}.}

\subsection{{Noether's theorem in terms of infinitesimal circulation}}

Now that we have obtained a Noether Theorem for multivectors, we would like to reinterpret the condition on being a symmetry as a condition on the multivector $X$ (and its lift $X^{(1)}$). The computations from the previous section imply that if $\Lie_{(\jmath_\varepsilon X)^{(1)} } L = \varepsilon \wedge \dd \gamma$ up to a contact element (that is, the condition above with $\gamma$ replaced by $(-1)^{p-1} \gamma$, since $\dd (\varepsilon \wedge \gamma) = (-1)^{p-1} \varepsilon \wedge \dd \gamma$) then $X$ is liftable and 
\[
\Lie_{X^{(1)}} L = \dd \gamma + \text{contact element}\,,
\]
where $\Lie_{X^{(1)}} = \iota_{X^{(1)}} \dd - (-1)^{p} \dd \iota_{X^{(1)}}$ denotes the Lie derivative by a multivector. This, in turn is equivalent to the following:
\begin{proposition} We have $\Lie_{X^{(1)}} L = \dd \gamma$ up to a contact element if and only if, for every projectable $(n + 1 - p)$-multivector field $Y \in \mathfrak{X}^{n+1-p}(J^1 \pi)$ we have $\Lie_{X^{(1)}} (\jmath_Y L) = \jmath_Y \dd \gamma$, up to a contact element.
\end{proposition}
\begin{proof}
    It follows by a straightforward computation, as both conditions read locally as 
    \[
    X^{i \mu_1 \dots \mu_{p-1}} \pdv{\L}{y^i} + \dv{X^{i \mu_1 \dots \mu_{p-1}}}{x^\mu} \pdv{\L}{y^i_\mu} = (-1)^{p-1} \dv{\gamma^{\mu_0 \dots \mu_{p-1}}}{x^{\mu_0}}\,,
    \]
    if the local expressions are $$X = X^{i \mu_1 \dots \mu_{p-1}} \pdv{y^i} \wedge \pdv{x^{\mu_1}} \wedge \cdots \wedge \pdv{x^{\mu_{p-1}}} \qquad \text{and} \qquad \gamma = \gamma^{\mu_0 \dots \mu_{p-1}} \dd^{n - p } x_{\mu_0 \dots \mu_{p-1}}\,. $$
\end{proof}
In particular, whether $X$ is a $(p-1)$-symmetry is completely characterized by the value of $\Lie_{X^{(1)}}(\jmath_Y L)$ and the skewsymmetry in condition \textrm{(ii)}, for every projectable $Y \in \mathfrak{X}^{n + 1 - p}(J^1 \pi)$. In the remainder of this section, we will give an interpretation of the expression $\iota_X \dd \alpha$ in terms of infinitesimal circulation of each of its decomposable components.

{A $p$-multivector field also defines a derivation of a $(p-1)$-differential form.
{Recall that a multivector field can always be written as a sum of decomposable multivectors. So, without loss of generality, assume that the multivectors we are treating here are decomposable, and all the properties will extend to non-decomposable multivectors by linearity.}

{Consider a decomposable $p$-multivector field $X=X_1\wedge\cdots\wedge X_p$, where each of the $X_i$ is a vector field. Let us define the family of diffeomorphisms \[\Phi(t_1,\cdots,t_p; x)=\phi_{X_1}^{t_1}\circ\cdots\circ\phi_{X_p}^{t_p}(x)\,,\] 
where each $\phi_{X_i}^t$ denotes the local flow of the vector field $X_i$. {Notice that this family depends on the chosen order of the vector fields. Nevertheless, this is not true in the infinitesimal limit, where $t_1,\cdots,t_p$ are so small that the non-commutativity of the flow of each of the vector fields is not significant. Indeed, if all the $t_i$ are small enough, the {family of diffeomorphisms} $\Phi(t_1,\cdots,t_p;x)=\phi^{t_1}_{X_1}\circ\cdots\circ\phi^{t_p}_{X_p}(x)$ generates a small parallelepiped, and this parallelepiped is going to be the same, to leading order, independently of the order of the flows.}

{So, even though we cannot define the flow of a multivector field for large values of $t_i$, because this {family of diffeomorphisms that we would expect to define the flow} would depend on the order chosen of the flows of each of the vector fields, we can define it infinitesimally, and this infinitesimal flow, resulting in a small parallelepiped, can be used to define a derivation on differential forms when taking the limit $t_i\to0$.}

{A natural way to define a derivative of a $(p-1)$-form $\alpha$ at a point $x$ along the $p$-dimensional parallelepiped generated by $\Phi(t_1,\cdots,t_p;x)$ is to integrate $\alpha$ over the walls, which form a $(p-1)$-dimensional surface. Naturally, if we simply take the limit $t_i\to0$, the walls shrink to have zero area, so the integral of $\alpha$ over these vanishing-measure walls is zero. Therefore, in order to define a non-trivial limit, we will need to previously divide by the total volume of the parallelepiped, so that, when taking the limit $t_i\to0$, we still get a non-trivial contribution. More formally, define $\mathcal{R}_\varepsilon^x\coloneqq\Phi([0,\varepsilon]^p;x)$. This gives:
\begin{equation}
    D_X\alpha=\lim_{\varepsilon\to0}\frac{1}{\varepsilon^p}\int_{\partial\mathcal{R}^x_\varepsilon}\alpha
\end{equation}
This construction of the derivative of $\alpha$ closely resembles the Lie derivative of functions, where we take the flow of a single vector field and evaluate some function $f$ at the extremes of the flow (which, in the case of an interval, is $\partial[0,\varepsilon]=\{\varepsilon\}-\{0\}$) and finally, dividing first by the length of the interval, take the limit of $\varepsilon\to0$:
\begin{equation}
    \Lie_X f=\lim_{\varepsilon\to0}\frac{f(\phi_X^\varepsilon(p))-f(p)}{\varepsilon}
\end{equation}
We show now that the definition above is nothing other than the Lie derivative for multivectors, i.e., $D_X\alpha=\Lie_X\alpha$, where $\Lie_X\alpha=\iota_X\d\alpha-(-1)^p\d\iota_X\alpha$.}

{\begin{proposition}
Let $X=X_1\wedge\cdots\wedge X_p$ be a decomposable $p$-multivector field. Let $\phi^t_{X_i}:\mathcal{M}\to\mM$ be the flows generated by $X_i$. Consider the map $\Phi:\mathbb{R}^p\times\mM\to\mM$ (making a slight abuse of notation, as the flows may not be globally defined) given by:
\begin{equation}
\Phi(t_1,\cdots,t_p;x)=\phi_{X_1}^{t_1}\circ\cdots\circ\phi_{X_p}^{t_p}(x)
\end{equation}
Let $\Phi_x(t_1,\cdots,t_p)\coloneqq\Phi(t_1,\cdots,t_p;x)$ and define $\mathcal{R}^x_\varepsilon=\Phi_x([0,\varepsilon]^p)$ for an $\varepsilon$ small enough so that $\mathcal{R}_\varepsilon^x$ is a submanifold (with boundaries, corners, etc.) with orientation induced by the orientation of $[0,\varepsilon]^p\subset\mathbb{R}^p$. Then, for all $\alpha\in\Omega^{p-1}(\mM)$ and for all $x\in\mM$, we have:
\begin{equation}
\left(\Lie_X\alpha\right) |_x:=\left(\iota_X\d\alpha\right) |_x=\lim_{\varepsilon\to0}\frac{1}{\varepsilon^p}\int_{\partial\mathcal{R}_\varepsilon^x}\alpha
\end{equation}
\end{proposition}}
\begin{proof}
    {By Stokes' theorem we have
    \begin{equation}
        \lim_{\varepsilon\to0}\frac{1}{\varepsilon^p}\int_{\partial\mathcal{R}_\varepsilon^x}\alpha=
        \lim_{\varepsilon\to0}\frac{1}{\varepsilon^p}\int_{\mathcal{R}_\varepsilon^x}\dd\alpha=\lim_{\varepsilon\to0}\frac{1}{\varepsilon^p}\int_{[0,\varepsilon]^p}\Phi_x^*(\dd\alpha)
    \end{equation}}
    {Now, we need to compute how $\Phi_x^*$ acts on $\d\alpha$. Recall that the pullback is given by:
    \begin{equation}
        \Phi_x^*(\d\alpha)=(\d\alpha)_{\Phi_x(t)}\left(T_t\Phi_x\left(\partial_{t_1}\right),\cdots,T_t\Phi_x\left(\partial_{t_p}\right)\right)\d t_1\wedge\cdots\wedge \d t_p
    \end{equation}
    where $T_t\Phi_x$ denotes the tangent map to $\Phi_x$ at the time $t=(t_1,\cdots,t_p)$. Now take the position of $\Phi_x(t_1,\cdots,t_p)\in\mM$ and denote its coordinates by $\Phi_x^\mu$. Let $f(t_1,\cdots,t_p)\coloneqq(d\alpha)_{\Phi_x(t)}\left(T_t\Phi_x\left(\partial_{t_1}\right),\cdots,T_t\Phi_x\left(\partial_{t_p}\right)\right)$. Then, 
    \begin{align}
            \lim_{\varepsilon\to0}\frac{1}{\varepsilon^p}\int_{\partial\mathcal{R}_\varepsilon^x}\alpha = {}& \lim_{\varepsilon\to 0}\int_{[0,1]^p}f(\varepsilon s_1,\cdots,\varepsilon s_p)\d s_1\cdots \d s_p\\
             = {}& \int_{[0,1]^p}f(0, \dots, 0)\d s_1\cdots \d s_p\\
             = {}& \int_{[0,1]^p} (\dd \alpha) (X_1, \dots, X_p) \dd s_1 \cdots \dd s_p\\
             = {}& (\dd\alpha) (X_1, \dots, X_p)\,, 
    \end{align}  
    finishing the proof.}
\end{proof}

In the non-decomposable scenario (the most common in this text) we simply add the contribution of each decomposable summand.

{Within this interpretation of the Lie derivative of $\alpha$ by a multivector field $X$ as an infinitesimal circulation of $\alpha$ along the boundary of the small parallelepiped generated by the vector fields composing $X$ as the wedge product, we can interpret the condition $\Lie_{X^{(1)}}(\jmath_YL)=\jmath_Y\dd\gamma$ in the following way: the infinitesimal circulation of $\jmath_YL$ along the walls of the box generated by $X^{(1)}$ only increments, to leading order, by the value of $(\jmath_Y\dd\gamma)|_x\cdot\left((\varepsilon+\Delta\varepsilon)^p-\varepsilon^p\right)$ when $\varepsilon$, the length of the walls of the box, gets incremented to $\varepsilon+\Delta\varepsilon$, at least whenever $\varepsilon$ and $\Delta\varepsilon$ are small enough, and for each point $x\in\mM$.}

{The case $\dd\gamma=0$ is even more enlightening, since this particular case means that the circulation of $\jmath_YL$ along the walls generated by $X^{(1)}$ remains constant whenever the size of the infinitesimal box is infinitesimally increased. This is represented in Fig. \ref{fig:circulation}}

\begin{center}
\begin{figure}[ht!]
    \centering
    \caption{If $\dd\alpha=0$, the circulation of $\alpha$ along the small square is going to be the same as the circulation along the big square.}
    \label{fig:circulation}
    \vspace{1em} 
    \includegraphics[scale = 0.1]{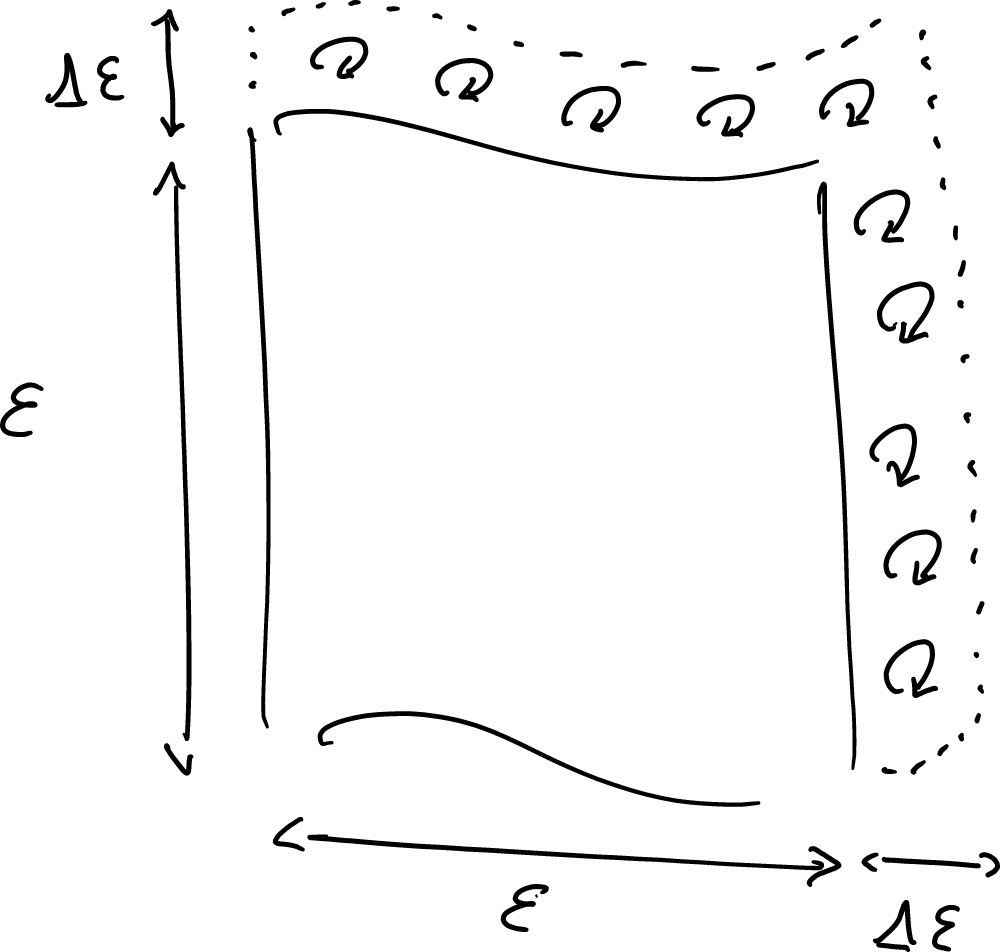}
\end{figure}
\end{center}

\section{Examples}

\subsection{Electromagnetism with background}
Recall that electromagnetism is a $1$-form field $\mathbf{A}=A_\mu({x})\dd x^\mu$ on a Lorentzian manifold $(\mM, {g})$ (to be thought of as the spacetime {endowed with a background metric}), so the configuration bundle is $\pi \colon E = \T^\ast \mM \rightarrow \mM$, with coordinates $\{x^\mu, A_\mu\}$ where $\mu\in\{0,\cdots,n-1\}$, {with} $n = \dim \mM$.

The jet bundle $J^1\pi$ then inherits natural coordinates $\{x^\mu,A_\mu,A_{\mu,\nu}\}$, where $A_{\mu,\nu}$ denotes the velocities of the field $A_\mu$ along the direction $x^\nu$. The Lagrangian function of electromagnetism is given by:
\begin{equation}
    \mathcal{L}=-\frac{1}{4}\sqrt{-g}F_{\mu\nu}F^{\mu\nu}
\end{equation}
where {$g$ is the determinant of the background metric,} $F_{\mu\nu}=A_{\nu,\mu}-A_{\mu,\nu}$ and $F^{\mu\nu}={g}^{\mu\rho}{g}^{\nu\sigma}F_{\rho\sigma}$, ${g^{\mu \nu}}$ denoting the components of the {inverse of the} Lorentzian metric on $\mM$.

{Following {Subsection \ref{subsection:Poisson_Dirac}}, we can compute the span of the differentials of Dirac--Hamiltonian forms. Indeed, since 
\[
\pdv{\mathcal{L}}{A_{\mu, \nu}} = {\sqrt{-g}}F^{\mu \nu} \qquad \text{and} \qquad \pdv{\mathcal{L}}{A_{\mu, \nu}}{A_{\alpha, \beta}} = {\sqrt{-g}\left(g^{\nu \alpha} g^{\mu \beta} - g^{\nu \beta} g^{\mu \alpha}\right)}\,,
\]
Eqs. \eqref{eq:Dirac_structure_1}--\eqref{eq:Dirac_structure_4} imply that the graded Dirac structure is generated by
\begin{align}
    (0, \dd^n x)\\
   \left(\pdv{A_{\mu}}, \dd\left({\sqrt{-g}F^{\mu \nu}}\right) \wedge \dd^{n-1}x_\nu\right)\\
   \left(\pdv{A_{\mu, \nu}}, {-}{\sqrt{-g}\left(g^{\nu \alpha} g^{\mu \beta} - g^{\nu \beta} g^{\mu \alpha}\right)} \dd A_{\alpha} \wedge \dd^{n-1}x_\beta  \right)\\
   \left( \pdv{A_{\mu, \nu}} + \pdv{A_{\nu, \mu}}, 0 \right)\,.
\end{align}
Hence, we obtain the following:
\begin{proposition} Up to closed terms, the Dirac--Hamiltonian $(n-1)$-forms of electromagnetism {include}:
\begin{enumerate}[\rm (i)]
    \item $\alpha_1 = f^\mu(x) \dd^{n-1}x_\mu$, for arbitrary $f^\mu \in \Cinfty(\mM)$.
    \item $\alpha_2 = {\sqrt{-g}}F^{\mu \nu} \dd^{n-1}x_\nu$.
    \item $\alpha_3 = A_\mu \dd^{n-1}x_\nu - A_\nu \dd^{n-1} x_\mu$.
\end{enumerate}
\end{proposition}
For special Dirac--Hamiltonian forms, a simple (albeit lengthy, see \cite{corchetes_ManoloRuben}) computation shows that the exterior differentials of special {Dirac--}Hamiltonian forms are generated by wedge products of 
\[
\dd\left({\sqrt{-g}}F^{\mu \nu}\right)\wedge \dd^{n-2}x_{\mu \nu }\,, \qquad \dd A_\mu \wedge \dd x^\mu \,, \qquad \text{Semi-basic forms} \,.
\]
In particular, we obtain:
\begin{proposition} Up to closed terms, the algebra of special Dirac--Hamiltonian forms is generated by wedge products of the following forms:
\begin{enumerate}[\rm (i)]
    \item Any basic form.
    \item $\mathbf{A} \coloneq A_\mu \dd x^\mu$.
    \item $\ast\mathbf{F} \coloneq {\sqrt{-g}}F^{\mu \nu} \dd^{n- 2} x_{\mu \nu}$, where the summation runs over ordered indices.
\end{enumerate}
\end{proposition}
And the brackets are given by:
\[
\begin{array}{c|ccc}
\{\cdot,\cdot\} & \text{Basic} & \mathbf{A} & \ast\mathbf{F}\\
\hline
\text{Basic} & 0 & 0 & 0 \\
\mathbf{A} & 0 & 0 & -n / 2 \\
\ast\mathbf{F} & 0 & (-1)^nn / 2 & 0
\end{array}
\]}

{Since the only non-trivial brackets are those between $A_\mu\d x^\mu$ and ${\sqrt{-g}}F^{\mu\nu}\d^{n-2}x_{\mu\nu}$, it is interesting to regard them as observables, that is, objects that we can integrate over a 1-dimensional curve and over an $(n-2)$-dimensional surface, respectively.}

Indeed, the integrals of these two forms along appropriate-dimensional spaces lead to two relevant quantities in electromagnetism: for the first, $\mathbf{A}=A_\mu \d x^\mu$ integrated over a closed curve leads to the observable of the Wilson-loop phase; while, for the second, $*\mathbf{F}={\sqrt{-g}}F^{\mu\nu}\d^{n-2}x_{\mu\nu}$ integrated over a closed surface leads to the observable related to the electric charge
\begin{equation}
    \int_\gamma A_\mu \d x^\mu,\qquad\int_{S}{\sqrt{-g}}F^{\mu\nu}\d^{n-2}x_{\mu\nu}
\end{equation}
Recall that these two integrals are observables in the infinite-dimensional Covariant Phase Space formalism, so that we can take the Poisson bracket between these two. Notice that $\ast \mathbf{F}$ satisfies the properties of Proposition \ref{prop:when_is_function_admissible}, {since the form considered there vanishes}, and that {$\int_\gamma \mathbf{A}$ is admissible for a closed curve $\gamma$ as it is gauge invariant (Proposition \ref{prop:when_is_function_admissible} itself does not apply to $\mathbf{A}$).} According to Theorem \ref{thm:nice_formula}, the Poisson bracket is related to the multisymplectic bracket between the $1$-form $\mathbf{A}=A_\mu\d x^\mu$ and the $(n-2)$-form $*\mathbf{F}=\sqrt{-g}F^{\mu\nu}\d^{n-2}x_{\mu\nu}$, summing the contribution of every possible intersection between the curve $\gamma$ in which we are integrating $\mathbf{A}$ and the surface $S$ in which we are integrating $*\mathbf{F}$. These intersections between $\gamma$ and $S$ result in points, so the Poisson bracket is given by the sum of the multisymplectic bracket over the intersection points, taking into account the signs if the curve goes outside or inside the surface. In {short}, we obtain:
\begin{proposition}
Let $S$ be a closed $(n-2)$-surface and $\gamma$ be a closed loop, both lying in the same space slice $\Sigma$.
Denote by $\bmsf{A}_\gamma$ and $\bmsf{F}_S$ the admissible functionals defined by
\[
\bmsf{A}_\gamma[\phi] \coloneq \int_\gamma (j^1\phi)^\ast (\mathbf{A})
\qquad \text{and} \qquad
\bmsf{F}_S[\phi] \coloneq \int_S (j^1\phi)^\ast \left( \ast\mathbf{F} \right).
\]
Suppose that $\gamma$ and $S$ are transversal, with intersection points
$p_1, \dots, p_k$ counted with orientation. Then
\[
\{\bmsf{A}_\gamma, \bmsf{F}_S\} = - \sum_{j = 1}^k (-1)^{p_j} = - \operatorname{Int}(\gamma, S),
\]
where $(-1)^{p_j}$ denotes the sign corresponding to the orientation of the point $p_j$ and $\operatorname{Int}(\gamma, S)$ denotes the intersection number between $\gamma$ and $S$.
\end{proposition}

In exponentiated form, namely defining 
\[
\bmsf{W}_q[\gamma] \coloneq \exp{ \mathsf{i} q\int_\gamma \mathbf{A}} \qquad \text{and} \qquad \bmsf{U}_\theta[S] \coloneq \exp{\mathsf{i} \theta \int_S {\ast\mathbf{F}}}\,,
\]
an application of the chain rule gives
\[
\big\{\bmsf{W}_q[\gamma], \bmsf{U}_\theta[S]\big\} = q \cdot \theta \cdot \bmsf{W}_q[\gamma]\cdot   \bmsf{U}_\theta[S] \cdot \operatorname{Int}(\gamma, S)\,.
\]

Hence, we see that the topology of the Cauchy surface $\Sigma$ is relevant to computing said bracket: If $\Sigma = \mathbb{R}^{n-1}$, then ${\operatorname{Int}}(\gamma, S) = 0$, so that $\{\bmsf{A}_\gamma, \bmsf{F}_S\} = 0$. We would like to remark that these relations are well known, and can be found already in \cite{helein2004}, albeit with different conventions for the constants.

Finally, we end the discussion of electromagnetism by reinterpreting the conservation of the $(n-2)$-form $*\mathbf{F}=\sqrt{-g}F^{\mu\nu}\d^{n-2}x_{\mu\nu}$ as the conservation law associated to a $1$-symmetry, obtained from a particular multivector. This symmetry will be the usual gauge-invariance of $L$. Indeed, notice that the usual symmetry $\pdv{f}{x^\mu} \pdv{A_\mu}$ may be interpreted, as in Section \ref{section:symmetries_multivectors}, with the multivector field 
$X = \pdv{A_\mu} \wedge \pdv{x^\mu}$. We have that 
\[
\Lie_{({\jmath}_{\dd f} X)^{(1)}} L = 0\,,
\]
and hence we obtain

\begin{proposition} The multivector written above $X \in \mathfrak{X}^2(\T^\ast \mM)$ is a $1$-symmetry of the Lagrangian $L = - \frac{1}{4}{\sqrt{-g}}F^{\mu \nu} F_{\mu \nu} \dd^n x$. Its lift is $X^{(1)} = \pdv{}{A_\mu} \wedge \pdv{x^\mu}$ and the associated charge given by Noether's theorem is (summation assumed only over ordered indices)
\[
{\alpha = \frac{1}{2}\iota_{X^{(1)}} \Theta_L = -}{\sqrt{-g}}F^{\mu \nu} \dd^{n-2}x_{\mu \nu}\,.
\]
The conservation law reads in coordinates as ${{\nabla_\mu}{F^{\mu \nu}}= 0}$, where $\nabla$ is the Levi-Civita connection associated with the metric $g$.
\end{proposition}

\subsection{Abelian Chern--Simons}
Let us apply the theory to the abelian (employing the group $U(1)$) Chern--Simons Lagrangian 
\[
L = \frac{\kappa}{4 \pi}\mathbf{A} \wedge \dd \mathbf{A} \in \Omega^{3}(J^1 \pi)\,,
\]
on a three dimensional manifold $\mM$. Here the configuration {bundle} is $\pi \colon \T^\ast \mM \rightarrow \mM$. In coordinates, if $(x^i)$, for $i = 1, 2, 3$ denote the coordinates on $\mM$ and $A_i, A_{i,j}$ denote the induced coordinates on $J^1 \pi$, the above Lagrangian reads as 
\[
L = \frac{\kappa}{4 \pi} \epsilon^{i j k}A_i A_{k, j}\,,
\]
where $\epsilon^{i j k}$ denotes the Levi-Civita symbol. Again, from Eqs. \eqref{eq:Dirac_structure_1}--\eqref{eq:Dirac_structure_4} we obtain that the associated graded Dirac structure is generated by 
\begin{align}
    (0, \dd^3 x)\,, \\
    \left( \pdv{A_i}, - \frac{\kappa}{2 \pi} \dd x^i \wedge {\dd \mathbf{A}}\right)\,,\\
    \left(\pdv{A_{i, j}}, 0 \right)\,.
\end{align}
In particular, notice that $\mathbf{A}$ gives a special Dirac--Hamiltonian form with associated multivector field 
\[
X_\mathbf{A} = {-}\frac{\pi}{\kappa} \pdv{A_i} \wedge \pdv{x^i}\,.
\]
In particular, we obtain $\{\mathbf{A}, \mathbf{A}\} = \frac{3 \pi}{\kappa}$. Again, we may check that $\mathbf{A}$ satisfies the hypothesis of Proposition \ref{prop:when_is_function_admissible}, so that it defines an admissible functional on $\Sols$ when integrated over any {closed} curve. In particular, we obtain
\begin{proposition}
Let $\gamma$ and $\gamma'$ be {closed} curves on $\mM$ lying on a shared $2$-dimensional Cauchy slice, say $\Sigma${, and transversal inside it}. Define \[
\bmsf{A}_\gamma[\phi] \coloneq \int_\gamma (j^1 \phi)^\ast {\mathbf{A}}\,,
\]
and analogously for $\gamma'$. Then, we obtain 
\[
\{\bmsf{A}_\gamma, \bmsf{A}_{\gamma'}\} = {\frac{2 \pi}{\kappa}} \operatorname{Int}(\gamma, \gamma')\,,
\]
where $\operatorname{Int}(\gamma, \gamma')$ denotes the intersection number between $\gamma$ and $\gamma'$ in the corresponding $2$-dimensional manifold.
\end{proposition}

Analogously to electromagnetism, defining the Wilson loop observable 
\[
\bmsf{W}[\gamma] \coloneq \exp{ \mathsf{i}  \bmsf{A}_\gamma} =  \exp{ \mathsf{i} \int_\gamma \mathbf{A}}\,,
\]
and applying the chain rule we obtain the well known relation
\[
\big\{\bmsf{W} [\gamma], \bmsf{W} [\gamma']\big\} = - {\frac{2 \pi}{\kappa}} \bmsf{W} [\gamma] \cdot \bmsf{W} [\gamma'] \cdot\operatorname{Int}(\gamma, \gamma')\,. 
\]
Finally, notice that $\mathbf{A}$ can be considered a conserved current, and is{, up to a constant,} the {charge} obtained from the $1$-symmetry 
\[
X \coloneq \pdv{A_i} \wedge \pdv{x^i}\,, \qquad \Lie_{({\jmath}_{\dd f} X)^{(1)}} L = {\dd \left( \dd f \wedge \gamma \right)+ \text{contact element}\,, \qquad \gamma \coloneq -\frac{\kappa}{4\pi}\mathbf{A}}\,.
\]
In fact, a direct application of Theorem \ref{thm:Noether_theorem} gives
\begin{proposition} The multivector written above $X \in \mathfrak{X}^2(\T^\ast \mM)$ is a $1$-symmetry of the Chern--Simons Lagrangian. Its lift is $X^{(1)} = \pdv{}{{A_i}} \wedge \pdv{{x^i}}$ and the associated charge given by Noether's theorem is:
\[
{\alpha = \frac{1}{2}\iota_{X^{(1)}} \Theta_L - \gamma = \frac{\kappa}{2 \pi}} \mathbf{A}\,,
\]
so that ${\mathbf{A}}$ is a conserved form.
\end{proposition}
\subsection{Two non-interacting BF theories}
{We now show that,} in a particular BF theory, the formula {of} Theorem \ref{thm:nice_formula} {involves} a bracket {which is} a $1$-form, {and} not a function as {in the examples above}. Let $\mM$ be a $4$-dimensional spacetime and define the Lagrangian
\[
L = \dd \mathbf{A}_1 \wedge \mathbf{B}_1 + \dd \mathbf{A}_2 \wedge \mathbf{B}_2 \in \Omega^{4}(J^1 \pi)\,,
\]
where $\mathbf{A}_i$ are $1$-forms and $\mathbf{B}_i$ are {$2$-forms on} $\mM$. Hence, the configuration {bundle} is 
\[
\pi \colon \T^\ast {\mM} \oplus \T^\ast {\mM} \oplus \bigwedge^2 \T^\ast {\mM} \oplus \bigwedge^2 \T^\ast {\mM} \longrightarrow \mM\,.
\]
Let $(x^\mu, A_{i \mu}, B_{i \mu \nu}, A_{i \mu, \nu}, B_{i\mu \nu, \sigma})$ denote the induced coordinates {on $J^1 \pi$}, for $i = 1, 2${, so that $\mathbf{A}_i = A_{i \mu} \dd x^\mu$ and $\mathbf{B}_i = \frac{1}{2} B_{i \mu \nu} \dd x^\mu \wedge \dd x^\nu$. In the expression of $L$ above, $\dd \mathbf{A}_i$ stands for $A_{i \nu, \mu} \dd x^\mu \wedge \dd x^\nu$. In what follows, $\dd$ denotes the exterior derivative on $J^1 \pi$, so that the Poincar\'e--Cartan form is $\Theta_L = \dd \mathbf{A}_1 \wedge \mathbf{B}_1 + \dd \mathbf{A}_2 \wedge \mathbf{B}_2$, and $\Omega_L = - \dd \mathbf{A}_1 \wedge \dd \mathbf{B}_1 - \dd \mathbf{A}_2 \wedge \dd \mathbf{B}_2$}. Applying Eqs. \eqref{eq:Dirac_structure_1}--\eqref{eq:Dirac_structure_4} we obtain that the associated graded Dirac structure is {generated} by
\begin{align}
    &(0, \dd^4 x)\,, \\
    &\left(\pdv{A_{i\mu}}, - \dd x^\mu \wedge \dd \mathbf{B}_i\right)\,,\\
    &\left(\pdv{B_{i\mu \nu}}, - \dd x^\mu \wedge \dd x^{\nu} \wedge \dd \mathbf{A}_i\right)\,,\\
    &\left(\pdv{A_{i \mu, \nu}}, 0\right)\,, \\
    &\left(\pdv{B_{i \mu \nu, \rho}}, 0\right)\,.
\end{align}
In particular, notice that $\mathbf{A}_i$ and $\mathbf{B}_i$ define special Dirac--Hamiltonian forms, with associated multivector fields (sum over ordered indices assumed)
\[
X_{\mathbf{A}_i} = {-} \frac{1}{3} \pdv{B_{i\mu \nu}} \wedge \pdv{x^{\mu}} \wedge \pdv{x^{\nu}} \qquad \text{and} \qquad X_{\mathbf{B}_i} = -\frac{1}{2} \pdv{A_{i\mu}} \wedge \pdv{x^{\mu}}\,.
\]
{Results similar to those of} electromagnetism and Chern--Simons theory may be {obtained} by computing the brackets $\{\mathbf{A}_i, \mathbf{B}_j\} {{} = 2 \delta_{ij}}$. However, we would like to point out that the {$2$-form} $\mathbf{A}_1 \wedge \mathbf{A}_2$ is again special {Dirac--}Hamiltonian (see Theorem \ref{thm:properties_special_ham} {\textrm{(iii)}}) and that it defines an admissible {functional by Proposition \ref{prop:when_is_function_admissible} (in agreement with the gauge invariance of its integrals on solutions)}. {Since $\mathbf{B}_1$ also satisfies the hypothesis of} Proposition \ref{prop:when_is_function_admissible}, we may use Theorem \ref{thm:nice_formula} to obtain a formula on $\Sols$ relating the functionals 
\[
\int_{S_1} \mathbf{A}_1 \wedge \mathbf{A}_2 \qquad \text{and} \qquad \int_{S_2} \mathbf{B}_1\,,
\]
where $S_1$ and $S_2$ are {closed, oriented} $2$-dimensional {submanifolds of the same Cauchy slice, say $\Sigma$, which are transversal inside it}. {In particular, since}
\[
\{\mathbf{A}_1 \wedge \mathbf{A}_2, \mathbf{B}_1\} = {\frac{3}{2}} \mathbf{A}_2
\]
{and the constant of Theorem \ref{thm:nice_formula} is $\frac{2! \, 2!}{3!} = \frac{2}{3}$,} we obtain:
\begin{proposition} Let $\gamma$ be the curve obtained by intersecting $S_1$ and $S_2${, oriented so that $\delta_\gamma = \delta_{S_1} \wedge \delta_{S_2}$}. Then, the Poisson bracket on $\Sols$ satisfies 
\[
\left\{ \int_{S_1} \mathbf{A}_1 \wedge \mathbf{A}_2, \int_{S_2} \mathbf{B}_1 \right \} =\int_{\gamma} \mathbf{A}_{{2}}\,.
\]
\end{proposition}

\section{Conclusions and outlook}

In this paper we have studied general conservation laws for classical field theories, identified as forms which are closed on solutions. We {have emphasized the} duality {between} these forms and multivector fields, via the graded Dirac structure induced on $J^1 \pi$ by a Lagrangian density (which allows for more flexible ``observables'')}. In particular, we have studied the algebra of special {Dirac--}Hamiltonian forms{,} {introduced} in \cite{corchetes_ManoloRuben}{,} in the context of conservation laws and the Lagrangian formalism. The associated multivector fields may be thought of as symmetries dual to the conserved charges, when contracted with basic and closed forms of {the} appropriate {degree}. {More specifically,} we would like to highlight the following contributions:
\begin{enumerate}[\rm (i)]
    \item We have characterized special {Dirac--}Hamiltonian forms {(up to a contact element)} as those forms whose integral on the space of {solutions} is controlled under variations of the submanifold $\mathcal{A}${, under suitable assumptions} (see Theorem \ref{thm:characterization_special_Hamiltonians}).
    \item Also, when considering the {functionals induced} on $\Sols$ by integration, we have {given} sufficient conditions{, in Proposition \ref{prop:when_is_function_admissible},} for a special {Dirac--}Hamiltonian form to {define} an admissible functional of the associated pre-symplectic structure. {This leads to} the formula {of Theorem \ref{thm:nice_formula},}
    \begin{align}
        \{\bmsf{F}_{\alpha, i_\mathcal{A}}, \bmsf{F}_{\beta, i_\mathcal{B}}\}[\phi] &= \frac{(n + 1 -a )! (n + 1 - b)!}{(2n +1 - (a+b))!}\bmsf{F}_{\{\alpha, \beta\}, j}[\phi] \\
        &= \frac{(n + 1 -a )! (n + 1 - b)!}{(2n +1 - (a+b))!} \int_{\mathcal{A} \cap \mathcal{B}} (j^1 \phi)^\ast \{\alpha, \beta\}\,,
    \end{align}
    {valid for compact submanifolds $\mathcal{A}$ and $\mathcal{B}$ without boundary which are transversal inside a common space-like slice,} when at least one of the forms satisfies certain conditions (ensured, for instance{,} by Proposition \ref{prop:when_is_function_admissible}) and the other gives an admissible functional. {This extends to the Lagrangian formalism, and to arbitrary degrees, results obtained in the Hamiltonian formalism in~\cite{helein2004}.}
    \item We have interpreted the associated multivector fields as symmetries in Section \ref{section:symmetries_multivectors}, and reinterpreted the Schouten--Nijenhuis {bracket} as a commutator of these.
    \item Finally, in Theorem \ref{thm:Noether_theorem} we have proved the corresponding Noether theorem{~\cite{noether1918},} relating our definition of $(p-1)$-symmetry to the notion of {higher-form} symmetry in the physics literature{~\cite{Gaiotto_2015, Gomes_2023, schafernameki2023ictplecturesnoninvertiblegeneralized}}.
\end{enumerate}
Regarding future work, the following are some open points which we did not consider in this text:
\begin{enumerate}[\rm(i)]
    \item As explained, we have treated the space $\Sols$ formally, without specifying any {infinite-dimensional} structure on it. It is convenient and important to study the analytic {difficulties that arise when doing so. Possible frameworks are the convenient calculus~\cite{kriegl1997convenient}, the locally convex setting of~\cite{brunetti2019algebraic}, and smooth sets~\cite{gs2025j.geom.phys., Ibort_2025}.}
    \item We would also like to remark that {our} proposed interpretation of multivector fields as symmetries {is} as infinitesimal symmetries. Which sort of object is the global counterpart of these multivector {fields} remains, at least to our knowledge, an open problem. {In the physics literature, finite higher-form symmetries are implemented by topological operators, and may combine into higher groups~\cite{Gaiotto_2015, cdi2019j.highenerg.phys.}. On the geometric side, a natural starting points could be the integration of $L_\infty$-algebras~\cite{henriques2008integrating, Rogers_2011, fiorenza2014observables} and that of higher Poisson structures by multisymplectic groupoids~\cite{bursztyn2015multisymplectic}.}
    \item Finally, the existence of {conservation} laws of lower degree suggests the study of {geometric integrators} specially adapted to the graded Dirac structure{, as is done in} mechanics{~\cite{hairer2006geometric, marsden2001discrete, barbero-linan2026numerischemath.}}. This would be a generalization of multisymplectic integrators~\cite{marsden1998multisymplectic}.
\end{enumerate}
\section*{Acknowledgements}

The authors acknowledge financial support from the Spanish Ministry of Science, Innovation and
Universities under grant PID2022-137909NB-C21 and the Severo Ochoa Program for Centers of Excellence in R\&D (CEX2023-001347-S). Rubén Izquierdo-López {wishes} to thank the Spanish Ministry
of Science, Innovation and Universities for the contract FPU24/02636. Marco D. Maceda was supported by a predoctoral fellowship from the Universidad Autónoma de Madrid (FPI-UAM). Marco D. Maceda would also like to express his sincere gratitude to Carlos Sabín for his continuous support.

\section*{AI statement}
The text has been written and revised by the authors and we take full responsibility for the correctness of it\footnote{Apparently this needs to be explicitly stated nowadays}. Large language models were used throughout the development of this text to assist with computations and to perform a literature review. We would also like to disclose that the proof of Proposition \ref{prop:when_is_function_admissible} was developed by interacting with generative AI.

\printbibliography

\end{document}